\documentclass[a4paper,11pt]{article}
\pdfoutput=1
\ifdefined\XeTeXversion\pdfoutput=0\fi
\usepackage{jheppub}
\usepackage{slashed,booktabs,array,microtype}
\usepackage[section]{placeins}
\renewcommand{\beforetochook}{\pagestyle{myplain}\pagenumbering{roman}\begingroup\small}
\renewcommand{\afterTocRuleSpace}{\par\endgroup\clearpage}
\hypersetup{pdftitle={A One-Loop Sum Rule for Holographic Energy Flux},
            pdfauthor={Houssam Ennoura}}
\allowdisplaybreaks[1]
\newcommand{\AdS}{\mathrm{AdS}_4}
\newcommand{\dd}{\mathrm{d}}
\newcommand{\FP}{\operatorname{FP}}
\newcommand{\Tr}{\operatorname{Tr}}
\newcommand{\cub}{[\epsilon^3]}
\newcommand{\sgnspin}{(-1)^{2s}}
\title{\boldmath A One-Loop Sum Rule for Holographic Energy Flux}
\author{Houssam Ennoura}
\affiliation{Department of Physics and Astronomy, Texas A\&M University,\\
College Station, Texas 77843, USA}
\emailAdd{houssam@tamu.edu}

\abstract{In a three-dimensional conformal field theory dual to classical
Einstein gravity, a polarized stress tensor radiates equally in all
directions. At one loop the graviton enhances the flux along the
principal axes of the polarization. We compute this departure from
isotropy using the free energy of a squashed three-sphere. The
parity-even anisotropy obeys a simple sum rule. For each minimally
coupled massive field of spin up to two, we evaluate a single scalar
function at the conformal dimension shifted by each spin projection
and sum the results. A positive integral representation shows why
bosons raise the anisotropy coefficient and fermions lower it.
For massless gauge fields, removing the longitudinal modes leaves
only the scalar terms at dimensions one and two. The photon and
graviton therefore contribute equally. We check the
graviton and gravitino results by evaluating their determinants directly
and show how a change of boundary condition in anti--de Sitter space
can reverse the anisotropy.}
\keywords{AdS-CFT Correspondence, Models of Quantum Gravity, Conformal Field Models in String Theory, 1/N Expansion}

\begin{document}
\maketitle
\raggedbottom
\section{Introduction}
\label{sec:intro}

Consider two calorimeters a large distance from a localized source in a
three-dimensional conformal field theory. Prepare the state with a linearly
polarized stress tensor of energy $E$. Place one calorimeter on a principal
axis of the polarization and the other at $45^\circ$ to it. In a
parity-invariant theory the angular distribution is~\cite{HM08,BEMPSS10}
\begin{equation}
 \mathcal E(\theta)=\frac{E}{2\pi}\left(1+\frac{t_4}{4}\cos 4\theta\right).
 \label{eq:flux}
\end{equation}
The difference of the two readings, divided by their sum, is $t_4/4$.
For a free real scalar the second reading vanishes. For a free fermion
the first vanishes. In a theory dual to classical Einstein gravity the
two readings agree.

\begin{figure}[htbp]
 \centering
 \includegraphics[width=.60\linewidth]{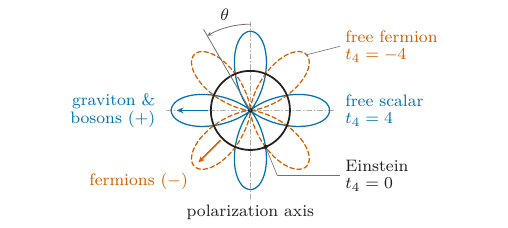}
 \caption{Energy flux in units of $E/(2\pi)$. The circle is the Einstein
 result. The outer curves saturate the collider bounds. Arrows show
 the direction of the loop correction.}
 \label{fig:flux}
\end{figure}

The experiment measures the shape of the stress-tensor three-point
function. Its two parity-even structures can be parametrized by $C_T$,
the normalization of the two-point function, and $C_Tt_4$
\cite{OP94,GPY11}. We use $C_T=C_B=3/(32\pi^2)$ for one real scalar
or one Majorana fermion. Positivity of the energy flux gives
$|t_4|\leq 4$~\cite{FLPW16,HKT16}. How far do quantum fluctuations in the bulk
move the distribution away from the circle in figure~\ref{fig:flux}?

For pure Einstein gravity in four-dimensional anti--de Sitter space
we find
\begin{equation}
 t_4=\frac{1}{\pi^4 C_T}+O(C_T^{-2})
     =\frac{G_N}{3\pi R_{\rm AdS}^2}
       +O\!\left(\frac{G_N^2}{R_{\rm AdS}^4}\right).
 \label{eq:t4}
\end{equation}
Here $C_T=3R_{\rm AdS}^2/(\pi^3G_N)+O(1)$. The graviton loop therefore
favors the first detector. The effect is small, but a single additional
field can cancel it or reverse its sign.

\subsection{The sum rule}

Let $K(\Delta)$ be the contribution of a real scalar of dimension
$\Delta$ to $C_Tt_4$ at one loop. For a long representation of spin
$s\leq2$ with the couplings specified below, we find
\begin{equation}
 \boxed{\displaystyle \tau_s(\Delta)=\sgnspin\sum_{h=-s}^{s}K(\Delta+h).}
 \label{eq:sumrule}
\end{equation}
The weights $h$ differ by one. For instance, the contribution of a Proca
field is $K(\Delta-1)+K(\Delta)+K(\Delta+1)$. Even though squashing
mixes its three polarizations, the final answer assigns unit weight to
each shift.

In a finite spectrum the one-loop free energies add. For a two-derivative
Einstein action this gives
\begin{equation}
 C_Tt_4=\sum_X\tau_X+O(C_T^{-1}),
 \label{eq:total}
\end{equation}
where $X$ runs over the fields, including the graviton. The scalar mass
is $m^2R_{\rm AdS}^2=\Delta(\Delta-3)$.

We consider real scalars, Majorana spinors, Proca vectors, massive
Majorana Rarita--Schwinger fields and massive Fierz--Pauli tensors.
The couplings are minimal, with the Lichnerowicz operator at spin two.
A scalar curvature coupling can be absorbed into $m^2$ on an Einstein
background. Complex fields count twice. We use the standard boundary
condition and, where allowed, the alternate one. For a theory without
parity symmetry we compute only the parity-even coefficient.

Two features of the answer have simple physical consequences.
First, $K$ is positive and strictly decreasing. A boson always raises
$C_Tt_4$ and a fermion lowers it. Changing the boundary condition of
a light field changes the size of its contribution without changing
its sign. Second, removing the longitudinal modes of a massless gauge
field cancels all but the first two terms in the sum. This explains why
a photon and a graviton contribute the same amount despite their
different couplings to curvature.

\subsection{Strategy}

The third derivative of the sphere free energy with respect to the
length squared of the Hopf fiber isolates $C_Tt_4$
\cite{BBV17,BCHM19,BCHPR20,PB26}. This relation has also been used to
compute subleading collider data in vector models~\cite{GL26,GLR26}.
Here the boundary deformation has a smooth Einstein filling. Its
self-duality simplifies the spin dependence of the bulk determinants,
and its integrated curvature invariants make the cubic term ultraviolet
finite.

We first derive the scalar response and its positive integral
representation. We then follow the spin dependence through the radial
equations. The most sensitive test is the massless graviton. We compute
its determinant twice, once by subtracting the longitudinal representation
and once with the gauge and ghost operators from the outset. The two
calculations agree. We close by asking which changes in the bulk spectrum
can reverse the detector asymmetry.

\clearpage
\section{Energy flux from squashed spheres}
\label{sec:setup}

\subsection{A Euclidean measurement}

Stretch the Hopf fiber of the unit three-sphere while keeping the base fixed.
In terms of left-invariant forms on $SU(2)$ with
$\dd\sigma_1=2\sigma_2\wedge\sigma_3$ and cyclic permutations, the metric is
\begin{equation}
 \gamma_0=\sigma_1^2+\sigma_2^2+b\,\sigma_3^2,\qquad b=1+\epsilon .
 \label{eq:berger}
\end{equation}
Write $F=-\log |Z|$. On the round sphere symmetry forces
$\langle T_{ij}\rangle$ to be proportional to the metric and tracelessness
sets it to zero. Thus $F'(0)=0$. The next two derivatives
are~\cite{BBV17,BCHM19,BCHPR20,PB26}
\begin{equation}
 F''(0)=-\frac{\pi^4}{3}C_T,\qquad
 F'''(0)=\frac{\pi^4}{630}C_Tt_4 .
 \label{eq:Fderivs}
\end{equation}
The choice of variable matters. If $\epsilon=\alpha+c_2\alpha^2+\cdots$,
the third derivative with respect to $\alpha$ picks up $6c_2 F''(0)$.
Throughout we vary the metric component linearly as in~\eqref{eq:berger}.

One can see why the cubic derivative selects the anisotropy by evaluating
it on a basis of stress-tensor structures. The real scalar and Majorana
fermion have the same $F''(0)=-\pi^2/32$, while their third derivatives
are $+\pi^2/1680$ and $-\pi^2/1680$. The contribution common to the two
structures drops out. Denoting Taylor coefficients by square brackets,
we need only compute
\begin{equation}
 \tau_X=\frac{3780}{\pi^4}\,\cub F_X .
 \label{eq:tau_def}
\end{equation}
Here $F_X$ includes the one-loop determinants of the constraints and ghosts
associated with $X$. A change in $C_T$ alone cannot affect this equation
at the order of interest, since $t_4$ vanishes at tree level.

\subsection{The bulk geometry}

Set $R_{\rm AdS}=1$. The smooth saddle connected to hyperbolic space at
$\epsilon=0$ is the Pedersen metric~\cite{Pedersen,CEJM99}. Introduce
$x\in[0,1)$, $w=1-x$ and $D=1+\epsilon x(2-x)$. Then
\begin{equation}
 g_4=\frac{b}{w^2}\left[\frac{\dd x^2}{xD}
           +4x\left(\sigma_1^2+\sigma_2^2+D\sigma_3^2\right)\right].
 \label{eq:pedersen}
\end{equation}
The orbits shrink to a smooth point at $x=0$, called the nut.
At $x=1$, $D=b$ and their conformal class is that of~\eqref{eq:berger}.
We denote proper radial distance by $s$ when there is no ambiguity with
spin. The orbit radii and the geodesic defining function $z$ obey
\begin{equation}
 a=\frac{2\sqrt{bx}}{w},\qquad a_3=a\sqrt D,\qquad
 \dd s=\frac{\sqrt b\,\dd x}{w\sqrt{xD}}=-\dd\log z,\qquad
 \lim_{x\to1}za=1 .
\end{equation}

The metric is Einstein, $\mathrm{Ric}=-3g_4$. Choose the orientation
with $W_-=0$. The eigenvalues of $W_+$ on self-dual two-forms are
$(u_W,u_W,-2u_W)$ with $u_W=\epsilon w^3/b$. Hence the contractions
$W^2=W_{\mu\nu\rho\sigma}W^{\mu\nu\rho\sigma}$ and
$\mathfrak W_4=W_{\mu\nu}{}^{\rho\sigma}W_{\rho\sigma}{}^{\alpha\beta}
W_{\alpha\beta}{}^{\mu\nu}$ are $24u_W^2$ and $-48u_W^3$.
Integrating with measure $16\pi^2 b^2 x\,\dd x/w^4$ gives
\begin{equation}
\begin{aligned}
 {\rm Vol}_{\rm ren}&=\frac{4\pi^2}{3}(1-\epsilon^2),&
 \int_{\rm ren} E_4&=32\pi^2,\\
 \int W^2&=32\pi^2\epsilon^2,&
 \int\mathfrak W_4&=-\frac{128\pi^2}{7}\frac{\epsilon^3}{1+\epsilon}.
\end{aligned}
\label{eq:invariants}
\end{equation}
Volume forms are implicit. The renormalized integrals take the constant
term at fixed $z$ cutoff, as specified in appendix~\ref{app:conformal}.
The identity $E_4=W^2+24$ provides a check.

\subsection{Why the cubic term is finite}

The first three entries in~\eqref{eq:invariants} exhaust the parity-even
counterterms with at most four derivatives on this background. This is
precisely the order reached by the one-loop heat kernel of a two-derivative
theory~\cite{tHV74,CD80,Vassilevich}. Mass terms multiply the same volume
and scalar-curvature integrals. All have zero cubic coefficient.
On the boundary no parity-even polynomial in the metric and its derivatives
has weight three. A gravitational Chern--Simons term affects the phase of
$Z$. Thus a change of subtraction scheme at this order leaves
$\tau_X$ invariant.

The last entry in~\eqref{eq:invariants} makes the scope of this statement
precise. An independent six-derivative interaction can change the measured
anisotropy. Its coefficient is a separate input to the bulk theory.
Pure Einstein gravity first requires a curvature-cubed counterterm at
two loops~\cite{GS86}. We return to the relative size of a possible
tree contribution in section~\ref{sec:discussion}.

Finiteness still leaves a practical question. The metric separates into
angular harmonics, so one can compute each radial determinant before
summing over the harmonics. The finite part of that sum depends on how
it is taken. We fix it by matching to the four-dimensional spectral zeta
function. The scalar gives a simple example of the finite correction
that this entails.

\clearpage
\section{The scalar kernel}
\label{sec:scalar}

A scalar of fixed mass can admit two boundary conditions. We use the
dimension $\Delta$ to distinguish them. We set
\begin{equation}
 \nu=\Delta-\tfrac32,\qquad c=\Delta-1,\qquad
 u=c(c-1)=m^2+2,\qquad \mathcal P(u)=15u^2-70u+44 .
\end{equation}
In particular the two conformal scalars have $u=0$ and opposite $\nu$.
We compute the determinant relative to the Dirichlet scalar at $\Delta=2$.
Its absolute normalization follows from a conformal map to a half-cylinder
in appendix~\ref{app:cylinder}.

\subsection{From a radial equation to a finite sum}

The surviving $SU(2)_L\times U(1)_R$ symmetry labels a scalar mode by
$j=0,\tfrac12,\ldots$ and $q_R=-j,\ldots,j$. Each charge occurs
$L=2j+1$ times. With $J=j(j+1)$ the radial equation is
\begin{equation}
 -\frac{w^4}{bx}\partial_x\!\left(\frac{x^2D}{w^2}\partial_x\phi\right)
 +\frac{w^2}{bx}\left(J-q_R^2+\frac{q_R^2}{D}\right)\phi+m^2\phi=0 .
 \label{eq:scalar_radial}
\end{equation}
We need the coefficient of $w^{3-\Delta}$ in the solution regular at the
nut. It gives the radial determinant up to normalization factors common
to the comparison~\cite{GY60,DunneKirsten}.

Write $\phi=x^jw^\Delta D^{-1/2}f$. The round equation for $f$ is a
Jacobi equation with weight $x^L w^\beta$, $\beta=2\Delta-3$.
The factor $D^{-1/2}$ removes the deformation of the first derivative.
After multiplication of the original equation by $b/(wD)$ the extra
potential is
\begin{equation}
\begin{split}
 V_\epsilon={}&\frac{w}{x}\left[(J-q_R^2)(D^{-1}-1)
                 +q_R^2(D^{-2}-1)\right]+\frac{m^2\epsilon w}{D}\\
 &+f_D+\frac{xw}{2}f_D'+\frac{xw}{4}f_D^2,\qquad f_D=D'/D .
\end{split}
\label{eq:Veps}
\end{equation}
Primes here denote $x$ derivatives. The factor $1/x$ cancels in every
Taylor coefficient. In fact $[\epsilon^n]V_\epsilon$ is a polynomial of
degree at most $2n$ in $w$.

This degree bound makes perturbation theory finite. Expand
\begin{equation}
 f=\sum_i a_i F_{r_i},\qquad
 F_r={}_2F_1(-r,r+L+\beta+1;L+1;x),\qquad r_i=-c+\delta+i .
 \label{eq:jacobi_slots}
\end{equation}
The unperturbed operator on $F_{r_i}$ has eigenvalue
$(\delta+i)(L+\delta+i)$. Multiplication by $w$ connects only neighbors
and the original index. Starting from $a_0=1$ and $\delta=0$, the
coefficient at order $n$ therefore has support on $|i|\leq 2n$.
For example, the first-order potential is
\begin{equation}
 V_1=w\left[u-x-(J+q_R^2)(2-x)\right].
\end{equation}
At $\delta=0$ write $V_1F_{-c}=\sum_{i=-2}^{2}v_i F_{-c+i}$.
The equation in the central component changes the index of the regular
solution. The other four equations change the solution at fixed index,
\begin{equation}
 [\epsilon]\delta=-v_0/L,\qquad
 [\epsilon]a_i=-\frac{v_i}{i(L+i)}\quad(i\ne0).
\end{equation}
This same division works at each order with $v_i$ replaced by the
residual from lower orders. At cubic order we need only thirteen basis
functions. We perform the algebra for generic $L$ and take limits of
the normalized source at the exceptional integer values.

Gauss's connection formula gives the source coefficient of $F_r$,
\begin{equation}
 A(r)=\frac{\Gamma(L+1)\Gamma(\beta)}
             {\Gamma(-r)\Gamma(r+L+\beta+1)} .
\end{equation}
Since $F_r(0)=1$, the normalized coefficient for $f$ is
$\sum_i a_i A(r_i)/\sum_i a_i$. For $\phi$ there is an additional
factor $b^{-1/2}$ from $D^{-1/2}$, common to both masses. The ratios $A(r_i)/A(r_0)$ are rational in the parameters.
Only $\log A(-c+\delta)$ introduces special functions. Its first
three derivatives at $\delta=0$ are
\begin{equation}
\begin{aligned}
 g_1(L)&=\psi(c)-\psi(L+c),\\
 g_2(L)&=-\psi'(c)-\psi'(L+c),\\
 g_3(L)&=\psi''(c)-\psi''(L+c).
\end{aligned}
\label{eq:gfunctions}
\end{equation}
Here $\psi$ is the digamma function. We sum the logarithm over $q_R$
using the first four even moments generated by
$\sum_{q_R}e^{yq_R}=\sinh(Ly/2)/\sinh(y/2)$, and include the left
multiplicity $L$.

\subsection{Summing the angular modes}

For the relative determinant, before the real-scalar factor $1/2$,
the cubic coefficient on a shell takes the form
\begin{align}
 S(L)&=R_0(L)+\sum_{r=1}^3 R_r(L)g_r(L),\label{eq:shell_cubic}\\
 R_r(L)&=G_r(L+1)-G_r(L),\qquad r=1,2,3 .\label{eq:telescoping}
\end{align}
The rational functions $G_r$ are given in appendix~\ref{app:certificates}.
The useful point is that $g_r(L+1)-g_r(L)$ is rational too.
Summation by parts leaves the lower endpoint and a single summand
\begin{equation}
 R_0(L)+\frac{G_1(L+1)}{L+c}
       -\frac{G_2(L+1)}{(L+c)^2}+\frac{2G_3(L+1)}{(L+c)^3}.
 \label{eq:Z_rational}
\end{equation}
To handle poles of the separate terms we shift $L$ to $L+\varsigma$
and take the constant term at $\varsigma=0$ only after combining the
endpoint and the sum. The upper endpoint vanishes. Partial fractions
with the round regulator $L^{-q}$ give, writing $\tilde u=u(u-2)$,
\begin{equation}
\begin{split}
 A_L={}&-\frac{u(55u-136)}{360}-\frac{22}{315}\zeta(2)
       -\frac{4\tilde u}{105}\psi(c)\\
 &+\frac{(2\Delta-3)\mathcal P(u)}{630}\psi'(c)
       +\frac{\tilde u(u-11)}{630}\psi''(c).
\end{split}
\label{eq:AL}
\end{equation}

The round label $L$ assigns equal weight to modes that have different
physical momenta on the squashed sphere. The eigenvalue of
$1-\nabla_{\gamma_0}^2$ is
\begin{equation}
 \lambda^2=L^2+4(b^{-1}-1)q_R^2 .
 \label{eq:lambda_berger}
\end{equation}
We separate the round source logarithm, whose regulator correction
is included below in the source normalization. We weight the remaining
change under squashing by $\lambda^{-q}$ before expanding in $\epsilon$.
The difference
from $L^{-q}$ vanishes at $q=0$ mode by mode, but the sum has poles
there. Expanding $\exp[-q\log(\lambda/L)]$ through $q^2$ picks out the
$1/L$ and $\log L/L$ terms, since $\zeta(1+q)$ has a simple pole and
$-\zeta'(1+q)$ has a double pole. The finite change is
\begin{equation}
 \delta A=\frac{u(83u-172)}{840}+\frac{4\tilde u}{105}\psi(c)
                         -\frac{\tilde u}{70}.
 \label{eq:deltaA}
\end{equation}
The digamma cancels. A check at $\Delta=3$ illustrates the size of this effect.
The change in the angular contribution to the free energy is then
$\delta A/2=-1/140$. Including the corresponding changes of the bulk
and source terms below gives $-1/140+12/1260-19/1260=-4/315$.
This is precisely the wall term for the round regulator in
table~\ref{tab:six_fields}.

\subsection{Matching the covariant determinant}

The angular sum and the covariant determinant treat the spectral shift
$\kappa^2$ differently. We set it to zero in each radial problem.
The covariant prescription integrates over it before removing the
regulators. Only one term in the large-$L$ expansion can distinguish
the two prescriptions. At fixed $v=\kappa/L$, a term $L^d f(v)$ gives
\begin{equation}
 \zeta(q+2s-d)H_f(s),\qquad H_f(s)=\frac{\sin\pi s}{\pi}
             \int_0^\infty v^{-2s} f'(v)\,\dd v .
\end{equation}
Here $q$ regulates the angular sum and $s$ the spectral integral.
The pole crosses the origin only for $d=-1$. Denote the coefficient
of $L^{-1}$ by $\mathfrak M(v)$. Then
\begin{equation}
 H_{\mathfrak M}(s)=-s\mathfrak M(0)+2s^2 I+O(s^3),\qquad
 I=\FP\int_0^\infty\mathfrak M(v)\frac{\dd v}{v}.
\end{equation}
At $q=0$ the pole $1/(2s)$ turns $2s^2I$ into $sI$. At fixed
nonzero $q$ this term has zero derivative at $s=0$. Since the log
determinant is minus the spectral derivative, the angular answer
requires a correction of $-I$ (appendix~\ref{app:wall_removal}).

To compute $\mathfrak M$ we need just two coefficients of the radial
logarithmic derivative relative to the $\Delta=2$ scalar. The charge
average selects $\delta Y_3$ and its endpoint correction selects
$\delta Y_1$. Write $\rho=(a^2a_3)^{1/2}$,
$\mathcal H=a^{-2}+(a_3^{-2}-a^{-2})(2q_R/L)^2$,
$\Omega^2=v^2+\mathcal H$ and $N_*=-2-a^{-2}+\ddot\rho/\rho$.
With dots denoting proper radial derivatives, the Riccati equation gives
\begin{equation}
 \delta Y_1=\frac{u}{2\Omega},\qquad
 \delta Y_3=-\frac{u(N_*+u/2)}{4\Omega^3}
 -\frac{3u\ddot{\mathcal H}}{16\Omega^5}
 +\frac{25u\dot{\mathcal H}^2}{64\Omega^7}.
 \label{eq:scalar_riccati}
\end{equation}
With the physical angular regulator the bulk integral gives
$u(75u+8)/5040$. Restoring the round source adds $-19u^2/5040$
(appendix~\ref{app:certificates}). Together these terms give
$u(7u+1)/630$. Including the reference scalar and the angular sum,
we find
\begin{equation}
 \cub F_\Delta=\frac{22\pi^2-217}{3780}
               +\frac{u(7u+1)}{630}+\frac{A_L+\delta A}{2}.
 \label{eq:scalar_assembly}
\end{equation}
Equation~\eqref{eq:tau_def} now gives the scalar kernel,
\begin{equation}
\begin{split}
 \pi^4K(\Delta)={}&-87u^2+387u-217\\
 &+3(2\Delta-3)\mathcal P(u)\,\psi'(c)
 +3u(u-2)(u-11)\,\psi''(c).
\end{split}
\label{eq:K}
\end{equation}

As $\Delta$ crosses $3/2$, the two boundary powers exchange roles.
The ratio of their coefficients gives the scattering determinant
relating the two boundary conditions~\cite{DiazDorn,HR06}. The alternate
quantization applies for $1/2<\Delta<3/2$, with the free endpoint
taken as a limit. Shifting the polygammas to $c+1$ removes the apparent
pole at $c=0$ in~\eqref{eq:K} and gives
\begin{equation}
 \pi^4 K(1)=218-22\pi^2,\qquad \pi^4 K(2)=22\pi^2-217 .
 \label{eq:K1K2}
\end{equation}

\begin{figure}[tbp]
 \centering
 \includegraphics[width=.81\linewidth]{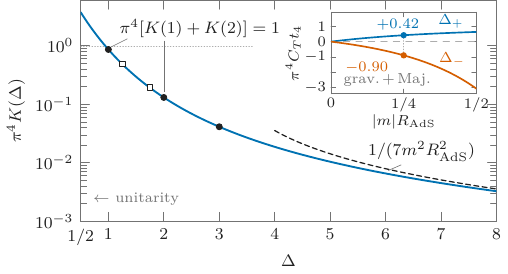}
 \caption{The scalar response and its large-mass limit. Solid points
 use direct determinants. Open points use numerical radial Wronskians
 for the angular sum with the same local terms as in~\eqref{eq:scalar_assembly}.
 The inset shows the change of sign for gravity coupled to a Majorana
 fermion discussed in section~\ref{sec:applications}.}
 \label{fig:kernel}
\end{figure}

\subsection{A positive integral}
\label{sec:monotonicity}

In~\eqref{eq:K} large terms of opposite signs almost cancel. For both
the sign and the heavy-mass limit it is preferable to use
\begin{equation}
\begin{aligned}
 \pi^4 K(\Delta)&=\frac{45}{8}\int_0^\infty
     e^{-\nu t}\frac{B(t)}{\sinh^7(t/2)}\,\dd t,\\
 B(t)&=(24+t^2)\cosh t-9t\sinh t-24-4t^2\\
 &=\sum_{n=4}^{\infty}\frac{4(n-2)(n-3)}{(2n)!}\,t^{2n}.
\end{aligned}
\label{eq:Kint}
\end{equation}
To verify the identity, multiply the integrand by $t^\eta$ and expand
\begin{equation}
 \sinh^{-7}(t/2)=128\sum_{k\geq0}\binom{k+6}{6}e^{-(k+7/2)t}.
\end{equation}
For each monomial $t^p e^{\sigma t}$ in $B$ put
$\alpha=\Delta+2-\sigma$ and write
$\binom{k+6}{6}=\sum_{j=0}^6 a_j(\alpha)(k+\alpha)^j$.
For $\mathrm{Re}\,\eta>6$ the integral of that term, apart from its
coefficient and the overall factor $720$, is
\begin{equation}
 \Gamma(1+p+\eta)\sum_{j=0}^6 a_j(\alpha)
                  \zeta(1+p+\eta-j,\alpha).
\end{equation}
The poles at $j=p$ cancel on summing the terms of $B$. Taking the
finite part and using the Hurwitz zeta recurrence to shift the arguments
to $c$ gives~\eqref{eq:K}. This calculation retains the polynomial in
$u$ that would be lost by discarding divergent integrals separately.

The integrand including $45/8$ behaves as $t/7$ at zero and as
$O(t^2e^{-(\Delta+1)t})$ at infinity. Thus the integral is analytic for
$\mathrm{Re}\,\Delta>-1$. Every coefficient in the last line of
\eqref{eq:Kint} is positive. Differentiation under the integral gives
\begin{equation}
 (-1)^r K^{(r)}(\Delta)>0\qquad (r=0,1,\ldots,\quad \Delta>-1).
 \label{eq:monotone}
\end{equation}
The kernel is strictly convex, as illustrated in figure~\ref{fig:kernel}.
Expanding the density at zero gives $\pi^4 K=1/(7\nu^2)-31/(140\nu^4)+O(\nu^{-6})$.

\section{The spin sum rule}
\label{sec:spinning}

Why should a spinning field know about a scalar of a different mass?
The first clue is in the round radial equation. Adding spin changes
the power of the regular solution at the nut. At the boundary the power
is still fixed by $\Delta$. The connection coefficient between the
two ends then involves $\Delta+h$. Squashing couples the channels, so
the round problem alone does not fix their weights. We will keep the
mixing through cubic order.

\subsection{Reducing the physical determinants}
\label{sec:chiral_red}

Let $S_\pm$ be the Weyl spinor bundles and write
$E_{p,q}=\mathrm{Sym}^p S_+\otimes\mathrm{Sym}^q S_-$.
On an Einstein space the curvature on $S_-$ depends only on $W_-$
and the scalar curvature. Here $W_-=0$. The connection on
$E_s=E_{0,2s}$ thus has the same curvature in an orthonormal frame
as in hyperbolic space. Our first step is to put all the physical
degrees of freedom on this bundle. The result is
\begin{equation}
 \cub F_{s,\Delta}=\frac{\sgnspin}{2}\cub\log\det_{E_s}(P_s+\nu^2),
 \qquad P_s=\nabla^*\nabla-s(s+1)-\frac94 .
 \label{eq:Ps}
\end{equation}

The reduction uses the pairing of opposite chiralities. For the first-order
maps $T$ below and sufficiently large positive shift $\mu$, we use
\begin{equation}
 \cub\log\det(T^*T+\mu)=\cub\log\det(TT^*+\mu).
 \label{eq:mckean_singer}
\end{equation}
Only the cubic coefficient is being paired. To see the restriction,
differentiate the unshifted heat supertrace in heat time. The
McKean--Singer cancellation~\cite{MS67} leaves a flux through $z=z_0$.
At fixed heat time $t$, propagation over a fixed coordinate separation
near the boundary is suppressed as $\exp[-c_0\log^2(z_0)/t]$ for some
$c_0>0$. The finite part of the flux is therefore local in the boundary
expansion
\begin{equation}
 g_4=z^{-2}(\dd z^2+\gamma_0+z^2\gamma_{(2)}+z^3\gamma_{(3)}+\cdots),
 \qquad \mathrm{tr}_{\gamma_0}\gamma_{(3)}=0 .
 \label{eq:fg}
\end{equation}
At weight three the trace in~\eqref{eq:fg} and
$\varepsilon^{ijk}\nabla_i R_{jk}$ both vanish. The constant at small
heat time is fixed by Euler and Pontryagin densities, whose integrals are
at most quadratic by self-duality and~\eqref{eq:invariants}.

This argument uses the factor $e^{-\mu t}$ to control large heat times
before continuing in $\Delta$. It does not identify the full index with
a bulk integral. In particular a boundary spectral asymmetry can matter
at quadratic order. The gravitational Chern--Simons functional of the
Berger metric varies as $2b-b^2$ up to normalization and a framing
constant, so it too has zero cubic part. The mass continuation and the
removal of the radial cutoff are discussed further below.

\paragraph{Spin one half and spin one.}
For a Majorana fermion each chirality enters the squared determinant
with weight $-1/4$. Pairing them leaves one copy at weight $-1/2$.
The Lichnerowicz term $R/4=-3$ gives $P_{1/2}$.
For a vector take
$T=\dd^*\oplus\sqrt2\,\Pi_-\dd$ on one-forms, with $\Pi_-$ the
anti-self-dual projector. Then $T^*T=\Delta_1$ and
$TT^*=\Delta_0\oplus\Delta_{2,-}$ for the Hodge Laplacians.
The first summand cancels the longitudinal Proca determinant.
On the second the curvature term is $R/3-2W_-=-4$. Adding the
Proca mass $\nu^2-1/4$ gives $P_1+\nu^2$.

\paragraph{Spin three halves and spin two.}
Denote $\cub\log\det_{E_{p,q}}(\nabla^*\nabla+a)$ by $[p,q]_a$.
A Dirac operator twisted by spin $j'$ of the same chirality has the
constant-curvature coupling $-4\boldsymbol S\cdot\boldsymbol J'$,
where $\boldsymbol S$ acts on the spinor. Its eigenvalues are
$-2j'$ and $2(j'+1)$ on the two total spins $j'\pm1/2$.
The opposite chirality has no such coupling.

Removing the gamma trace and longitudinal spinor of the massive
Rarita--Schwinger field~\cite{DuffLiuSati} gives
$2\cub F_{3/2,\Delta}=-[1,2]_{\nu^2-4}+[0,1]_{\nu^2}$.
Twist the Dirac operator by $E_{0,2}$ and shift its square by $\nu^2-1$.
Equation~\eqref{eq:mckean_singer} becomes
\begin{equation}
 [1,2]_{\nu^2-4}=[0,3]_{\nu^2-6}+[0,1]_{\nu^2}.
\end{equation}
The last term cancels the constraint, leaving the required four components.

For Fierz--Pauli theory let $m^2=\nu^2-9/4$. The massive Gaussian
gives $2\cub F_{2,\Delta}=[2,2]^W_{m^2-2}-[1,1]_{m^2+3}$
\cite{DDLS01}. The superscript adds $-2W$ on traceless tensors.
In a twist by $E_{1,2}$ the self-dual Weyl curvature acts on the
triplet of the two positive spinors as $-2W_+$ and annihilates their
singlet. This supplies exactly the Lichnerowicz coupling. Pairing first
with this twist and then with $E_{0,3}$ gives
\begin{align}
 [2,2]^W_{m^2-2}+[0,2]_{m^2+2}
   &=[1,3]_{m^2-3}+[1,1]_{m^2+3},\\
 [1,3]_{m^2-3}&=[0,4]_{m^2-6}+[0,2]_{m^2+2}.
\end{align}
Both lower spins cancel. Changing the Weyl coupling would obstruct the
first equality. This is where the spin-two assumption enters.

\subsection{Where the shifts enter}
\label{sec:coupled_channels}

Use a frame parallel along the radius. If $\boldsymbol J$ acts on the
orbit harmonics and $\boldsymbol S$ on $E_s$, the angular part of the
rough Laplacian is $4Y/a^2$ with
\begin{equation}
 Y=\left(\boldsymbol J_\perp+\frac{\sqrt D}{w}\boldsymbol S_\perp\right)^2
 +\frac1D\left(J_3+\frac{1+\epsilon x}{w}S_3\right)^2 .
 \label{eq:Yspin}
\end{equation}
At fixed $j$ and $q_R=J_3+S_3$ use total spin $\ell=j+h$.
Keep only $|j-s|\leq\ell\leq j+s$ and $|q_R|\leq\ell$.
Extracting $x^{j+h}w^\Delta D^{-1/2}$ in each channel changes
the first Jacobi parameter from $L$ to $L+2h$ and the index to
$r_i=-c-h+\delta+i$. The eigenvalue $(\delta+i)(L+\delta+i)$
is unchanged. In the central channel the connection coefficient is now
\begin{equation}
 \frac{\Gamma(L+2h+1)\Gamma(2\Delta-3)}
 {\Gamma(c+h-\delta)\Gamma(L+c+h+\delta)} .
 \label{eq:spin_source}
\end{equation}
The shift in each denominator is the same.

Already at first order the mixing terms include
$x(2x-3)q_R S_3-x^2 S_3^2$ before the relative nut powers.
We must therefore take a determinant of regular columns. Let $C_i$ be
the matrix of coefficients in~\eqref{eq:jacobi_slots} and $V^{(r)}_{in}$
the order-$r$ perturbation between basis functions $n$ and $i$.
For a scalar parameter $t$ write $E_i(t)=(t+i)(L+t+i)$. Setting $C_0=1$
in matrix notation, we solve recursively
\begin{align}
 C_i(t)&=-E_i(t)^{-1}\sum_{r\geq1,n}\epsilon^r V^{(r)}_{in}(t)C_n(t),
                       \quad i\ne0,\\
 P(t)&=E_0(t)\mathbf1+\sum_{r\geq1,n}\epsilon^r V^{(r)}_{0n}(t)C_n(t).
 \label{eq:matrixrec}
\end{align}
If $P(t)=\sum_k P_k t^k$, the shift is the matrix $\mathcal T=O(\epsilon)$
satisfying $\sum_k P_k\mathcal T^k=0$. At each order its unknown
coefficient is multiplied by $L$. Placing every power on the right also
in the solution columns preserves the order of the mixing matrices.
This resolves the degeneracy without diagonalizing the perturbation.

Divide the source determinant by the determinant of the nut matrix
$\sum_i C_i(\mathcal T)$. All $c+h$ differ from
$\Delta_s=\Delta-1-s$ by integers. Gamma recurrence thus reduces the
answer to rational terms and the same three functions~\eqref{eq:gfunctions}
at $c=\Delta_s$. Appendix~\ref{app:certificates} gives the matrix
elements, the corrections from truncated multiplets, and the four
resulting expressions.

\subsection{Fixing the finite part}
\label{sec:conversion}

The angular sum fixes the covariant answer up to a polynomial of degree
at most two in $\mu=\nu^2$. We prove this by comparing third derivatives.
Decoupling at large mass then fixes the polynomial.

For unit regular data at the nut let $a_{L,k}(b)$ be the source matrix,
$k=q_R$. Dividing out the round source gives the angular sum in units
of a full log determinant,
\[
 A_s=\cub\FP_{q=0}\sum_{L,k}L\,\lambda^{-q}
        \log\frac{\det a_{L,k}(b)}{\det a_{L,k}(1)} .
\]
The weight depends on $b$ even for the round term.
By~\eqref{eq:lambda_berger}, $\lambda^2$ is the eigenvalue of
\begin{equation}
\begin{aligned}
 Q_B&=1+4\boldsymbol J^2+4(b^{-1}-1)(J_3+S_3)^2\\
    &=-(\nabla^\gamma_i+\mathcal A_i)^2+V_B,\qquad
 \mathcal A_i=\sqrt b\,T_i,\qquad V_B=1+4(1-b)S_3^2 .
\end{aligned}
\label{eq:QB_covariant}
\end{equation}
Here $T_i=-iS_i$. The second line gives the covariant form of $Q_B$.

Restoring the round source gives $\widetilde A_s$. Compare it with
$\mathcal D_s=\cub\log\det_{E_s}(P_s+\mu)$ at large positive $\nu$.
Three $\mu$ derivatives remove the interior ultraviolet subtractions,
leaving a common trace,
\begin{equation}
 \mathcal Z_s(p,q)=\Tr\!\left[z^p Q_B^{-q/2}(P_s+\mu)^{-3}\right].
 \label{eq:spin_double_trace}
\end{equation}
The two prescriptions differ in the order of the finite parts,
\[
 \partial_\mu^3\mathcal D_s
   =2\cub\FP_{p=0}\FP_{q=0}\mathcal Z_s(p,q),\qquad
 \partial_\mu^3\widetilde A_s
   =2\cub\FP_{q=0}\FP_{p=0}\mathcal Z_s(p,q).
\]
Taking the finite part in $q$ first gives the geodesic prescription.
Taking it in $p$ first gives the source logarithm at fixed angular
momentum by the radial Wronskian identity.
Only a pole at $p+q=0$ can affect the comparison
(appendix~\ref{app:spin_regulator}). Its residue has weight three.
After the fiber trace, total divergences and $\mathrm{tr}\,\gamma_{(3)}$
vanish, leaving only
\begin{equation}
 \int b^{3/2}\,\dd{\rm vol}_\gamma,\quad
 \int\sqrt b\,R_\gamma\,\dd{\rm vol}_\gamma,\quad
 \int\sqrt b\,\mathrm{tr}\,V_B\,\dd{\rm vol}_\gamma .
 \label{eq:three_invariants}
\end{equation}
Each is at most quadratic in $b$ since the volume scales as $\sqrt b$,
$R_\gamma=2(4-b)$ and $\mathrm{tr}\,V_B$ is affine in $b$.
The cubic residue thus vanishes for all $q$ near zero, giving
$\partial_\mu^3(\mathcal D_s-\widetilde A_s)=0$. The round term
$\widetilde A_s-A_s$ has degree at most four in $\nu$. Pairing $h$
with $-h$ cancels the odd powers (appendix~\ref{app:spin_regulator}).
Both differences are therefore at most quadratic in $\mu$.

The covariant answer vanishes at large mass because the local heat
coefficients through dimension four have no cubic part. We must
therefore subtract precisely the growing and constant terms $\Pi_s$
of $1890 A_s$. Equations~\eqref{eq:tau_majorana}--\eqref{eq:tau_fp} give
\begin{equation}
 \pi^4\sgnspin\tau_s(\Delta)=1890 A_s-\Pi_s(\nu)
               =\pi^4\sum_{h=-s}^s K(\Delta+h).
 \label{eq:spin_result}
\end{equation}
To check the last equality at finite mass, shift the polygammas
in~\eqref{eq:K} to $\Delta_s$. This reproduces their coefficients
and the rational terms. For $\Delta>s+1$ the positive gamma arguments
in~\eqref{eq:spin_source} at $\delta=0$ exclude a regular normalizable
zero mode, allowing continuation from large $\nu$. At shortening a
source can vanish, so we take the long representation limit after summation.

For spin one half set $d=\Delta-3/2$. In $1890A_{1/2}$ the coefficients
of $\psi'(d)$ and $\psi''(d)$ are
\begin{equation}
 12d(15d^4-40d^2+9),\qquad 6d^2(d^2-1)(d^2-9).
\end{equation}
The two scalar terms have $u=d(d-1)$ and $u=d(d+1)$. Their polygamma
arguments differ by one. Shifting the second back to $d$ gives these
coefficients and, after subtraction, the rational part of~\eqref{eq:tau_majorana}.

Normal Clifford multiplication interchanges chiralities, so either
eigenspace projects isomorphically onto $S_-$. At nonzero mass the Dirac
equation determines the other chirality. Thus $\nu\to-\nu$ exchanges the
boundary powers and selects the alternate spinor for $1<\Delta<3/2$.
At the lower endpoint we recover the free boundary Majorana value
$\tau_{1/2}(1)-\tau_{1/2}(2)=-4C_B$.

In the Laplace representation the spin dependence, apart from
statistics, reduces to the $SU(2)$ sum
$\chi_s(t)=\sum_h e^{-ht}=\sinh((s+1/2)t)/\sinh(t/2)$.
Appendix~\ref{app:cartan} derives the unit weights at large mass.
The coupled calculation establishes them at finite mass.

\clearpage
\section{Massless fields and pure gravity}
\label{sec:direct}

\subsection{What becomes of the longitudinal mode?}

A massive vector approaching $\Delta=2$ still has three polarizations.
Its limiting contribution is $K(1)+K(2)+K(3)$. The last term belongs
to a scalar of dimension three. It survives in the limit of the Proca
determinant but is absent from Maxwell theory.

For a gauge field of spin $s=1,3/2,2$, shortening at $\Delta=s+1$
removes the representation of spin $s-1$ and dimension $s+2$
\cite{DDLS01,DuffLiuSati}. The statistics signs agree, so
\begin{equation}
\begin{aligned}
 \tau_s^{(0)}
 &=\tau_s(s+1)-\tau_{s-1}(s+2)\\
 &=\sgnspin\left[\sum_{n=1}^{2s+1} K(n)-\sum_{n=3}^{2s+1} K(n)\right]
   =\frac{\sgnspin}{\pi^4}.
\end{aligned}
\label{eq:short}
\end{equation}
Here each term on the first line is evaluated as a long representation.
The cancellation explains the spin independence. The normalization comes
from the two separate scalar determinants in~\eqref{eq:K1K2}.

One can also see the normalization without evaluating the two
polygammas separately. In~\eqref{eq:Kint} the pair of exponentials
adds to $2\cosh(t/2)$. The resulting density is a total derivative,
\begin{equation}
 \frac{45\cosh(t/2)B(t)}{4\sinh^7(t/2)}=
 \frac{\dd}{\dd t}\left[-\frac{45}{8}
 \frac{t^2(\cosh t-3)-8t\sinh t+20(\cosh t-1)}
 {\sinh^6(t/2)}\right].
\end{equation}
The primitive tends to $-1$ at the origin and vanishes at infinity.
Thus the value in~\eqref{eq:short} comes entirely from the endpoints.

A massless Majorana fermion has $\Delta=3/2$ and gives the negative
of the same pair. Thus for a spectrum consisting of massless gauge
fields, massless Majoranas and pairs of conformal scalars with dimensions
one and two, the answer counts physical polarizations,
\begin{equation}
 \sum_X\tau_X=\frac{n_B-n_F}{2\pi^4}.
 \label{eq:index}
\end{equation}
The same difference of state counts appears in flat-space one-loop
all-plus graviton amplitudes~\cite{DN95,BDPR99}. Here the curvature
radius allows a finite dimensionless three-point coefficient.
A single scalar is instructive. The minimally coupled massless scalar
has $\pi^4 K(3)=533-54\pi^2\simeq0.041$, far from the value $1/2$
one would assign by counting a polarization.

\subsection{A direct graviton calculation}
\label{sec:direct_grav}

The subtraction in~\eqref{eq:short} makes a definite prediction for a
gauge-fixed calculation with the conformal metric held fixed. We test
it without using a massive limit. In de~Donder gauge the traceless
metric, rotated trace and vector ghost operators are
\begin{equation}
 Q_h=-\nabla^2-2\,\mathrm{Riem},\qquad
 Q_0=-\nabla^2+6,\qquad Q_v=-\nabla^2+3 .
\end{equation}
Their weights in $2F_{\rm grav}$ are $1,1,-2$. The ranks $9,1,4$ leave
two modes. We require smooth fields at the nut and normalizable
fluctuations at infinity.

Place an auxiliary wall at $z=z_0$. A normal diffeomorphism changes
the tangential metric by a multiple of the extrinsic curvature
$\mathcal K_{ij}$. It is useful to project out this direction before
taking the boundary determinant. With $D_0$ denoting Dirichlet data
and $\mathcal L(Q,B)=\log\det(Q,B)$ we choose
\begin{equation}
\begin{gathered}
 B_h\mathfrak h=([\mathfrak h_{ij}]_{\bmod\,\mathcal K},
                         \mathrm{div}\,\mathfrak h),\quad B_v v=(v_i,\mathrm{div}\,v),\\
 2F_{\rm aux}=\mathcal L(Q_h,B_h)+\mathcal L(Q_0,D_0)
  -\mathcal L(Q_v,B_v)-\mathcal L(Q_v,D_0).
\end{gathered}
\label{eq:aux_grav}
\end{equation}
The split between the two ghost maps follows from the divergence
identities. For $\delta=-\mathrm{div}$, $Pv$ the traceless Lie
derivative and $(Q_0+\kappa^2)\phi=0$, one has
\begin{equation}
 \delta\,\dd\phi=(2\Lambda-\kappa^2)\phi,\qquad
 \delta P\,\dd\phi=(\Lambda-\tfrac32\kappa^2)\dd\phi,\qquad \Lambda=-3 .
 \label{eq:intertwiners_main}
\end{equation}
Neither coefficient vanishes at zero shift. The longitudinal and
trace columns can therefore be eliminated before evaluating the
remaining tangential determinant. The wall is a computational device.
Appendix~\ref{app:wall_removal} gives the resolvent argument for its
removal, including the non-self-adjoint boundary map.

It is useful to keep track of four contributions when summing with the
round label $L$,
\begin{equation}
 \cub F=A+M+W_1+W_2 .
 \label{eq:four_terms_preview}
\end{equation}
Here $A$ is the sum of the zero-shift radial logarithms with the boundary
limit taken first. $M$ converts that sum to the bulk Mellin prescription.
The remaining terms account for two effects at the wall. Modes with
$Lz_0$ of order one survive the boundary limit ($W_1$), and derivative
boundary conditions depend on proper tangential momentum ($W_2$).
Neither effect is visible at fixed $L$.

Two details of the graviton calculation illustrate the sensitivity
to the limits. First, the cubic coefficient $C_L$ of the angular
logarithm is rational for $L\geq2$. Continuing it to $L=1$ gives
$-22/5$. Solving the lowest harmonic separately, including the
normalization of its Killing columns, gives $-2/5$. The difference
adds four to $A$. In terms of the generic expression
$\widehat C_L$ in~\eqref{eq:appC_CL},
\begin{equation}
 A=4+\FP_{q=0}\sum_{L\geq1}L^{-q}\widehat C_L
  =\frac{218683}{25200}.
\end{equation}
Second, the poles at $L=3-2/w$ and
$L=-1-2/w$ recede to infinity as the wall is removed. Holding $Lw$
fixed in their contribution gives $W_1=-8/315$. The local planar
boundary calculation gives $W_2=(32/105)(7/6-79/8)=-836/315$.
With the angular sum and Mellin integral of
appendix~\ref{app:graviton_data} we obtain
\begin{equation}
 \cub F_{\rm grav}=\frac{218683}{25200}-\frac{453469}{75600}
                  -\frac8{315}-\frac{836}{315}=\frac1{3780}.
 \label{eq:grav}
\end{equation}
Even the smaller wall term is 96 times the final answer in magnitude. Using Dirichlet conditions
on every component transfers the last term to $W_1$ and leaves the sum
unchanged. Equation~\eqref{eq:tau_def} now gives the pure-gravity
result~\eqref{eq:t4} directly.

\subsection{The gravitino and conformal matter}
\label{sec:direct_gravitino}

For a massless Majorana gravitino the gauge transformation is
$\delta\psi_\mu=(\nabla_\mu+\gamma_\mu/2)\eta$. In gamma-trace gauge
the squared operators are~\cite{NK78,DuffLiuSati}
\begin{equation}
 Q_{3/2}=-\slashed D_{\rm vs}^2+1,\qquad
 Q_{\rm gh}=-\slashed D^2+4=-\nabla_{\rm sp}^2+1 .
 \label{eq:Q32_main}
\end{equation}
The vector-spinor has weight $-1/4$ in $F$. Two Faddeev--Popov ghosts
and one Nielsen--Kallosh ghost each have weight $+1/4$.
The net weighted rank is $-16/4+3(4/4)=-1$. Projecting the boundary
gauge direction as in the tensor problem gives
\begin{equation}
 \cub F_{3/2}=-\frac{4769}{2100}+\frac{7759}{4725}
                 +\frac8{315}+\frac{38}{63}=-\frac1{3780}.
 \label{eq:grav32}
\end{equation}
The intermediate numbers differ from the graviton's in every column
of table~\ref{tab:six_fields}.

\begin{table}[htbp]
\centering
\small
\setlength{\tabcolsep}{6pt}
\renewcommand{\arraystretch}{1.72}
\begin{tabular}{@{}lrrrrr@{}}
\toprule
Field & $A$ & $M$ & $W_1$ & $W_2$ & $3780\,\cub F$\\
\midrule
Scalar, $\Delta=1$ & $\frac{4703}{50400}-\frac{11\pi^2}{1890}$ & $\frac{53}{21600}$ & $0$ & $-\frac4{105}$ & $218-22\pi^2$\\
Scalar, $\Delta=2$ & $-\frac{431}{7200}+\frac{11\pi^2}{1890}$ & $\frac{53}{21600}$ & $0$ & $0$ & $22\pi^2-217$\\
Scalar, $\Delta=3$ & $\frac{4943}{50400}-\frac{\pi^2}{70}$ & $\frac{8411}{151200}$ & $-\frac4{315}$ & $0$ & $533-54\pi^2$\\
Majorana & $\frac{323}{6300}$ & $-\frac{61}{1350}$ & $0$ & $-\frac2{315}$ & $-1$\\
Maxwell & $\frac{4903}{25200}$ & $-\frac{10849}{75600}$ & $0$ & $-\frac{16}{315}$ & $1$\\
Gravitino & $-\frac{4769}{2100}$ & $\frac{7759}{4725}$ & $\frac8{315}$ & $\frac{38}{63}$ & $-1$\\
Graviton & $\frac{218683}{25200}$ & $-\frac{453469}{75600}$ & $-\frac8{315}$ & $-\frac{836}{315}$ & $1$\\
\bottomrule
\end{tabular}
\caption{Direct determinants with the round angular regulator. Only the
last column is rescaled. It equals $\pi^4\tau_X$.}
\label{tab:six_fields}
\end{table}

\label{sec:checks_massless}
For conformal matter a Weyl transformation to a half-cylinder fixes
the two scalar entries separately (appendix~\ref{app:conformal}).
A second construction doubles the filling across the boundary and
fixes their sum (appendix~\ref{app:doubling}). It also gives the
Majorana and Maxwell entries.

Finally write $\tau_0^{(0)}=K(1)+K(2)$ for the pair and
$\tau_{1/2}^{(0)}=\tau_{1/2}(3/2)$. The results obey
\begin{equation}
 \tau_2^{(0)}=-\tau_{3/2}^{(0)}=\tau_1^{(0)}
             =-\tau_{1/2}^{(0)}=\tau_0^{(0)} .
 \label{eq:multiplets}
\end{equation}
These are the cancellations required by the graviton, vector and chiral
multiplets of $\mathcal N=1$ supersymmetry~\cite{BKS15,BS23}.
The Ward identity applies to the flat-space three-point function, so
this test does not require the squashed metric to preserve supersymmetry.

\clearpage
\section{Physical consequences}
\label{sec:applications}

\subsection{Can the anisotropy change sign?}

For a unitary long representation every argument $\Delta+h$ in
\eqref{eq:sumrule} lies in the positive range of $K$. Adding any finite
number of minimally coupled bosons to Einstein gravity therefore gives
\begin{equation}
 \sum_X\tau_X\geq\frac1{\pi^4},
 \label{eq:boson_bound}
\end{equation}
with equality only for pure gravity. This is a statement about the
one-loop coefficient at fixed bulk couplings.

Now add one Majorana fermion to pure gravity. For $0<r=|m|R_{\rm AdS}<1/2$
there are two possible dimensions $\Delta_\pm=3/2\pm r$. The corresponding
answers are
\begin{equation}
 \pi^4\sum_X\tau_X=1-\pi^4\big[K(1\pm r)+K(2\pm r)\big].
 \label{eq:majorana_grav}
\end{equation}
At zero mass the fermion cancels the graviton. Increasing the mass in
standard quantization lowers the magnitude of the fermion contribution,
leaving a positive answer. In alternate quantization the same change
makes the answer negative. At $r=1/4$ the two values are $+0.418$ and
$-0.895$ (figure~\ref{fig:kernel}).

For a single fermion this argument concerns the parity-even part of the
flux. A parity-odd structure can affect the directions of the extrema.
To preserve parity take two Majoranas exchanged by parity with opposite
mass signs. The bracket in~\eqref{eq:majorana_grav} then enters twice.
The alternate answer remains negative. The standard answer increases
strictly and crosses zero once, at $r_*\simeq0.327656$. At $r=0.4$ the
rescaled coefficient changes from $-4.893$ to $+0.126$ on going from
alternate to standard quantization. In this case the two detectors
in the introduction exchange their ordering.

\subsection{Double-trace flows}
\label{sec:dt}

A relevant double-trace deformation implements precisely this change
of boundary condition at large $N$~\cite{Witten01,GK03,HR06}.
As long as the saddle is unchanged, the bulk action and all fields
whose boundary conditions are held fixed cancel in the difference.
For $\delta$ denoting infrared minus ultraviolet, the leading result is
\begin{equation}
 \delta(C_Tt_4)=\sum_{\rm changed\ fields}
       \left[\tau_s(\Delta_+)-\tau_s(\Delta_-)\right],
 \qquad \Delta_\pm=\tfrac32\pm r .
 \label{eq:dt}
\end{equation}
Each field has its own $r>0$. A scalar contributes
$\delta_0=K(3/2+r)-K(3/2-r)$, while a Majorana contributes
$\delta_{1/2}=\sum_{n=1}^2[K(n-r)-K(n+r)]$.

The signs and bounds follow directly from~\eqref{eq:Kint}. In the
scalar difference the factor $e^{-\nu t}$ becomes $-2\sinh(rt)$.
For a Majorana it becomes $4\cosh(t/2)\sinh(rt)$. Since
$\sinh(rt)/r$ increases strictly with $r$, the endpoint values
$\delta_0(1)=-4C_B$ and $\delta_{1/2}(1/2)=4C_B$ give
\begin{align}
 -4C_B r &<\delta_0(r)<0 &&(0<r<1),\\
 0&<\delta_{1/2}(r)<8C_B r &&(0<r<1/2).
\end{align}
At either endpoint the change removes a decoupled free boundary field.

The differences admit elementary expressions. For the scalar,
$u=r^2-1/4$ is the same on both branches, so the polynomial in
\eqref{eq:K} cancels. Differentiating the digamma reflection formula
and using the corresponding recurrence for the spinor gives
\begin{align}
 \delta_0(r)&=\frac{3}{\pi^3}
 \left[2r\mathcal P(u)\partial_r+u(u-2)(u-11)\partial_r^2\right]
 \tan(\pi r),\label{eq:delta0_trig}\\
 \delta_{1/2}(r)&=\frac{6}{\pi^3}
 \left[2r(15r^4-40r^2+9)\partial_r
        +r^2(r^2-1)(r^2-9)\partial_r^2\right]\cot(\pi r).
 \label{eq:delta12_trig}
\end{align}
Apparent poles are taken by continuity. Near marginality the slopes are
\begin{equation}
 \delta_0'(0)=\frac{81(148-15\pi^2)}{32\pi^2},\qquad
 \delta_{1/2}'(0)=\frac{36(10-\pi^2)}{\pi^4}.
\end{equation}
For comparison, the change in round-sphere free energy for the scalar
starts at $-\pi^2r^3/72$~\cite{DiazDorn,KPS11}. The anisotropy already
responds at first order in $r$.

\subsection{A conditional prediction for deformed ABJM theory}
\label{sec:abjm}

The $R$-invariant deformation proposed by Giombi and Perlmutter
\cite{ABJM,GP18} changes the dimension of the scalar at the bottom
of the ABJM stress-tensor multiplet from one to two. At fixed level and
large $N$ it acts on $p=35$ real components for $k=2$ and $p=15$ for
$k\geq4$. We omit $k=1,3$, where additional operators of dimension
$3/2$ allow classically marginal double traces.

Two separate facts simplify the calculation. Supersymmetry fixes
$t_4^{\rm UV}=0$. The change of boundary condition leaves the tree
action unchanged, so even higher-curvature terms common to the two
theories cancel. In the supergravity limit the affected fields have
$m^2=-2$ and the remaining Kaluza--Klein determinants cancel in the
difference. If the flow reaches a stable conformal vacuum with the
assumed saddle, the leading infrared value is
\begin{equation}
 (C_Tt_4)_{\rm IR}=p[K(2)-K(1)]
 =\frac{p(44\pi^2-435)}{\pi^4}
 \simeq\begin{cases}
 -0.2650 & k=2,\\
 -0.1136 & k\geq4 .
 \end{cases}
 \label{eq:abjm}
\end{equation}
The determinant calculation leaves the existence and stability of that
vacuum open~\cite{GP18,OV16}.

From the quadratic term in the same scalar determinants
(table~\ref{tab:conformal_cyl}) one finds
\begin{equation}
 \delta C_T=-\frac{p}{4\pi^4},\qquad
 \frac{\delta(C_Tt_4)}{\delta C_T}=1740-176\pi^2\simeq2.950 .
 \label{eq:dCT_scalar}
\end{equation}
Since the ratio is smaller than four, both coefficients
$C_T(1\pm t_4/4)$ decrease.

\newpage
\subsection{Comparison with vector models}

For a singlet scalar going from dimension one to two, the round-sphere
free energy changes by $-\zeta(3)/(8\pi^2)$ at leading order
\cite{DiazDorn,KPS11}. The cubic response distinguishes theories that
agree on this number. In the free-to-critical $O(N)$ flow the change
in $C_Tt_4$ is more than three times as large as in Einstein gravity.
Gauging a $U(1)$ current provides a second comparison. The $S$ operation
exchanges electric and magnetic boundary conditions on the bulk Maxwell
field~\cite{Witten03,Yee04}. Their equal cubic determinants give zero
shift in Einstein--Maxwell theory.

Table~\ref{tab:dt_vector} compares the two operations in a common
normalization. Let $n_{\rm s}$ and $n_{\rm f}$ denote the coefficients
of the scalar and fermion structures in $\langle TTT\rangle$. At order
$N^0$ we use
\begin{equation}
 C_Tt_4=4C_T^{\rm ref}(n_{\rm s}-n_{\rm f}),\qquad
 C_T^{\rm ref}=\begin{cases}
 C_B & \text{in ref.~\cite{GL26}},\\
 2C_B & \text{in ref.~\cite{GLR26}} .
 \end{cases}
\end{equation}
These coefficients are distinct from the field counts in
appendix~\ref{app:doubling}.

\begin{table}[htbp]
 \centering\small
 \renewcommand{\arraystretch}{1.32}
 \begin{tabular}{@{}llr@{}}
 \toprule
 Operation & Theory or flow & $\delta(C_Tt_4)/C_B$\\
 \midrule
 Scalar, $1\to2$ & Einstein dual & $\frac{32}{3}(44-435/\pi^2)\simeq-0.797$\\
 & Free to critical $O(N)$ & $5488/3-18080/\pi^2\simeq-2.554$\\
 \midrule
 Gauging & Einstein--Maxwell & $0$\\
 & Free fermions to QED$_3$ & $2713472/(9\pi^2)-30496\simeq52.02$\\
 & Critical bosons to scalar QED$_3$ & $30496-2711168/(9\pi^2)\simeq-26.08$\\
 \bottomrule
 \end{tabular}
 \caption{Changes at order $N^0$ for one scalar or one gauged current.
 The vector-model entries follow from the difference of the scalar and
 fermion stress-tensor structures in refs.~\cite{GL26,GLR26}.}
 \label{tab:dt_vector}
\end{table}

The scalar entry for the vector model also follows from the Gross--Neveu
to free-fermion flow and from QED$_3$--Gross--Neveu--Yukawa to QED$_3$.
Gauging the Gross--Neveu model gives the same shift as gauging free
fermions.

The difference between the two scalar flows has a simple interpretation.
Consider the pair $C_T(1\pm t_4/4)$, proportional to the two detector
readings weighted by $C_T$. For one scalar in an Einstein dual,
eq.~\eqref{eq:dCT_scalar} gives shifts $(-0.469,-0.071)\,C_B$.
In the $O(N)$ flow the shifts are $(-1.089,+0.188)\,C_B$. The free
scalar starts at the collider bound $t_4=4$, so the second detector
initially receives no energy. Moving into the interior of the allowed
interval necessarily increases its reading.

\clearpage
\section{Discussion}
\label{sec:discussion}

The two calorimeters measure a weighted sum over bulk fields. The
weights depend on boundary conditions even when the local bulk
Lagrangian is held fixed. Only after gauge shortening does this
dependence reduce to the same number for each gauge field.

\paragraph{Heavy fields.}
The first two terms of the large-$\nu$ expansion illustrate what the
detector can resolve. Summing the scalar asymptotics over $h$ gives
\begin{equation}
 \pi^4\tau_s(\Delta)=\sgnspin(2s+1)
 \left[\frac{1}{7\nu^2}
 +\frac{20s(s+1)-31}{140\nu^4}+O(\nu^{-6})\right].
 \label{eq:heavy}
\end{equation}
The first term sees only the signed number of states. The next sees
their spin. For a real scalar, Dirac fermion and Proca field the
flat-space effective action gives a curvature-cubed coupling
$q_4=d_X/[30240(4\pi)^2 m^2]$ with $d_X=1,-4,3$~\cite{Goon17}.
Using the Euclidean action $-q_4\int\mathfrak W_4$ in
\eqref{eq:invariants} gives $69120q_4/\pi^2=d_X/(7\pi^4m^2)$ for
$C_Tt_4$, in agreement with~\eqref{eq:heavy}.

For a tower on a compact space of dimension $d_{\rm int}$ the density
grows as $m^{d_{\rm int}-1}$. The absolute sum generally diverges
for $d_{\rm int}\geq2$. Cancellations or a prescription supplied by the
higher-dimensional theory are then essential. A difference involving
only finitely many changed boundary conditions avoids this problem.

\paragraph{When does the loop dominate?}
A tree-level Weyl-cubed coupling can give
$t_4^{\rm tree}\sim c_{W^3}\Delta_{\rm gap}^{-4}$ for a large gap to
single-trace operators of spin greater than two~\cite{CEMZ,MP17}.
For an order-one coefficient, a fixed light spectrum with no large
cancellation, and a gap below the Planck scale, the indicative range is
\begin{equation}
 C_T/C_B\ll\Delta_{\rm gap}^4\lesssim(C_T/C_B)^2 .
 \label{eq:window}
\end{equation}
This is a parametric estimate. The constraint on a local tree interaction
and the finite loop correction enter at different orders in $1/C_T$.
Nonminimal quadratic couplings can also change the determinants.
In particular $W_{\mu\nu\rho\sigma}\Phi^{\mu\rho}\Phi^{\nu\sigma}$
for a massive spin-two field has dimension four and need not be
suppressed by the gap.

A useful next test would be to derive the shifts $\Delta+h$ directly
from the stress-tensor three-point function in the boundary theory.
At two loops the curvature-cubed divergence~\cite{GS86,BCCDDN15,BCDE17}
introduces a new question. How much of the anisotropy can still be
inferred from the light spectrum once this coupling runs?

\acknowledgments
We used OpenAI's Codex and Anthropic's Claude Code for assistance with
computer algebra, figures, manuscript preparation and editing.

\clearpage
\appendix
\addtocontents{toc}{\protect\setcounter{tocdepth}{1}}
\section{Conformal determinants on the half-cylinder}
\label{app:conformal}

The reference scalar in~\eqref{eq:scalar_assembly} has a useful property.
After a Weyl transformation its two quantizations become ordinary
Dirichlet and Neumann conditions on the same half-cylinder. The cylinder
gives the difference between them. The Weyl anomaly is needed to fix
their absolute values.

\subsection{Coordinates and cutoffs}

We use the ball coordinate $\varrho$ to construct the conformal map,
$\tau_{\rm cyl}$ to solve the radial equations and $z$ to take finite parts.
All three coordinates describe the same metric~\eqref{eq:pedersen}.

\paragraph{Ball coordinate $\varrho \in [0,1)$.}
Introducing the alternate squashing parameter
\begin{equation}
\tilde\epsilon \equiv -\frac{\epsilon}{1+\epsilon}, \qquad b = 1 + \epsilon = \frac{1}{1+\tilde\epsilon},
\end{equation}
and scaling Pedersen's original $R_{\mathrm{AdS}} = \tfrac12$ ball metric~\cite{Pedersen} by a factor of $4$ to $R_{\mathrm{AdS}} = 1$ gives
\begin{equation}
\dd s_4^2 = \frac{4}{(1-\varrho^2)^2}\biggl[\frac{1+\tilde\epsilon\varrho^2}{1+\tilde\epsilon\varrho^4}\,\dd\varrho^2 + \varrho^2(1+\tilde\epsilon\varrho^2)\bigl(\sigma_1^2 + \sigma_2^2\bigr) + \varrho^2\frac{1+\tilde\epsilon\varrho^4}{1+\tilde\epsilon\varrho^2}\,\sigma_3^2\biggr].
\label{eq:appA_ball}
\end{equation}
Equating the orbit radii $a^2$ and anisotropy ratio $D = a_3^2/a^2$ gives the exact change of coordinates between $\varrho \in [0,1)$ and $x \in [0,1)$ and its inverse:
\begin{equation}
x(\varrho) = \frac{\varrho^2}{1 + \epsilon(1-\varrho^2)} = \frac{\varrho^2}{b(1+\tilde\epsilon\varrho^2)}, \qquad
\varrho^2(x) = \frac{(1+\epsilon)x}{1+\epsilon x}, \qquad
1 - x = \frac{1-\varrho^2}{1+\tilde\epsilon\varrho^2},
\label{eq:appA_x_rho}
\end{equation}
under which
\begin{equation}
a(\varrho) = \frac{2\varrho\sqrt{1+\tilde\epsilon\varrho^2}}{1-\varrho^2}, \qquad
D = \frac{1+\tilde\epsilon\varrho^4}{(1+\tilde\epsilon\varrho^2)^2},
\end{equation}
and the radial line elements in eqs.~\eqref{eq:pedersen} and~\eqref{eq:appA_ball} coincide.

\paragraph{Deformed half-cylinder coordinate $\tau_{\mathrm{cyl}}$.}
Factoring out the orbit radius $a$ via $g_4 = a^2\hat g_c = e^{2\sigma}\hat g_c$, with Weyl factor
\begin{equation}
\sigma = \log a = \log\frac{2\sqrt{bx}}{1-x} = \log\frac{2\varrho\sqrt{1+\tilde\epsilon\varrho^2}}{1-\varrho^2},
\label{eq:appA_sigma}
\end{equation}
maps the Pedersen filling onto the deformed half-cylinder
\begin{equation}
\begin{aligned}
\hat g_c &= \dd\tau_{\mathrm{cyl}}^2 + \sigma_1^2 + \sigma_2^2 + \lambda(\tau_{\mathrm{cyl}})\,\sigma_3^2, \qquad
\lambda = D = \frac{1+\tilde\epsilon\varrho^4}{(1+\tilde\epsilon\varrho^2)^2},\\
\dd\tau_{\mathrm{cyl}} &= \frac{\dd s}{a} = \frac{\dd x}{2x\sqrt{D(x)}} = \frac{\dd\varrho}{\varrho\sqrt{1+\tilde\epsilon\varrho^4}}.
\end{aligned}
\label{eq:appA_cyl}
\end{equation}
Fixing the integration constant by $\tau_{\mathrm{cyl}} - \log\varrho \to 0$ as $\varrho \to 0$ places the nut at $\tau_{\mathrm{cyl}} \to -\infty$ and the conformal boundary ($\varrho = 1$, $x = 1$) at the finite coordinate
\begin{equation}
\tau_0 = \int_0^1 \biggl(\frac{1}{\sqrt{1+\tilde\epsilon\varrho^4}} - 1\biggr)\frac{\dd\varrho}{\varrho} = -\frac{1}{8}\tilde\epsilon + \frac{3}{64}\tilde\epsilon^2 - \frac{5}{192}\tilde\epsilon^3 + O(\tilde\epsilon^4).
\end{equation}
Because $\partial_\varrho\lambda|_{\varrho=1} = 0$ in $\tilde\epsilon$, the boundary $\tau_{\mathrm{cyl}} = \tau_0$ of $\hat g_c$ is totally geodesic ($\mathcal{K}_{ab} = 0$).

\paragraph{Fefferman--Graham geodesic defining function $z$.}
The geodesic defining function $z \in (0, z_{\mathrm{nut}}]$ is uniquely defined by $\dd\log z = -\dd s$ and $z\,a \to 1$ as $x \to 1$, so that $|\dd z/z|_{g_4}^2 = 1$ away from the nut and
\begin{equation}
\dd s_4^2 = \frac{\dd z^2 + \gamma(z)}{z^2}, \qquad \gamma(z) = \gamma_0 + z^2\gamma_{(2)} + z^3\gamma_{(3)} + O(z^4),
\label{eq:appA_FG}
\end{equation}
with $\gamma_0 = \sigma_1^2 + \sigma_2^2 + (1+\epsilon)\sigma_3^2$. Writing $z = w\,e^{L_{\mathrm{FG}}(w)}$ with $w = 1-x$, direct integration of $\dd s/\dd x$ gives
\begin{equation}
L_{\mathrm{FG}}(w) = -\log 2 - \frac{1}{2}\log b + \int_0^w\biggl[\frac{\sqrt{b}}{\sqrt{1-w'}\sqrt{1+\epsilon(1-w'^2)}} - 1\biggr]\frac{\dd w'}{w'}.
\label{eq:appA_LFG}
\end{equation}
Expanding eq.~\eqref{eq:appA_LFG} in $\epsilon$ and $w$ through cubic order yields
\begin{equation}
\begin{aligned}
L_{\mathrm{FG}}^{(0)} &= -\log 2 + \frac{w}{2} + \frac{3w^2}{16} + \frac{5w^3}{48} + O(w^4), &
L_{\mathrm{FG}}^{(1)} &= -\frac{1}{2} + \frac{w^2}{4} + \frac{w^3}{12} + O(w^4),\\
L_{\mathrm{FG}}^{(2)} &= +\frac{1}{4} - \frac{w^2}{4} - \frac{w^3}{12} + O(w^4), &
L_{\mathrm{FG}}^{(3)} &= -\frac{1}{6} + \frac{w^2}{4} + \frac{w^3}{12} + O(w^4).
\end{aligned}
\label{eq:appA_Lexp}
\end{equation}
At zero squashing $z(x,0)=2(1-x)/(1+\sqrt x)^2$, so $z_{\rm nut}=2$.
At first order we integrate $\partial_x([\epsilon]\log z)=(x-1)/(2\sqrt{x})$
with boundary value $-1/2$ at $x=1$. This gives
\begin{equation}
[\epsilon^1]\log z(x,\epsilon) = \frac{2x^{5/2} - 8x^{3/2} + 6x^{1/2} + x - 1}{6(x-1)}.
\label{eq:appA_logz1}
\end{equation}
Inverting $z(w)$ in eq.~\eqref{eq:appA_LFG} shows that $\log(za)$ and $\log(za_3/\sqrt{b})$ have $z^3$ Taylor coefficients $-\tfrac43\epsilon\sqrt{b}$ and $+\tfrac83\epsilon\sqrt{b}$, respectively, so the $z^3$ coefficients of $\log(z^2 a^2)$ and $\log(z^2 a_3^2/b)$ are $-\tfrac83\epsilon\sqrt{b}$ (multiplicity two) and $+\tfrac{16}{3}\epsilon\sqrt{b}$ (multiplicity one). Thus $\mathrm{tr}_{\gamma_0}\gamma_{(3)} = \bigl[2(-\tfrac83) + \tfrac{16}{3}\bigr]\epsilon\sqrt{b} = 0$, confirming the tracelessness of $\gamma_{(3)}$ on any Einstein filling.

\subsection{Half-cylinder determinants of the conformal fields}
\label{app:cylinder}

The following calculation also applies to a massless Majorana fermion
and to Maxwell theory. The scalar with $\Delta=3$ has no such conformal map.

The boundary of $\hat g_c=a^{-2}g_4$ at $\tau_{\rm cyl}=\tau_0$
is totally geodesic. We set $\sigma=\log a$. In each harmonic the
Riccati equation through third order in $\tilde\epsilon$ closes on
polynomials in $\exp[2(\tau_{\rm cyl}-\tau_0)]$. The boundary data are as follows.
\begin{itemize}
\item \emph{Conformally coupled scalar ($m^2 = -2$, $-\square + R/6$).} The $\Delta = 2$ and $\Delta = 1$ quantizations become Dirichlet and conformally covariant Robin (purely Neumann on the totally geodesic boundary of $\hat g_c$) conditions.
\item \emph{Massless Majorana fermion ($\Delta = \tfrac32$).} On $\hat g_c$, the slice Dirac operator reproduces Hitchin's Berger-sphere spectrum~\cite{Hitchin74}. Imposing the chiral-bag projection $P_-\psi = 0$ ($P_\pm = \tfrac12(1\pm\gamma^n)$) makes the squared operator $\mathcal{O} = \slashed D^\dagger\slashed D$ satisfy Robin conditions with $\operatorname{Re} F_{\mathrm{Maj}} = -\tfrac14\log\det\mathcal{O}$.
\item \emph{Maxwell field.} The combination
$\log\det^{\mathrm{Max}}=\log\det\Delta_1-2\log\det\Delta_0$ has a
local Weyl variation. The ghosts obey Dirichlet conditions in the
electric problem and Neumann conditions in the magnetic problem.
We treat the Neumann zero mode explicitly below.
\end{itemize}

We use the Dunne--Kirsten contour integral~\cite{DunneKirsten}. The weighted heat coefficient
$a_4$ transports each answer back to the physical metric~\cite{Vassilevich},
\begin{equation}
F_{g_4} - F_{\hat g_c} = -\int_0^1 \dd s\; a_4\bigl(\sigma; e^{2s\sigma}\hat g_c\bigr).
\label{eq:cocycle}
\end{equation}
The entries in table~\ref{tab:conformal_cyl} separate the integral
with $\sigma_{1/2}=\sigma-\log 2$ from the constant rescaling.
The latter adds $-2c\epsilon^2\log 2$, with $c$ here the four-dimensional
anomaly coefficient. In order of scalar, Majorana and Maxwell fields,
$2c=1/60,1/20,1/5$. The relative zeta values at zero are
$2c\epsilon^2$, so the constant rescaling leaves the cubic term unchanged.

\begin{table}[tbp]
\centering
\small
\renewcommand{\arraystretch}{1.38}
\begin{tabular}{@{} l c c c @{}}
\toprule
Quantity & $\tilde\epsilon$ & $\tilde\epsilon^2$ & $\tilde\epsilon^3$ \\
\midrule
$\log\det^{\mathrm{Dir}}_{\mathrm{rel,cyl}}$ (scalar, $\Delta=2$) & $-\tfrac{1}{6}$ & $\tfrac{1723}{4800}-\tfrac{\gamma_E-\log 2}{30}$ & $-\tfrac{3259}{7200}-\tfrac{11\pi^2}{945}+\tfrac{\gamma_E-\log 2}{15}$ \\
$\Delta F^{\mathrm{fin}}_{\mathrm{Dir},1/2}$ (scalar, $\Delta=2$) & $+\tfrac{1}{12}$ & $-\tfrac{1021}{5760}$ & $+\tfrac{2413}{8640}$ \\
$\log\det^{\mathrm{Rob}}_{\mathrm{rel,cyl}}$ (scalar, $\Delta=1$) & $+\tfrac{1}{6}$ & $-\tfrac{1877}{4800}-\tfrac{\gamma_E-\log 2}{30}$ & $+\tfrac{8129}{16800}+\tfrac{11\pi^2}{945}+\tfrac{\gamma_E-\log 2}{15}$ \\
$\Delta F^{\mathrm{fin}}_{\mathrm{Rob},1/2}$ (scalar, $\Delta=1$) & $-\tfrac{1}{12}$ & $+\tfrac{899}{5760}$ & $-\tfrac{1907}{8640}$ \\
$\log\det_{\mathrm{rel,cyl}}\mathcal{O}$ (Majorana, $\Delta=\tfrac32$) & $0$ & $\tfrac{727}{28800}+\tfrac{\gamma_E-\log 2}{5}$ & $\tfrac{4021}{100800}-\tfrac{2(\gamma_E-\log 2)}{5}$ \\
$\Delta F^{\mathrm{fin}}_{\mathrm{Maj},1/2}$ (Majorana, $\Delta=\tfrac32$) & $0$ & $-\tfrac{997}{23040}$ & $+\tfrac{3781}{34560}$ \\
$\log\det^{\mathrm{Max}}_{\mathrm{rel,cyl}}$ (Maxwell, E \& M) & $0$ & $\tfrac{1919}{7200}-\tfrac{2(\gamma_E-\log 2)}{5}$ & $-\tfrac{16363}{25200}+\tfrac{4(\gamma_E-\log 2)}{5}$ \\
$\Delta F^{\mathrm{fin}}_{\mathrm{Max},1/2}$ (Maxwell, E \& M) & $0$ & $-\tfrac{571}{2880}$ & $+\tfrac{1963}{4320}$ \\
\midrule
Assembled $F(\epsilon) - F(0)$ at $R_{\mathrm{AdS}}=1$ & $\epsilon$ & $\epsilon^2$ & $\epsilon^3$ \\
\midrule
Scalar, $\Delta = 2$ & $0$ & $+\tfrac{1}{450}-\tfrac{\gamma_E}{60}$ & $\tfrac{22\pi^2 - 217}{3780}$ \\
Scalar, $\Delta = 1$ & $0$ & $-\tfrac{71}{1800}-\tfrac{\gamma_E}{60}$ & $\tfrac{218 - 22\pi^2}{3780}$ \\
Scalar pair ($\Delta=1$ plus $\Delta=2$) & $0$ & $-\tfrac{67}{1800}-\tfrac{\gamma_E}{30}$ & $+\tfrac{1}{3780}$ \\
Majorana, $\Delta = \tfrac32$ & $0$ & $-\tfrac{119}{2400}-\tfrac{\gamma_E}{20}$ & $-\tfrac{1}{3780}$ \\
Maxwell (electric and magnetic) & $0$ & $-\tfrac{13}{200}-\tfrac{\gamma_E}{5}$ & $+\tfrac{1}{3780}$ \\
\bottomrule
\end{tabular}
\caption{Conformal fields on the half-cylinder. The upper rows separate
the determinant and finite Weyl correction in $\tilde\epsilon$.
The lower rows give the combined coefficients in $\epsilon$.}
\label{tab:conformal_cyl}
\end{table}

The assembled rows give $K(1)$ and $K(2)$ separately, eq.~\eqref{eq:K1K2}, whose $\pi^2$ terms cancel in the pair. In the difference of the quadratic coefficients the scheme-dependent $\gamma_E$ terms cancel, $[\epsilon^2](F_{\Delta=2} - F_{\Delta=1}) = \tfrac{1}{450} + \tfrac{71}{1800} = \tfrac{1}{24}$, which gives the central-charge shift~\eqref{eq:dCT_scalar} through eq.~\eqref{eq:Fderivs}. The Majorana and Maxwell rows give $[\epsilon^3]F = -1/3780$ and $+1/3780$, the latter for both electric and magnetic boundary conditions.

\subsection{Radial operators and anomaly terms}

We now record the explicit radial operators and Weyl-anomaly formulas used to obtain table~\ref{tab:conformal_cyl} in appendix~\ref{app:cylinder}. Throughout this subsection, primes denote derivatives with respect to $\tau_{\mathrm{cyl}}$, and $\mathcal{K}_{ab}$ denotes the boundary extrinsic curvature with respect to the outward-pointing unit normal $n$ (opposite in sign to the inward-normal convention $\mathcal{K}_{\mathrm{in}} = -\mathcal{K}$ of~\cite{Vassilevich}).

\paragraph{Conformally coupled scalar ($m^2 = -2$).}
On $\hat g_c$, expanding a real scalar in $SU(2)_L \times U(1)_R$ harmonics with multiplicity $L = 2j+1$ and orbital charge $q_R = k$, the shifted conformal Laplacian $-\square + R_c/6 + \kappa^2$ reduces to the radial equation
\begin{equation}
f'' + \frac{\lambda'}{2\lambda}\,f' - \bigl(\omega^2 + V_{\mathrm{cyl}}\bigr)f = 0, \qquad
V_{\mathrm{cyl}} = 4q_R^2\bigl(\lambda^{-1} - 1\bigr) + \frac{R_c}{6} - 1, \qquad
\omega^2 = L^2 + \kappa^2.
\end{equation}
Writing $f'/f = \omega + \sum_{n\ge 1} \tilde\epsilon^n \Phi_n(\tau_{\mathrm{cyl}})$ turns this into a perturbative Riccati hierarchy whose nut-regular solutions through $O(\tilde\epsilon^3)$ are finite polynomials in $e^{2(\tau_{\mathrm{cyl}}-\tau_0)}$. Evaluating the relative log-determinant via the Dunne--Kirsten contour representation~\cite{DunneKirsten} for Dirichlet ($\Delta = 2$) and Neumann-on-$\hat g_c$ ($\Delta = 1$, i.e.\ conformally covariant Robin on $g_4$) conditions gives the first and third rows of table~\ref{tab:conformal_cyl}, both with $\zeta_{\mathrm{rel}}(0) = \tfrac{1}{60}\epsilon^2 + 0\cdot\epsilon^3$.

The Weyl cocycle~\eqref{eq:cocycle} uses the smeared Seeley--DeWitt coefficient $a_4(\sigma; e^{2s\sigma}\hat g_c)$ for mixed boundary conditions~\cite{Vassilevich}, regulated by a Fefferman--Graham cutoff $z > z_0$: the nut boundary ($\varrho \to 0$) contributes zero, no $\log z_0$ divergence arises, all negative powers of $z_0$ have local counterterm form, and the $z_0^0$ finite part is independent of the FG scale. Writing $\sigma = \sigma_{1/2} + \log 2$ with $\sigma_{1/2} = \log\bigl[\varrho\sqrt{1+\tilde\epsilon\varrho^2}/(1-\varrho^2)\bigr]$ splits the cocycle into the purely rational finite part $\Delta F^{\mathrm{fin}}_{1/2}$ listed in table~\ref{tab:conformal_cyl} (corresponding to the $R_{\mathrm{AdS}}=\tfrac12$ metric $\tfrac14 g_4$) plus the constant-rescaling anomaly $-a_4(\log 2; g_4) = -2c\epsilon^2\log 2$. Using $\epsilon^2 = \tilde\epsilon^2 - 2\tilde\epsilon^3 + O(\tilde\epsilon^4)$, this constant shift cancels the $+\log 2$ term inside $-2c\epsilon^2(\gamma_E - \log 2)$ for every field in table~\ref{tab:conformal_cyl}, leaving $-2c\epsilon^2\gamma_E$ at $R_{\mathrm{AdS}} = 1$ with no change to $[\epsilon^3]F$ or $F_{\Delta=2} - F_{\Delta=1}$.

\paragraph{Massless Majorana fermion ($\Delta = \tfrac32$).}
On $\hat g_c$ the two spin projections at fixed $q_R$ have orbital
weights $q_R-\tfrac12$ and $q_R+\tfrac12$. Thus $q_R$ runs from
$-L/2$ to $L/2$ in unit steps, with $L=2j+1$. It is integral for even
$L$ and half-integral for odd $L$. For $|q_R|<L/2$ both weights occur.
After conjugation by $\lambda^{1/4}$ the slice operator on this doublet is
\begin{equation}
A_{\mathrm{Dirac}}(q_R) = \frac{\sqrt{\lambda}}{2} + \begin{pmatrix} 2q_R/\sqrt{\lambda} & \sqrt{L^2 - 4q_R^2} \\ \sqrt{L^2 - 4q_R^2} & -2q_R/\sqrt{\lambda} \end{pmatrix}.
\label{eq:appA_dirac}
\end{equation}
At $q_R=L/2$ only the upper component exists, and at $q_R=-L/2$
only the lower one exists. Each extremal block has the single eigenvalue
$\sqrt{\lambda}/2+L/\sqrt{\lambda}$. Together these blocks reproduce
Hitchin's Berger-sphere Dirac spectrum~\cite{Hitchin74}.

Imposing the chiral-bag projection $P_-\psi = 0$ ($P_\pm = \tfrac12(1\pm\gamma^n)$) defines the self-adjoint domain $\{P_-\psi = 0,\, P_+\slashed D\psi = 0\}$ for $\mathcal{O} = \slashed D^\dagger\slashed D$, on which $P_+\psi$ satisfies the Robin boundary condition $(\nabla_n + S_{\mathrm{bag}})P_+\psi = 0$ with $S_{\mathrm{bag}} = +\tfrac12\mathrm{tr}\,\mathcal{K}$ (which vanishes on the totally geodesic boundary of $\hat g_c$). The parity-even free energy is $\operatorname{Re} F_{\mathrm{Maj}} = -\log|\mathrm{Pf}(C\slashed D)| = -\tfrac14\log\det\mathcal{O}$ (any parity-odd Pfaffian phase enters only $\operatorname{Im} F_{\mathrm{Maj}}$). Shifting $\mathcal{O} \to \mathcal{O} + \kappa^2$ on the same domain gives a $2\times 2$ Riccati equation in the interior blocks with round
frequencies $[\kappa^2+(L\pm\tfrac12)^2]^{1/2}$. Each extremal block
retains only the $L+\tfrac12$ frequency.

The spinor heat-kernel coefficient from Vassilevich's mixed-boundary formula has bulk density $(4\pi)^{-2}\tfrac{1}{360}(-18W^2 + 11E_4 - 12\square R)$ and satisfies three consistency checks: on the flat four-ball it gives $\zeta(0) = 11/180$, its integrated density is conformally invariant, and it obeys Wess--Zumino integrability. Both the Dunne--Kirsten angular sum and $a_4$ yield $\zeta_{\mathrm{rel}}^{\mathcal{O}}(0) = -\tfrac{1}{10}\tilde\epsilon^2 + \tfrac{1}{5}\tilde\epsilon^3 + O(\tilde\epsilon^4) = -\tfrac{1}{10}\epsilon^2 + O(\epsilon^4)$. Relative to the real-scalar normalization $F = +\tfrac12\log\det\Delta$, the Majorana free energy $F_{\mathrm{Maj}} = -\tfrac14\log\det\mathcal{O}$ therefore carries effective Weyl-anomaly coefficient $-\tfrac12\zeta_{\mathrm{rel}}^{\mathcal{O}}(0) = +\tfrac{1}{20}\epsilon^2 = 2c_{\mathrm{Weyl}}\epsilon^2$, yielding the Majorana entry of table~\ref{tab:conformal_cyl} and $\tau_{1/2}^{(0)} = -1/\pi^4$.

\paragraph{Maxwell field.}
Write $F_{\mathrm{Max}}=\tfrac12\log\det\Delta_1-\log\det\Delta_0$,
where $\Delta_1=-\nabla^2+\mathrm{Ric}$ and $\Delta_0=-\nabla^2$.
Electric (relative) boundary conditions give a conserved current of
dimension two. They impose $A_a|_\partial=0$ and
$(\nabla_n+\mathrm{tr}\,\mathcal K)A_n|_\partial=0$.
For magnetic (absolute) boundary conditions the constant Neumann ghost
on the compact ball must be excluded. Its removal gives
$-\log\det'\Delta_0+\tfrac12\log\mathrm{Vol}$ up to a constant.
Under $\delta g=2\omega g$ the volume term contributes
$2\langle\omega\rangle$, canceling the projection term in the primed
determinant. The Hodge star on two-forms is Weyl invariant in four
dimensions and $\dd,\delta_1$ are adjoint on either domain. Hence
\begin{equation}
\delta_\omega F_{\mathrm{Max}} = -a_4^{\mathrm{Max}}(\omega), \qquad a_4^{\mathrm{Max}}(\omega) = a_4(\omega; \Delta_1) - 2a_4(\omega; \Delta_0),
\end{equation}
allowing the half-cylinder-plus-cocycle method to be applied to both boundary conditions.

On $\hat g_c$ in the Schr\"odinger basis $u_0 = \lambda^{1/4}A_{\tau_{\mathrm{cyl}}}$, $u_3 = \lambda^{-1/4}A_3$, $u_\pm = \lambda^{1/4}(A_1 \pm iA_2)/\sqrt{2}$, we choose the constant phase $u_0=i\tilde u_0$ and retain only components
whose orbital weights lie in $[-j,j]$, with $L=2j+1$. The weights are
$q_R$ for $\tilde u_0,u_3$ and $q_R\pm1$ for $u_\pm$, respectively.
On the interior blocks $|q_R|\le j-1$ the vector operator $\Delta_1$ becomes $-\partial_{\tau_{\mathrm{cyl}}}^2 + \mathcal{V}_{\mathrm{Max}}(\tau_{\mathrm{cyl}})$ with a real symmetric $4\times 4$ potential $\mathcal{V}_{\mathrm{Max}}$ and no first-derivative terms. At $\epsilon = 0$, $\mathcal{V}_{\mathrm{Max}}$ is diagonalized by a $\tau_{\mathrm{cyl}}$-independent orthogonal matrix with eigenvalues $(L^2 - 1, L^2 - 1, (L+1)^2, (L-1)^2)$, and the squashing perturbation closes in this basis.
At $|q_R|=j$ for $j>0$ the block has dimension three and lacks the
$(L-1)^2$ eigenvalue. At $|q_R|=j+1$ only the $(L+1)^2$ mode remains.
For $j=0$, the $q_R=0$ block consists of $\tilde u_0$ and $u_3$ with
round eigenvalues $0$ and $4$. We include these reduced blocks with
their physical multiplicities. Both electric and magnetic boundary conditions produce $\zeta_{\mathrm{rel}}^{\mathrm{Max}}(0) = \tfrac15\tilde\epsilon^2 - \tfrac25\tilde\epsilon^3 + O(\tilde\epsilon^4) = \tfrac15\epsilon^2 + O(\epsilon^4)$, matching $(c_{\mathrm{Max}}/16\pi^2)\int W_4^2 = \tfrac15\epsilon^2$, and give the identical Maxwell entries in table~\ref{tab:conformal_cyl}, confirming $\tau_1^{(0)} = 1/\pi^4$ for both quantizations.

\subsection{The change of scalar boundary condition}

We can isolate the change of boundary condition before summing over
bulk modes. This removes any common choice of local bulk terms.

\paragraph{Boundary Dirichlet-to-Neumann determinant.}
For the conformal scalar the boundary determinant relation
of ref.~\cite{HR06} takes the form
\begin{equation}
F_{\Delta=1}(\epsilon) - F_{\Delta=2}(\epsilon) = \frac{1}{2}\log\det\mathcal{D}_{\mathrm{DtN}}(\epsilon).
\end{equation}
Our evaluation of the Dirichlet-to-Neumann eigenvalues on the
Berger sphere gives
\begin{equation}
[\epsilon^2]\bigl(F_{\Delta=1} - F_{\Delta=2}\bigr) = -\frac{1}{24}, \qquad
[\epsilon^3]\bigl(F_{\Delta=1} - F_{\Delta=2}\bigr) = \frac{29}{252} - \frac{11\pi^2}{945} = \frac{\pi^4}{3780}\bigl[K(1) - K(2)\bigr],
\end{equation}
in agreement with~\eqref{eq:dCT_scalar} and~\eqref{eq:K1K2}.

\paragraph{Flat half-space dimensional regularization.}
We also computed $\delta C_T$ directly in flat half-space ($z > 0$, boundary $\mathbb{R}^d$), from the one-loop quadratic response of Dirichlet ($\Delta = 2$) minus Neumann ($\Delta = 1$) conformally coupled scalars to a transverse-traceless boundary shear $\delta g_{12} = h_{12}(p)$, in dimensional regularization with $d + 1$ bulk dimensions ($d \to 3$). In the normalization of~\cite{OP94} the shear action is $\delta^{(2)}F[h] = -\frac{\pi^2}{96}C_T\int\frac{\dd^3 p}{(2\pi)^3}|p|^3|h_{12}(p)|^2$, so $\delta C_T = -(48/\pi^4)\,\mathcal{I}_{\mathrm{net}}$, where $\mathcal{I}_{\mathrm{net}}$ is the loop coefficient with the $d = 3$ measure $\Omega_2/(2\pi)^3 = 1/(2\pi^2)$ factored out. After a Weyl rescaling $\hat g = z^2 g_{\mathrm{AdS}}$, with the linearized bulk-to-boundary shear profile $f(z) = (1 + |p|z)e^{-|p|z}$ (for which $f'''(0) = 2|p|^3 \ne 0$), the exchange and contact diagrams each carry a $1/(d-3)$ ultraviolet pole. The pole residues cancel at $d=3$ even if the coupling or the number
of unsheared boundary directions is fixed at its three-dimensional
value. The finite remainder depends on the derivative of the summed
residue with respect to $d$. With $\xi_{d+1}=(d-1)/(4d)$ and $d-2$
unsheared boundary directions, the total residue $R_{\mathrm{pole}}(d) = -(d-3)/(4d(d+2))$ leaves the finite evanescent term $-\tfrac12 R_{\mathrm{pole}}'(3) = +\tfrac{1}{120}$. Adding the finite $d = 3$ loop integral $-\tfrac{1}{320}$ gives
\begin{equation}
\mathcal{I}_{\mathrm{net}} = \frac{1}{120} - \frac{1}{320} = +\frac{1}{192} \quad\Longrightarrow\quad
\delta C_T = -\frac{48}{\pi^4}\cdot\frac{1}{192} = -\frac{1}{4\pi^4}.
\end{equation}
The $O(h^2)$ trace perturbation drops out: in the tangential tadpole the metric-variation term $(d-1)(1-d)$ cancels the conformal curvature term $4d(d-1)\xi_{d+1} = (d-1)^2$, and the boundary Weyl cocycle vanishes for a transverse-traceless shear.

\section{Angular sums and the boundary regulator}
\label{app:certificates}

Two steps connect the radial equations to the sum rule. First we sum
the angular modes, treating the lowest multiplets separately. We then
match this sum to the covariant determinant. Throughout, $A_s$ refers
to a full log determinant, before the statistics and reality factors.

\subsection{Summation by parts for the scalar}

The differences in~\eqref{eq:telescoping} reduce the scalar sum to
rational functions. With $U=L(L-1)$ and $\tilde u=u(u-2)$ we find
\begin{align}
G_2(L) &= \frac{(2L-1)\,\tilde{u}^2\bigl[\tilde{u}(15U^2 - 70U + 44) - 8U^2(U-2)^2\bigr]}{210\,U^3(U-2)^3}, \\
G_3(L) &= -\frac{\tilde{u}^3(U - 11)}{630\,U^2(U-2)^2}, \\
G_1(L) &= \frac{\tilde{u}^2\bigl[\tilde{u}\,q_1(U) + 140\,u\,U^4(U-2)^3 + q_2(U)\bigr]}{105\,U^4(U-12)(U-6)(U-2)^4},
\end{align}
where the numerator polynomials are
\begin{align}
q_1(U) &= -315 U^6 + 4830 U^5 - 25760 U^4 + 56240 U^3 - 40232 U^2 + 4176 U + 6336, \\
q_2(U) &= U^2(U-2)^2\bigl(105 U^4 - 2380 U^3 + 7364 U^2 - 2592 U - 1152\bigr).
\end{align}
Each $G_r$ vanishes at infinity. The only possible poles on the positive
lattice are at $L=1,2,3,4$. The shift $\varsigma$ in
section~\ref{sec:scalar} lets us combine the singular terms before
taking their finite part.

\subsection{Scalar finite parts}

\paragraph{The round sum.}
In the partial fractions of~\eqref{eq:Z_rational}, the coefficients
at the integer poles sum to $(0,-22/315,0,0)$ for poles of orders
one through four. At $L=-c$ the corresponding coefficients are
\[
 \left(\frac{4\tilde u}{105},\ \frac{(2\Delta-3)\mathcal P(u)}{630},
       -\frac{\tilde u(u-11)}{315},\ 0\right).
\]
Adding the lower endpoint $-\sum_r G_r(1+\varsigma)g_r(1+\varsigma)$
before taking the finite part fixes the rational term in~\eqref{eq:AL}.

\paragraph{The change of angular weight.}
In one charge block let $r(\epsilon)=r_0+\sum_{n\ge1}r_n\epsilon^n$
be the logarithm of the characteristic relative to $\Delta=2$.
Set $v_q=4q_R^2/L^2$ and $\ell_n=[\epsilon^n]\log(\lambda/L)$.
We first set aside the round value $r_0$. In
$\cub\{e^{-q\log(\lambda/L)}[r(\epsilon)-r_0]\}$ the coefficients of
$q$ and $q^2$ are respectively
\[
 \frac{v_q}{2}r_2-\left(\frac{v_q}{2}-\frac{v_q^2}{4}\right)r_1,\qquad
 \frac{v_q^2}{8}r_1.
\]
Multiply by $L$ and sum over charges. The $1/L$ term in the first
coefficient and the $\log L/L$ term in the second give
$\delta A$ in~\eqref{eq:deltaA}.

\paragraph{The bulk integral.}
Set $y=2q_R/L$. The midpoint Euler--Maclaurin formula gives the
radial density of the $L^{-1}$ term,
\begin{equation}
 \frac12\frac{\dd s}{\dd x}
 \left\{\frac12\int_{-1}^1\delta Y_3\,\dd y
 -\frac1{12}\left[\partial_y\delta Y_1\right]_{-1}^{1}\right\}.
\end{equation}
At fixed $v=\kappa/L$ expand in $\xi=(1+4xv^2/w^2)^{-1/2}$.
For each odd power $\xi^{2n+1}$ the Mellin subtraction gives
$\sum_{k=1}^n(2k-1)^{-1}$ and the logarithm of the radial scale
in~\eqref{eq:appC_BR}. Changing variables from $\kappa/L$ to
$\kappa/\lambda$ adds the zero-shift density times $\log(\lambda/L)$
inside both the charge average and the endpoint derivative.
Taking finite parts at a common proper radius near the nut and a
common $z$ near infinity gives $u(75u+8)/5040$.

\paragraph{The round source.}
Restoring $r_0$ adds $-\ell_3 r_0$ and $\ell_1\ell_2 r_0$ to the
coefficients of $q$ and $q^2$, respectively.
The second has no $\log L/L$ residue, since the
logarithmic part of $r_0$ is proportional to $\log L$ and the charge
moments including the left multiplicity involve only even powers of $L$.
For the first, $\ell_3=-v_q/2+v_q^2/2-v_q^3/6$ has vanishing first
$y$ derivative at both endpoints, so the $L^{-2}$ correction to its
midpoint average vanishes. Its continuum average is $-19/210$.
The $L^{-3}$ coefficient of $\log\Gamma(L+1)-\log\Gamma(L+c)$ in $r_0$
is $-u^2/12$. Including the scalar factor gives the source contribution
$-\tfrac12(-19/210)(-u^2/12)=-19u^2/5040$.

\subsection{Matrix elements and low angular momenta}

Squashing mixes the spin projections in~\eqref{eq:matrixrec}.
In the coupled basis set $k=q_R$, $C=s(s+1)$, $J=j(j+1)$ and $Z=S_3$.
The diagonal entry of $Z$ is $k[\ell(\ell+1)+C-J]/[2\ell(\ell+1)]$
for $\ell>0$ and zero at $\ell=0$. For $p=\ell+1$,
the off-diagonal entries obey
\begin{equation}
 Z_{\ell p}Z_{p\ell}=
 \frac{(p^2-k^2)((j+s+1)^2-p^2)(p^2-(j-s)^2)}{4p^2(2p-1)(2p+1)}.
\end{equation}
A diagonal change of basis leaves the determinant unchanged, so these
products suffice. Define
\[
 A_*=-\frac{\epsilon w(2-x)}{D^2},\quad
 H_*=\frac2x\left(\frac{1+\epsilon x}{D^2}-D^{-1/2}\right),\quad
 I_*=\frac{(1+\epsilon x)^2/D^2-1}{xw}.
\]
Before multiplying entry $(g,h)$ by $x^{h-g}$ the potential is
\begin{equation}
\begin{split}
 U={}&\frac{\epsilon w}{D}[u-x-J(2-x)-C]-\frac{\epsilon^2xw^3}{D^2}
     +A_* k^2+\frac{\ell(\ell+1)-J-C}{x}(D^{-1/2}-1)\\
    &+(H_*-2A_*)kZ+(A_*-H_*+I_*)Z^2.
\end{split}
\end{equation}
The term containing $\ell$ is diagonal. Through cubic order every
entry of $U$ contains $x^{|h-g|}$, so the factor $x^{h-g}$ introduces
no pole at the nut. To change the Jacobi parameter, let $F_z^\alpha$
denote~\eqref{eq:jacobi_slots} with $L$ replaced by $\alpha=L+2h$
at fixed $\beta$. The two identities we need are
\begin{align}
 F_z^\alpha&=p_z F_z^{\alpha+1}+(1-p_z)F_{z-1}^{\alpha+1},&
 p_z&=\frac{(z+\alpha+\beta+1)(z+\alpha+1)}
              {(2z+\alpha+\beta+1)(\alpha+1)},\\
 x F_z^\alpha&=-\frac{\alpha(F_{z+1}^{\alpha-1}-F_z^{\alpha-1})}
                         {2z+\alpha+\beta+1}.
\end{align}
Remaining powers of $x$ use the ordinary three-term Jacobi relation.

Set $a_h=c+h$ and $d=\Delta_s$. Removing the round source from
\eqref{eq:spin_source} and factoring out the common shift at $d$ gives
the rational row multipliers
\begin{equation}
 D_{hi}(t)=\frac{\Gamma(d-t)\Gamma(L+d+t)\Gamma(a_h)\Gamma(L+a_h)}
 {\Gamma(d)\Gamma(L+d)\Gamma(a_h-t-i)\Gamma(L+a_h+t+i)}.
\end{equation}
Form the products $D_i C_i$ with $D_i$ diagonal, then substitute
$\mathcal T$ on the right as in section~\ref{sec:coupled_channels}.
From $\log\det[(\sum_i D_i C_i)(\mathcal T)]$ subtract the log determinant
at the nut. To restore the common factor add
$\sum_{r=1}^3 g_r(L)\Tr(\mathcal T^r)/r!$ at $c=d$. The cubic
coefficient is a polynomial of degree at most three in $k^2$.
For each diagonal entry the charge moments are those of a
representation of dimension $L+2h$.

\paragraph{Low multiplets.}
At small $L$ some of the channels in the generic formula are absent.
Truncate the charge spaces before taking the finite part. The entries
below give the physical value minus the continued generic value in
units of $A_s$.
All corrections for $4\leq L\leq6$ vanish.
\begin{center}
\begin{tabular}{@{}crrr@{}}
\toprule
$s$ & $L=1$ & $L=2$ & $L=3$\\
\midrule
$1/2$ & $0$ & $0$ & $0$\\
$1$ & $1/3$ & $0$ & $0$\\
$3/2$ & $4/3$ & $2/3$ & $0$\\
$2$ & $e(d)$ & $8/3$ & $1$\\
\bottomrule
\end{tabular}
\end{center}
For spin two the exceptional rational function is
\begin{equation}
 e(d)=\frac{2(5d^6+45d^5+165d^4+315d^3+366d^2+288d+136)}
                {3(d+1)^3(d+2)^3}.
\end{equation}
For $L>6$ the generic formulas apply. In particular, the mass
dependence of $e(d)$ survives the polynomial subtraction.

\subsection{Comparison of the angular and covariant determinants}
\label{app:spin_regulator}

\paragraph{Lemma B.1.}
For large positive $\nu$, $\mathcal D_s-A_s$ is a polynomial of
degree at most two in $\mu=\nu^2$.

\emph{Proof.} We first compare third derivatives with the round source
included, then compute the correction for removing it.

\paragraph{The two orders of taking finite parts.}
The third resolvent power in~\eqref{eq:spin_double_trace} has order
$-6$ in four dimensions. On compact interior sets its trace converges
even with small complex powers of the angular weight. This includes
the nut, where the angular generators are smooth rotations.
For $\mathrm{Re}\,p>3$ we may set $q=0$ directly. The finite part in
$p$ then gives the geodesic prescription. The factor of two follows
from $\partial_\mu^3\log(P_s+\mu)=2(P_s+\mu)^{-3}$.

For the reverse order take $\mathrm{Re}\,q$ large. In a block of rank
$n$ use the orbit half-density and proper distance $r$ from the nut.
Normalize the regular matrix $U$ at the nut independently of $\mu$.
At infinity write $U\sim e^{\nu r}a$ and normalize the decaying matrix
by $V\sim e^{-\nu r}\mathbf 1$. For
$W(V,U)=V^\dagger U'-(V')^\dagger U$ we have
\[
 W(V,U)=2\nu a,\qquad
 \partial_r W(V,\partial_\mu U)=V^\dagger U .
\]
The differentiated bracket vanishes at the nut. Multiplication by
$W(V,U)^{-1}$ and a trace give the integral of the complete radial
Green function $G$ up to $R$,
\[
 \int_0^R\Tr G(r,r)\,\dd r
  =\partial_\mu\log\det a+
    n\left(\frac{R}{2\nu}+\frac{1}{4\nu^2}\right)+o(1).
\]
The rank terms come from differentiating $e^{\nu r}$ and its radial
derivative. Two more $\mu$ derivatives give twice the integrated
diagonal of the third resolvent power. The errors still decay exponentially.

For uniformity in $L$ split the collar at $Lz=1$. Positivity of the
angular covariant Laplacian and the lower bound on the density term
give a uniform lower bound on the potential. At large mass the radial
form controls the $H^1$ norm, hence the diagonal by point evaluation.
On $Lz\le1$ the potential differs from its indicial value by $O(Lz)$
by~\eqref{eq:Yspin}. The resolvent identity with the constant potential
bounds the diagonal difference by $O_\nu((Lz)^\delta)$ for $0<\delta<1$.
Exponential decay in proper distance gives the same bound for the cut
at $Lz=1$, also after two $\mu$ derivatives. Subtracting the indicial
diagonal leaves $O_\nu(1+\log L)$ per component at $p=0$ and polynomial
growth nearby. The sum thus converges absolutely for large $\mathrm{Re}\,q$.

Changing from $R$ to $-\log z$ and from $a$ to the coefficient of $w^{3-\Delta}$
adds only multiples of $n$ after mass differentiation. The nut
normalization is independent of $\mu$, and the limiting density and
$D^{-1/2}$ are common to all channels. The continued sum of the
ranks is $\zeta_{Q_B}(q/2)$. Its value at zero vanishes because
$Q_B$ is positive near $b=1$ and the heat trace on a closed
three-manifold has no constant term. This proves the fixed-mode
identity for $\widetilde A_s$.

\paragraph{The possible mixed pole.}
Only a mixed pole can obstruct the exchange of finite parts. For
angular momenta of order $z^{-1}$, compose the kernels of $Q_B^{-q/2}$
and $(P_s+\mu)^{-3}$ at equal radial arguments in normal coordinates
$y'=\exp_y(zv)$. The volume factor $z^{-3}$ cancels the Jacobian
$z^3$, leaving $\dd z/z$ and smooth density factors. The homogeneous
terms of the angular kernel have degrees $q-3+j$ in $y'-y$.
This follows by integrating its local heat kernel against
$t^{q/2-1}/\Gamma(q/2)$. If the rescaled bulk kernel including the
density contributes a term of order $z^i$, the radial integral in
a collar of height $z_*$ is
\[
 \int_0^{z_*} z^{p+q-3+i+j}\frac{\dd z}{z}
  =\frac{z_*^{p+q-3+i+j}}{p+q-3+i+j}.
\]
Thus only $i+j=3$ can give a mixed pole through the origin. The
smooth part of the angular kernel may depend on the global spectrum,
but its Taylor powers of $z$ are independent of $q$. Such terms
have only separate poles in $p$ or $q$, whose finite parts commute.

To justify this expansion under the integral, work in coordinates
$(z'/z,(y'-y)/z)$, where the metric tends to the hyperbolic metric.
On a proper ball of radius $R$, Taylor coefficients of the operator
through order four are bounded by $Ce^{CR}$ while $ze^{C'R}$ is small.
Extend the operator to the hyperbolic model outside a slightly larger
ball. Conjugating the resolvent by $e^{a_0\nu d}$,
where $|\nabla d|\leq1$, costs at most $a_0^2\nu^2$ in the real
part of the quadratic form. For fixed small $a_0$ the mass absorbs
this cost. The resolvent identity across successive extensions and
interior elliptic estimates therefore bound their difference near
the center by $O_\nu(e^{-(a_0\nu-C)R})$, allowing for volume growth.
Up to four insertions of Taylor coefficients and three squashing
derivatives only increase $C$ by a fixed amount. The Taylor
remainders are consequently summable with a factor $z^4$ up to
$ze^{C'R}=\mathrm{const}$. Beyond this radius the exponential bound
itself is $O_\nu(z^4)$ upon increasing the initial mass.

The proper separation at equal height grows at least as
$c_0\log(1+|v|)-C$. The same bound gives any fixed number of
integrable moments in $v$ by taking $\nu$ large enough. At $v=0$
the bulk kernel of order $-6$ is continuously differentiable. We
can thus continue the leading homogeneous distribution through
$q=0$ by subtracting the value of its test function at zero.
At exceptional degrees the homogeneous expansion is understood
meromorphically in $q$. In particular we must eliminate the cubic
part of the integrated weight-three coefficient as a function of
$q$, including its derivatives at zero.

\paragraph{The boundary connection.}
To classify the residue we need the covariant form of $Q_B$.
For the Berger metric~\eqref{eq:berger} use the orthonormal coframe
$e^1=\sigma_1$, $e^2=\sigma_2$, $e^3=\sqrt b\,\sigma_3$. Its dual is
$e_{1,2}=2iJ_{1,2}$, $e_3=(2i/\sqrt b)J_3$. The relations
$[J_1,J_2]=iJ_3$ and cyclic permutations give
\begin{equation}
[e_1, e_2] = -2\sqrt{b}\,e_3, \qquad
[e_2, e_3] = -\frac{2}{\sqrt{b}}\,e_1, \qquad
[e_3, e_1] = -\frac{2}{\sqrt{b}}\,e_2.
\end{equation}
The Koszul formula
$2\langle\nabla^\gamma_{e_a}e_b,e_c\rangle
=\langle[e_a,e_b],e_c\rangle-\langle[e_b,e_c],e_a\rangle
+\langle[e_c,e_a],e_b\rangle$
gives $\nabla^\gamma_{e_a}e_b=-\omega_a\varepsilon_{abc}e_c$
(no sum on $a$), with
\begin{equation}
\omega_1 = \omega_2 = \sqrt{b}, \qquad \omega_3 = \frac{2-b}{\sqrt{b}},
\end{equation}
and $R_\gamma=2(4-b)$. On $E_s=\mathrm{Sym}^{2s}S_-$ the Hermitian
generators obey $[S_1,S_2]=iS_3$. With $T_i=-iS_i$ we have
$[T_1,T_2]=T_3$, and the induced connection is
\begin{equation}
\nabla^\gamma_i = e_i - \omega_i T_i \qquad (\text{no sum on } i),
\end{equation}
so $\nabla^\gamma_{e_a}T_b=-\omega_a[T_a,T_b]=-\omega_a\varepsilon_{abc}T_c$.
The map $e_i\mapsto T_i$ is parallel, $\nabla^\gamma(e^i\otimes T_i)=0$.

The parallel shift $\mathcal A_i=\sqrt b\,T_i$ cancels the spin
connection in the two transverse directions. Hence
\begin{equation}
\nabla^\gamma_1 + \mathcal{A}_1 = 2i J_1, \qquad
\nabla^\gamma_2 + \mathcal{A}_2 = 2i J_2, \qquad
\nabla^\gamma_3 + \mathcal{A}_3 = \frac{2i}{\sqrt{b}}\bigl[J_3 + (1-b)S_3\bigr].
\end{equation}
Since $\nabla^\gamma_{e_i}e_i=0$ for each $i$, we obtain
\begin{align}
-\bigl(\nabla^\gamma_i + \mathcal{A}_i\bigr)^2
&= 4J_1^2 + 4J_2^2 + \frac{4}{b}\bigl[J_3 + (1-b)S_3\bigr]^2 \nonumber\\
&= 4\boldsymbol{J}^2 + 4(b^{-1}-1)(J_3 + S_3)^2 + 4(b-1) S_3^2.
\end{align}
The potential $V_B=1+4(1-b)S_3^2$ cancels the last spin term and
supplies the constant in~\eqref{eq:QB_covariant}.

\paragraph{Which boundary integrals can occur?}
Rotations preserve the rescaled normal problem. Chirality allows the
orientation tensor. Since $\mathcal A$ is parallel, its only addition
to the intrinsic curvature is $[\mathcal A_i,\mathcal A_j]$.
Equation~\eqref{eq:fg} has no linear term and the boundary Ricci tensor
fixes $\gamma_{(2)}$. We can thus list the data by weight.
\begin{itemize}
\item \emph{Weight zero.} The metric $\gamma_{ij}$, the volume form
$\varepsilon_{ijk}$ and the parallel tensor $e_0^i\otimes T_i$.
The latter comes from the leading term $-z^{-1}e_0^i\otimes T_i$
of the bulk shift $-\mathcal K_{ij}e^i\otimes T^j$.
\item \emph{Weight one.} The parallel shift $\mathcal A_i=\sqrt b\,T_i$
and the derivative $\nabla^\gamma_i$.
\item \emph{Weight two.} The Ricci tensor $R^\gamma_{ij}$ and
$V_B=1+4(1-b)S_3^2$.
\item \emph{Weight three.} The traceless tensor $\gamma_{(3)ij}$
and the subleading shift
$-\mathcal K_{(3)ij}T^j\propto\gamma_{(3)ij}T^j$.
\end{itemize}
The three partitions of weight three exhaust the possibilities.
\begin{enumerate}
\item \emph{Weight three.} The only metric trace is
$\mathrm{tr}_{\gamma_0}\gamma_{(3)}=0$. The parity-odd contraction
$\varepsilon^{ijk}\nabla^\gamma_i R^\gamma_{jk}$ vanishes by symmetry.
Inserting $\gamma_{(3)ij}$ or $\mathcal K_{(3)ij}T^j$ in a fiber
trace gives the same zero since $\mathrm{tr}(T^iT^j)\propto\gamma^{ij}$.
A derivative of $V_B$ contracted with parallel tensors integrates to zero
on the closed boundary.
\item \emph{Weights two and one.} The parallel field
$\mathcal A_k=\sqrt b\,T_k$ supplies one factor of $\sqrt b$.
With $R^\gamma_{ij}$, rotation invariance of the fiber trace selects
the Ricci scalar. With $V_B$, all the remaining generators contract
to an invariant endomorphism. By Schur's lemma this is a scalar on
$E_s$. The two integrals are thus proportional to
$\int\sqrt b\,R_\gamma\,\dd\mathrm{vol}_\gamma$ and
$\int\sqrt b\,\mathrm{tr}\,V_B\,\dd\mathrm{vol}_\gamma$.
\item \emph{Three weights of one.} Contracting three copies of
$\mathcal A_i$ with parallel tensors gives a constant times
$\int b^{3/2}\,\dd\mathrm{vol}_\gamma$.
\end{enumerate}
The volume scales as $\sqrt b$, $R_\gamma=2(4-b)$ and
$\mathrm{tr}\,V_B=(2s+1)[1+\tfrac43(1-b)s(s+1)]$. The three
integrals in~\eqref{eq:three_invariants} are consequently polynomials
of degree at most two in $b$. Although the coefficients can depend
on $\mu$ and $q$, the cubic part vanishes identically in $q$.
Thus the two finite parts commute at cubic order and
$\partial_\mu^3(\mathcal D_s-\widetilde A_s)=0$.

\paragraph{Restoring the round source.}
It remains to bound the degree of $\widetilde A_s-A_s$. The round
logarithm contributes only through the deformed angular weight. Put
$a_h=c+h$, $d_h=1+2h$. By~\eqref{eq:spin_source} the logarithm
in row $h$ is
\[
 r_h(L)=\log\frac{\Gamma(L+d_h)}{\Gamma(L+a_h)}
         +\log\frac{\Gamma(2\nu)}{\Gamma(a_h)} .
\]
For $v=4k^2/L^2$ the weight contributes
\[
 \cub(\lambda/L)^{-q}=q f(v)+q^2 g(v)+O(q^3),\qquad
 f(v)=\frac v2-\frac{v^2}2+\frac{v^3}6,\quad
 g(v)=-\frac{v^2}4+\frac{v^3}8 .
\]
Only a simple pole from $L^{-1}$ or a double pole from
$L^{-1}\log L$ can survive. In particular changing a finite
number of shells makes no difference here. For the full multiplet
write $M_h[f]=L\sum_{k=-j-h}^{j+h} f(4k^2/L^2)$. The even
power sums give
\[
 M_h[f]=\frac{19}{210}L^2+\frac h3L+O(L^{-2}),\qquad
 [L^{-1}]M_h[g]=h^3-\frac h4 .
\]
The missing constant and $L^{-1}$ terms in $M_h[f]$ follow from
$f'(1)=f''(1)=0$. In particular the $L$-independent gamma functions
in $r_h$ drop out, although they depend on the mass.

Let $B_n(x)$ be the Bernoulli polynomials. Stirling expansion gives
the coefficient of $\log L$ in $r_h$ as $d_h-a_h$ and that of
$L^{-n}$ as
\[
 r_{n,h}=\frac{(-1)^{n+1}}{n(n+1)}
          \big[B_{n+1}(d_h)-B_{n+1}(a_h)\big].
\]
Since $-\zeta'(1+q)=q^{-2}+O(1)$, the complete correction is
\[
 \widetilde A_s-A_s
 =\sum_{h=-s}^s\left[
 \frac{19}{210}r_{3,h}+\frac h3r_{2,h}
 +\left(h^3-\frac h4\right)(d_h-a_h)\right].
\]
This has degree at most four in $\nu$. Under
$(h,\nu)\mapsto(-h,-\nu)$ we have $a_h\mapsto1-a_h$.
By $B_n(1-x)=(-1)^n B_n(x)$ the sum is even in $\nu$, hence at most
quadratic in $\mu$. This proves the lemma. At $s=0$ the correction
$-19u^2/2520$ is twice the real-scalar result.

\subsection{Explicit sums for spins one half through two}

The same values of $U=L(L-1)$ give the poles of the rational
differences for spinning fields. For example, with
$u=(\Delta-1)(\Delta-2)$, the functions $G_3$ for a Majorana fermion
and a vector are
\begin{equation}
\begin{aligned}
G_3^{(1/2)}(L) &= -\frac{\nu^4(\nu^2 - 9)(\nu^2 - 1)^3(U - 11)}{315\,U^2(U-2)^2}, \\
G_3^{(1)}(L) &= -\frac{u^3(u - 6)(U - 11)(u^2 - 12u - 12)}{210\,U^2(U-2)^2}.
\end{aligned}
\end{equation}

In the normalization of~\eqref{eq:spin_result} the four polynomials
removed by decoupling are
\begin{equation}
\begin{aligned}
\Pi_{1/2}(\nu) &= -\frac{1}{20}\bigl(1680\nu^4 - 3120\nu^2 - 11629\bigr), &
\Pi_1(\nu) &= -\frac{3}{10}\bigl(420\nu^4 - 1830\nu^2 + 40649\bigr), \\
\Pi_{3/2}(\nu) &= -\frac{1}{10}\bigl(1680\nu^4 - 13200\nu^2 + 847511\bigr), &
\Pi_2(\nu) &= -\frac{1}{2}\bigl(420\nu^4 - 5190\nu^2 + 621029\bigr).
\end{aligned}
\label{eq:Pi_s_poly}
\end{equation}

Set $\Delta_s=\Delta-1-s$. For each spin the first expression
comes from the subtracted angular sum and the last from the scalar kernel.
\begin{align}
-\pi^4\tau_{1/2}(\Delta) &= 1 + 180\Delta_{1/2} + 393\Delta_{1/2}^2 - 84\Delta_{1/2}^3 - 174\Delta_{1/2}^4 \nonumber\\
&\quad + 12\Delta_{1/2}\bigl(15\Delta_{1/2}^4 - 40\Delta_{1/2}^2 + 9\bigr)\,\psi'(\Delta_{1/2}) \nonumber\\
&\quad + 6\Delta_{1/2}^2(\Delta_{1/2}^2 - 1)(\Delta_{1/2}^2 - 9)\,\psi''(\Delta_{1/2}) \nonumber\\
&= \pi^4\bigl[K(\Delta - \tfrac12) + K(\Delta + \tfrac12)\bigr],
\label{eq:tau_majorana}
\\[6pt]
\pi^4\tau_1(\Delta) &= -501 - 1629\Delta_1 - 1431\Delta_1^2 - 774\Delta_1^3 - 261\Delta_1^4 \nonumber\\
&\quad + 27(2\Delta_1 + 1)\bigl(5\Delta_1^4 + 10\Delta_1^3 + 15\Delta_1^2 + 10\Delta_1 - 12\bigr)\,\psi'(\Delta_1) \nonumber\\
&\quad + 9\Delta_1(\Delta_1 - 2)(\Delta_1 + 1)(\Delta_1 + 3)(\Delta_1^2 + \Delta_1 + 3)\,\psi''(\Delta_1) \nonumber\\
&= \pi^4\bigl[K(\Delta - 1) + K(\Delta) + K(\Delta + 1)\bigr],
\label{eq:tau_proca}
\\[6pt]
-\pi^4\tau_{3/2}(\Delta) &= -348\Delta_{3/2}^4 - 1896\Delta_{3/2}^3 - 6882\Delta_{3/2}^2 - 14184\Delta_{3/2} - 14938 \nonumber\\
&\quad - \frac{8640}{\Delta_{3/2}} - \frac{3240}{\Delta_{3/2}^2} - \frac{720}{\Delta_{3/2}^3} \nonumber\\
&\quad + 24(\Delta_{3/2} + 1)\bigl(15\Delta_{3/2}^4 + 60\Delta_{3/2}^3 + 200\Delta_{3/2}^2 + 280\Delta_{3/2} + 89\bigr)\,\psi'(\Delta_{3/2}) \nonumber\\
&\quad + 12(\Delta_{3/2} - 1)(\Delta_{3/2} + 1)^2(\Delta_{3/2} + 3)(\Delta_{3/2}^2 + 2\Delta_{3/2} + 10)\,\psi''(\Delta_{3/2}) \nonumber\\
&= \pi^4\bigl[K(\Delta - \tfrac32) + K(\Delta - \tfrac12) + K(\Delta + \tfrac12) + K(\Delta + \tfrac32)\bigr],
\label{eq:tau_rs}
\\[6pt]
\pi^4\tau_2(\Delta) &= -435\Delta_2^4 - 3450\Delta_2^3 - 17670\Delta_2^2 - 50895\Delta_2 - 78305 \nonumber\\
&\quad - \frac{8640}{\Delta_2 + 1} - \frac{3240}{(\Delta_2 + 1)^2} - \frac{720}{(\Delta_2 + 1)^3}
- \frac{51840}{\Delta_2} - \frac{25920}{\Delta_2^2} \nonumber\\
&\quad + 15(2\Delta_2 + 3)\bigl(15\Delta_2^4 + 90\Delta_2^3 + 425\Delta_2^2 + 870\Delta_2 + 684\bigr)\,\psi'(\Delta_2) \nonumber\\
&\quad + 15\Delta_2(\Delta_2 + 3)\bigl(\Delta_2^4 + 6\Delta_2^3 + 32\Delta_2^2 + 69\Delta_2 + 54\bigr)\,\psi''(\Delta_2) \nonumber\\
&= \pi^4\sum_{h=-2}^{2} K(\Delta + h).
\label{eq:tau_fp}
\end{align}
To verify each equality, use
$\psi^{(n)}(z+1)=\psi^{(n)}(z)+(-1)^n n!/z^{n+1}$ to reduce the shifted
arguments to $\Delta_s$. The recurrence generates precisely the
rational terms needed for agreement at finite mass.

\section{Direct evaluation of the gauge determinants}
\label{app:graviton_data}

We evaluate the four terms of~\eqref{eq:four_terms_preview} separately.
The angular sum requires special treatment of the lowest harmonics.
The Mellin integral and wall terms instead depend on the high-frequency
expansion. We give both calculations in the same orbit frame.

\subsection{The radial Einstein equations}

For the operators of section~\ref{sec:direct_grav} use an unnormalized
ladder basis. A component with fiber weight $w_{\rm f}$ and total
charge $q_R$ has orbital weight $k=q_R-w_{\rm f}$. The left multiplicity
is $L=2j+1$ and the ladders act by
\begin{equation}
J_+|k\rangle = (j-k)|k+1\rangle, \qquad J_-|k\rangle = (j+k)|k-1\rangle.
\end{equation}

By~\eqref{eq:intertwiners_main}, at zero spectral shift we can take the
quotient of the regular transverse traceless solutions by transverse
ghosts $Pv$. This quotient consists of linearized Einstein metrics
modulo diffeomorphisms. Use synchronous gauge $\mathfrak h_{s\mu}=0$,
$H_i=\partial_s\log a_i$, $a_1=a_2=a$ and $H=\sum_i H_i$. In the
orthonormal orbit frame the equation is
\begin{equation}
\begin{aligned}
\mathfrak{h}''_{ij} + H\mathfrak{h}'_{ij} &= -\nabla_\gamma^2 \mathfrak{h}_{ij} - 2R^\gamma_{ikjl}\mathfrak{h}^{kl} + \nabla^\gamma_i \mathfrak{p}_j + \nabla^\gamma_j \mathfrak{p}_i \\
&\quad + (H_i - H_j)^2\mathfrak{h}_{ij} - H_i\delta_{ij}\,\mathrm{tr}\,\mathfrak{h}',
\qquad \mathfrak{p} \equiv \mathrm{div}_\gamma \mathfrak{h} - \tfrac{1}{2}\dd\,\mathrm{tr}\,\mathfrak{h},
\end{aligned}
\label{eq:appC_einstein_radial}
\end{equation}
supplemented by the Hamiltonian and momentum constraints, which select the regular physical subspace at the nut and propagate radially by the linearized Bianchi identity. On the squashed $S^3$ orbits, the intrinsic covariant derivative and sectional curvatures are
\begin{equation}
\begin{aligned}
a_3\nabla^\gamma_i &= 2i\bigl(\sqrt{D},\sqrt{D},1\bigr)_i J_i - (D, D, 2-D)_i R_i,\\
a_3^2 R^\gamma_{1212} &= 4D - 3D^2, \qquad a_3^2 R^\gamma_{1313} = a_3^2 R^\gamma_{2323} = D^2,
\end{aligned}
\end{equation}
where $R_i$ are the $SO(3)$ fiber rotation generators.

At the round point $\epsilon = 0$, eq.~\eqref{eq:appC_einstein_radial} maps any monomial $x^n$ to just two powers through
\begin{equation}
\mathsf{M}(n) = n^2 + n(1 + \mathcal{T}) - V(1), \qquad \mathsf{N}(n) = -n^2 + n(1 + \mathcal{T}) + V(1),
\end{equation}
where $V$ collects the angular and curvature terms of eq.~\eqref{eq:appC_einstein_radial} multiplied by $a_3^2/4$ and $\mathcal{T}\mathfrak{h} = \tfrac{1}{2}I\,\mathrm{tr}\,\mathfrak{h}$. For fixed $(j, q_R)$, the radial system forms a finite charge block: blocks with $|q_R| \ge j-1$ (near the ends of $|q_R| \le j+2$) are edge blocks, while $|q_R| \le j-2$ are interior blocks. In any interior charge block, the indicial determinant is proportional to
\begin{equation}
\det \mathsf{M}(n) \propto n^3(n+1)^2(2n+1)(n+j)(n-j+1)^2(n-j-1)(n+j+2)^2.
\end{equation}
The physical seeds are the trace-free round harmonics $v_\pm \in \ker \mathsf{M}(j\pm 1)$, with round columns $x^k\bigl[1 - kx/(k+1)\bigr]v_\pm$ for $k = j\pm 1$. At order $r$ in $\epsilon$, the expansion coefficients solve
\begin{equation}
\mathsf{M}(n)\mathfrak{h}_n = s_n - \mathsf{N}(n-1)\mathfrak{h}_{n-1}
\label{eq:appC_recurrence}
\end{equation}
with a polynomial source $s_n$, terminating at radial degrees $1\text{--}5$, $2\text{--}7$, and $3\text{--}9$ (after stripping $x^{j-1}$) at orders $r = 1, 2, 3$ in the exact rational function field $\mathbb{Q}(j, q_R)$.

As an exact finite-squashing check of the linearized Einstein system, in the complex spatial basis $e_\pm \equiv e_1 \pm i e_2$ the next-to-extremal charge block $q_R = j+1$ admits a gauge-invariant combination $Y_{j+1} \propto -(j+1-D)\mathfrak{h}_{++}/j + \sqrt{D}\,\mathfrak{h}_{+3}$ whose nut-normalized regular solution is
\begin{equation}
Y_{j+1} = e^{(j+1)t_{\mathrm{c}}}\,\frac{D + (j+1)(1-x)}{j+2}, \qquad \dd t_{\mathrm{c}} = \frac{\dd x}{xD},
\label{eq:appC_Y}
\end{equation}
which satisfies the unexpanded radial equation identically for every $b = 1+\epsilon > 0$.

\subsection{Edge blocks, Killing blocks, and the angular sum \texorpdfstring{$A$}{A}}

\paragraph{Exact $q_R = j+2$ edge block.}
At $q_R=j+2$ only $\mathfrak h_{++}$, built from $e_+=e_1+i e_2$,
survives. A ghost would require orbital weight $j+1$. The trace and
divergence also vanish since their target fibers lack this weight.
Synchronous and de~Donder gauges therefore coincide. Set $q_*=j+2$ and
$\dd t_{\rm c}=\dd x/(xD)$ with $t_{\rm c}-\log x\to0$ at the nut.
With $\alpha_{\rm c}=\partial_{t_{\rm c}}\log a^2=D(1+x)/(1-x)$
the single channel obeys
\begin{equation}
f_{t_{\mathrm{c}} t_{\mathrm{c}}} + \alpha_{\mathrm{c}}\, f_{t_{\mathrm{c}}} - (q_*^2 - q_* D)f = 0.
\end{equation}
Using $2\partial_{t_{\mathrm{c}}}[(1-x)/x] + (\alpha_{\mathrm{c}} + D)(1-x)/x = 0$ and $D + \tfrac{1}{2}(1-x)\partial_x D = b$, the nut-normalized regular solution at arbitrary finite squashing is
\begin{equation}
\begin{aligned}
f &= e^{q_* t_{\mathrm{c}}}\left[\frac{1-x}{x} + \frac{b}{q_*}\right], \qquad f(1) = \frac{b}{q_*}\,e^{q_* T_b},\\
T_b &\equiv t_{\mathrm{c}}(1) = -\epsilon\int_0^1 \frac{2-x}{D}\,\dd x = -\alpha_\epsilon\,\mathrm{artanh}\,\alpha_\epsilon - \tfrac{1}{2}\log b, \qquad \alpha_\epsilon^2 \equiv \frac{\epsilon}{b},
\end{aligned}
\label{eq:appC_edge}
\end{equation}
with radial-shift expansion $T_b = -\tfrac{3}{2}\epsilon + \tfrac{11}{12}\epsilon^2 - \tfrac{7}{10}\epsilon^3 + O(\epsilon^4)$. At $b = 1$, eq.~\eqref{eq:appC_edge} reduces to $f = x^{q_*-1}[1 - (q_*-1)x/q_*]$, the round column. The $1\times 1$ source matrix gives $\log[f(1)/f_{\mathrm{round}}(1)] = \log b + q_* T_b$. Proper-distance normalization at the nut contributes a factor $b^{p_{\mathrm{norm}}}$, where $p_{\mathrm{norm}} = \sum k + n_{\mathrm{phys}} - n_{\mathrm{gauge}}$ counts the nut powers $b^k$ of the physical columns plus one factor of $b$ per excess column, giving here $p_{\mathrm{norm}} = (q_*-1) + 1 - 0 = q_*$. The complete edge-block contribution is thus
\begin{equation}
c_{\mathrm{edge}}(q_R) = q_R T_b + (q_R + 1)\log b
\end{equation}
at $q_R = q_* = j+2$. The perturbative recurrence~\eqref{eq:appC_recurrence} yields the same formula for all four upper edge blocks $q_R = j-1, j, j+1, j+2$ through $O(\epsilon^3)$ (and eq.~\eqref{eq:appC_Y} confirms it at finite $\epsilon$ for $q_R = j+1$).

\paragraph{Source determinant and worked example at $L = 5$.}
To form the boundary source matrix $S(\epsilon)=\sum_{r\geq0}\epsilon^rS_r$,
append the symmetrized boundary gradients of the residual transverse
ghosts and the trace column to the regular physical columns. The ghost
characteristic cancels the change of basis on the gauge columns.
With $\mathcal S_r=S_0^{-1}S_r$, the first three coefficients of
$\log\det(S_0^{-1}S)$ are
\begin{equation}
\mathcal{C}_1 = \mathrm{tr}\,\mathcal{S}_1, \qquad
\mathcal{C}_2 = \mathrm{tr}\!\left(\mathcal{S}_2 - \tfrac{1}{2}\mathcal{S}_1^2\right), \qquad
\mathcal{C}_3 = \mathrm{tr}\!\left(\mathcal{S}_3 - \mathcal{S}_1\mathcal{S}_2 + \tfrac{1}{3}\mathcal{S}_1^3\right).
\label{eq:appC_cumulants}
\end{equation}
As a check on the block-by-block evaluation, the lowest generic shell with an interior block, $L = 5$ ($j = 2$, interior block $q_R = 0$, edge blocks $q_R = 1, \dots, 4$), gives $C_5 = -\tfrac{1460}{147}$, in agreement with the general formula~\eqref{eq:appC_CL} below and with an independent evaluation in de~Donder gauge (transverse-traceless tensors against transverse ghosts).

\paragraph{Low harmonics $L \le 4$ and Killing blocks.}
For $j \le \tfrac{3}{2}$ ($L \le 4$) there are no interior blocks, and two exceptional features arise:
\begin{enumerate}
\item \emph{Killing blocks.} Of the ten round Killing vectors,
four survive squashing. They generate $U(1)_R$ at $(j,q_R)=(0,0)$ and
$SU(2)_L$ at $(1,0)$. The broken generators are two rotations at
$(0,\pm1)$ and four nut translations at $(\tfrac12,\pm\tfrac12)$.
All ten solve the transverse ghost equation at $\kappa^2=0$. Their
boundary values are conformal Killing vectors. At $\epsilon=0$ their
gauge columns vanish for $j=0,1$ and are pure trace for $j=\tfrac12$.
The corresponding round source matrices have sizes $1\times2$,
$2\times3$, $3\times4$ and $4\times5$, each with one redundant column.

For a broken generator the continued ghost $V_\epsilon$ gives the
regular Einstein solution $\mathcal L_{V_\epsilon}g_\epsilon/\epsilon$.
For an unbroken generator the Lie derivative vanishes at every
$\epsilon$. In particular the $(0,0)$ solution is the squashing
deformation $\partial_\epsilon g_\epsilon$, which changes the integrated
Weyl invariant by $\partial_\epsilon\int W^2=64\pi^2\epsilon$.
Direct calculation in de~Donder gauge gives equal tensor and ghost
logarithms through cubic order in all four sectors. They enter $2F$
with opposite signs. In the $(0,0)$ block each logarithm is $\log b$.

At $j = 0$ ($L = 1$), this cancellation follows analytically at finite squashing. There are five transverse-traceless tensor channels ($q_R = \pm 2, \pm 1, 0$, weight $+1$ in $2F$) and three transverse vector ghost channels ($q_R = \pm 1, 0$, weight $-1$ in $2F$), leaving $5 - 3 = 2$ net modes. Let $\Upsilon(x)$ denote the nut-normalized radial profile of the horizontal ($e_1, e_2$) transverse ghost in $q_R = \pm 1$, and let $d_b \equiv \int_0^1 (\dd s - \dd s|_{\epsilon=0})$ denote the finite proper radial shift between the squashed and round fillings (integrable at both $x = 0$ and $x = 1$). Relative to round $\AdS$, the growing source ratios are $b^2 e^{2T_b}$ ($q_R = \pm 2$), $\sqrt{b}\,\Upsilon(1)$ ($q_R = \pm 1$, tensor), and $b$ ($q_R = 0$, tensor), against $\sqrt{b}\,e^{-d_b}\Upsilon(1)$ ($q_R = \pm 1$) and $b\,e^{-d_b}$ ($q_R = 0$) for the ghosts, whose radial growth exponent exceeds the tensor's by $1$. Conjugating the radial operators to Schr\"odinger form via the density factor $(a^2 a_3)^{1/2} \sim 2\sqrt{2}\,b\,w^{-3/2} \propto b\,e^{3s_{\mathrm{round}}/2}$ and holding the outer proper radial cutoff fixed shifts each net mode by $b\,e^{-3d_b/2}$, contributing an overall outer Schr\"odinger factor $(b\,e^{-3d_b/2})^2 = b^2 e^{-3d_b}$ across the two net modes. Multiplying the tensor-to-ghost product $(b^2 e^{2T_b})^2 (e^{d_b})^2 e^{d_b} = b^4 e^{4T_b} e^{3d_b}$ by $b^2 e^{-3d_b}$ cancels both $\Upsilon(1)$ and $d_b$ identically, leaving only the $q_R = \pm 2$ edge blocks:
\begin{equation}
\begin{aligned}
2F_{j=0}(b) - 2F_{j=0}(1) &= 6\log b + 4T_b,\\
F_{j=0} &= 2\bigl(\log b - \alpha_\epsilon\,\mathrm{artanh}\,\alpha_\epsilon\bigr) = \frac{1}{3}\epsilon^2 - \frac{2}{5}\epsilon^3 + O(\epsilon^4).
\end{aligned}
\label{eq:appC_j0}
\end{equation}
Because Killing vectors grow toward the conformal boundary and the Dirichlet operators remain gapped near $\epsilon = 0$, no normalizable zero modes arise in these sectors.

\item \emph{Degeneracy at $j=1$.} The lower root $n=j-1$
coincides with the triple root $n=0$. For $q_R=1,2$ a vector in
$\ker\mathsf M(0)\cap\ker\mathcal T$ has a round boundary column
in the span of the gauge columns. Only the upper seed is physical,
as $j-2$ tensor harmonics require $j\geq2$.
\end{enumerate}

All remaining blocks with $L \le 4$ are standard edge blocks, confirmed independently by the fixed-$j$ synchronous recurrence and by direct de~Donder evaluation. With active upper edge sets $\mathcal{E}_0 = \{2\}$, $\mathcal{E}_{1/2} = \{\tfrac{3}{2}, \tfrac{5}{2}\}$, $\mathcal{E}_1 = \{1,2,3\}$, and $\mathcal{E}_{3/2} = \{\tfrac{1}{2}, \tfrac{3}{2}, \tfrac{5}{2}, \tfrac{7}{2}\}$,
\begin{equation}
F_L = L\sum_{q_R \in \mathcal{E}_j}\bigl[q_R T_b + (q_R + 1)\log b\bigr] = L^2\bigl(2T_b + 3\log b\bigr), \qquad
C_L = -\frac{2}{5}L^2 \qquad (1 \le L \le 4).
\label{eq:appC_low}
\end{equation}
Note that $L = 4$ contains no Killing block and is already generic.

\paragraph{General shell function $C_L$ and analytic continuation to $A$.}
Summing the general interior-block rational functions over $q_R$ via Bernoulli polynomials and adding the four edge blocks gives a vanishing linear coefficient at every $L$, a quadratic coefficient (for $L \ge 5$)
\begin{equation}
C_L^{(2)} = \frac{L^3}{40} + \frac{51L}{40} + \frac{9}{L} - \frac{147}{5(L+1)} + \frac{12}{(L+1)^2} + \frac{117}{10(L+2)} - \frac{6}{(L+2)^2},
\label{eq:appC_C2L}
\end{equation}
whose simple-pole residues sum to $9 - \tfrac{147}{5} + \tfrac{117}{10} = -\tfrac{87}{10}$ (matching $-\zeta_{2F}^{\mathrm{grav}}(0)|_{\epsilon^2}$ of ref.~\cite{BDHRZ23}), and a cubic coefficient
\begin{equation}
C_L = -\frac{L^3}{30} - \frac{269L}{210} - \frac{300}{7L} + \frac{1440}{7(L+1)} - \frac{1980}{7(L+2)} + \frac{144}{L+3} - \frac{24}{L+4}
\label{eq:appC_CL}
\end{equation}
valid for every $L \ge 2$ (evaluating eq.~\eqref{eq:appC_CL} at $L = 2, 3, 4$ reproduces $-\tfrac{8}{5}, -\tfrac{18}{5}, -\tfrac{32}{5}$ of eq.~\eqref{eq:appC_low}, whereas at $L = 1$ it gives $\hat C_1 = -\tfrac{22}{5}$ instead of the exact $C_1 = -\tfrac{2}{5}$, a shift of $+4$). The simple-pole residues of eq.~\eqref{eq:appC_CL} sum identically to zero, so analytically continuing $\sum_{L\ge 1} L^{-q} C_L$ with $\zeta(-3) = \tfrac{1}{120}$, $\zeta(-1) = -\tfrac{1}{12}$, the convergent harmonic pole sum, and the $L = 1$ correction $C_1 - \hat C_1 = +4$ produces
\begin{equation}
A \equiv \FP_{q=0}\sum_{L\ge 1} L^{-q} C_L = \frac{218683}{25200}.
\label{eq:appC_A}
\end{equation}

\subsection{Bulk Mellin correction \texorpdfstring{$M$}{M} and Riccati polynomials}

At nonzero spectral parameter $\kappa^2$, introduce the WKB ratios $v = \kappa/L$ and $u_q = 2k/L$ (note $k = q_R - w_{\mathrm{f}}$, so $u_q = 2q_R/L + O(L^{-1})$) and conjugate each radial operator by $(a^2 a_3)^{1/2}$. The radial differential operator takes the form
\begin{equation}
-\partial_s^2 + L^2 g_{\mathrm{wkb}}^2 + L M_{\mathrm{lin}} + N_{\mathrm{wkb}}, \qquad
g_{\mathrm{wkb}}^2 \equiv v^2 + a^{-2} + \bigl(a_3^{-2} - a^{-2}\bigr)u_q^2,
\end{equation}
with $M_{\mathrm{lin}}$ and $N_{\mathrm{wkb}}$ independent of $L$. Its outward matrix logarithmic derivative $\mathcal{Y} = L g_{\mathrm{wkb}} + \mathcal{Y}_0 + L^{-1}\mathcal{Y}_1 + L^{-2}\mathcal{Y}_2 + L^{-3}\mathcal{Y}_3 + \dots$ satisfies the Riccati hierarchy (primes denoting $\partial_s$)
\begin{equation}
\begin{aligned}
2g_{\mathrm{wkb}}\mathcal{Y}_0 &= M_{\mathrm{lin}} - g_{\mathrm{wkb}}', &
2g_{\mathrm{wkb}}\mathcal{Y}_1 &= N_{\mathrm{wkb}} - \mathcal{Y}_0' - \mathcal{Y}_0^2,\\
2g_{\mathrm{wkb}}\mathcal{Y}_2 &= -\mathcal{Y}_1' - \{\mathcal{Y}_0, \mathcal{Y}_1\}, &
2g_{\mathrm{wkb}}\mathcal{Y}_3 &= -\mathcal{Y}_2' - \{\mathcal{Y}_0, \mathcal{Y}_2\} - \mathcal{Y}_1^2.
\end{aligned}
\label{eq:appC_riccati}
\end{equation}
Let $\mathfrak{M}(v)$ denote the total $O(L^{-1})$ coefficient of the full-bundle weighted characteristic (traceless tensor $+\tfrac{1}{2}$, trace $+\tfrac{1}{2}$, vector ghost $-1$, net weighted rank $\tfrac{9}{2} + \tfrac{1}{2} - 4 = 1$): it is assembled from the charge average of $\mathrm{tr}\,\mathcal{Y}_3$, the Euler--Maclaurin endpoint derivative difference of $\mathrm{tr}\,\mathcal{Y}_1$ with weight $-\tfrac{1}{12}$, and the third-derivative endpoint difference of $g_{\mathrm{wkb}}$ with weight $\tfrac{7}{720}$ times the weighted rank. As shown in appendix~\ref{app:wall_removal}, this term contributes $-\FP\int_0^\infty \mathfrak{M}(v)\,\dd v/v$ relative to the continued $\kappa^2 = 0$ sum.

Set $g_*=(1-x)/(2\sqrt{x})$ and $\xi_v=g_*(v^2+g_*^2)^{-1/2}$.
Individual Riccati coefficients can contain even powers of $\xi_v$,
as in the scalar $\mathcal Y_0=-g_{\mathrm{wkb}}'/(2g_{\mathrm{wkb}})$.
For the trace, formally reverse $L$ and $u_q$ together, keeping $k$
fixed. Each closed ladder path traverses a link $k'\leftrightarrow k'+1$
equally often in both directions. Its paired factor
$j(j+1)-k'(k'+1)$ is invariant since $j(j+1)=(L^2-1)/4$.
Reversing the square-root branch of $g_{\mathrm{wkb}}$ as well
preserves the leading $L g_{\mathrm{wkb}}$ and hence the traced
Riccati solution.
Thus the traced coefficients at $L^{-1}$ and $L^{-3}$ change sign
under simultaneous reversal of $u_q$ and $\xi_v$. The symmetric charge
average and the odd-derivative endpoint differences retain only the
even part in $u_q$, leaving odd powers of $\xi_v$. Using the Mellin identity
\begin{equation}
-\FP\int_0^\infty \xi_v^{2n+1}\,\frac{\dd v}{v} = \sum_{m=1}^{n}\frac{1}{2m-1} + \frac{1}{2}\log x - \log(1-x),
\end{equation}
the $v$-integral yields the radial integrand $R_r(x) + B_r(x)\bigl[\tfrac{1}{2}\log x - \log(1-x)\bigr]$ at order $\epsilon^r$, with exact rational functions
\begin{equation}
\begin{aligned}
B_0 &= -\frac{4(4x^2-3x+4)}{(1-x)^4}, \qquad
B_1 = -\frac{8(2x^4-8x^3+16x^2-x+6)}{3(1-x)^4},\\
B_2 &= -\frac{2x(209x^6-1256x^5+3145x^4-4160x^3+2995x^2-1064x+281)}{15(1-x)^4},\\
B_3 &= \frac{8}{105}x^2(1-x)^2(2x-1),\\
R_0 &= \frac{9247x^4-220316x^3-214014x^2-220316x+9247}{5040\,x(1-x)^4},\\
R_3 &= \frac{1}{11025(1-x)^4}\bigl(251701x^9-2139234x^8+7630428x^7-14825950x^6+16858010x^5\\
&\qquad -11008626x^4+3562644x^3-208538x^2-191835x+14700\bigr),
\end{aligned}
\label{eq:appC_BR}
\end{equation}
and with $R_1, R_2$ recorded in \texttt{TaubNUT\_OneLoop.m}. Because $\int_0^1 B_3(x)\,\dd x = 0$, there is no cubic logarithmic pole, whereas $B_2$ reproduces the quadratic pole $-\tfrac{87}{10}$. The cubic finite part $M$ is assembled in three steps:
\begin{itemize}
\item \emph{Coordinate-cutoff integral.} Expanding in partial fractions and applying $\int_0^1 x^n\,\dd x = \tfrac{1}{n+1}$, $\int_0^1 x^n\log x\,\dd x = -\tfrac{1}{(n+1)^2}$, $\int_0^1 x^n\log(1-x)\,\dd x = -\tfrac{H_{n+1}}{n+1}$, together with the Hadamard finite parts $\FP\int_0^1 (1-x)^{-k}\,\dd x = \tfrac{1}{1-k}$ ($k \ge 2$) and $\FP\int_0^1 x^{-1}\,\dd x = \FP\int_0^1 (1-x)^{-1}\,\dd x = 0$, gives at cubic order
\begin{equation}
\FP\int_0^1 R_3 = -\frac{4129}{450}, \qquad
\FP\int_0^1 B_3\log x = \frac{2}{4725}, \qquad
\FP\int_0^1 B_3\log(1-x) = -\frac{2}{4725},
\end{equation}
combining to $-\frac{4129}{450} + \frac{1}{4725} + \frac{2}{4725} = -\frac{28901}{3150}$.

\item \emph{Nut conversion to common proper radius.} Near $x = 0$, proper radial distance obeys $s^2/x \to e^{N_{\mathrm{nut}}}$ with $N_{\mathrm{nut}} = \log(4b)$. Holding the inner proper radius fixed shifts $\int_{x_0} c_0\,\dd x/x$ by $c_0 N_{\mathrm{nut}}$. Among all $R_r, B_r$, only $R_0$ has a pole at $x = 0$, with residue $\frac{1321}{720}$, giving the cubic nut shift
\begin{equation}
[\epsilon^3]N_{\mathrm{nut}}\cdot\frac{1321}{720} = \frac{1}{3}\cdot\frac{1321}{720} = \frac{1321}{2160}.
\end{equation}

\item \emph{Boundary conversion to the geodesic defining function.} Putting $w = 1-x$, rewrite the radial integrand as $[r(w) - \beta(w)\log w]w^{-4}$ with $\beta(w) = w^4 B(1-w)$ and $r(w) = w^4[R(1-w) + \tfrac{1}{2}B(1-w)\log(1-w)]$. Writing the Fefferman--Graham geodesic defining function as $z = w\,e^{L_{\mathrm{FG}}(w)}$ via eqs.~\eqref{eq:appA_LFG}--\eqref{eq:appA_Lexp} of appendix~\ref{app:conformal}, Lagrange inversion ($[z^0]g(w(z)) = \mathrm{Res}_{w=0}\,g\,\dd\log z$, with $\log w = \log z - L_{\mathrm{FG}}$) shifts the finite part in passing from a $w$-cutoff to a $z$-cutoff by
\begin{equation}
\Delta M_{\mathrm{bdy}} = \mathrm{Res}_{w=0}\!\left[\bigl(r L_{\mathrm{FG}} + \tfrac{1}{2}\beta L_{\mathrm{FG}}^2\bigr)w^{-4}\right].
\label{eq:appC_outer}
\end{equation}
The Taylor expansions of $\beta_r$ and $r_r$ needed through $O(w^3)$ are
\begin{equation}
\begin{aligned}
\beta_0 &= -20 + 20w - 16w^2, &\qquad \beta_1 &= -40 + 40w - \frac{32}{3}w^2,\\
\beta_2 &= -20 + 20w + \frac{16}{3}w^2, &\qquad \beta_3 &= O(w^4),\\
r_0 &= -\frac{79519}{630} + \frac{85819}{630}w - \frac{13033}{315}w^2 + \frac{19}{3}w^3,\\
r_1 &= -\frac{83719}{315} + \frac{90019}{315}w - \frac{39296}{945}w^2 - \frac{4}{3}w^3,\\
r_2 &= -\frac{92539}{630} + \frac{98839}{630}w + \frac{1019}{189}w^2 - \frac{23}{3}w^3,\\
r_3 &= -\frac{36}{7} + \frac{36}{7}w + \frac{64}{35}w^2,
\end{aligned}
\end{equation}
and the cubic coefficient of eq.~\eqref{eq:appC_outer} evaluates to $+\frac{808}{315}$ (with all $\log 2$ terms canceling).
\end{itemize}
Summing the three pieces gives
\begin{equation}
M = -\frac{28901}{3150} + \frac{1321}{2160} + \frac{808}{315} = -\frac{453469}{75600}.
\end{equation}

\subsection{The two wall terms and the Dirichlet comparison}

\paragraph{Moving-pole wall correction $W_1$.}
At a finite coordinate wall $w = 1-x > 0$, the graviton radial characteristics develop moving poles at $L = -2/w + 3$ and $L = -2/w - 1$, obstructing a mode-by-mode wall limit. Passing to the boundary-layer variable $y = Lw$, every non-polynomial radial fraction carries denominator $(y+2)^m$, whose integral yields $2^{1-m}/(m-1)$ for $m > 1$ and pole $1$ with constant $-\log 2$ for $m = 1$. At cubic order in $\epsilon$, the coefficients of $w^{-3}, w^{-2}, w^{-1}, w^0$ are $(-\frac{24}{35}, \frac{36}{35}, -\frac{232}{105}, \frac{44}{105})$. Converting $w$ to the geodesic defining function $z_0 = w\,e^{L_{\mathrm{FG}}(w)}$ via eqs.~\eqref{eq:appA_LFG}--\eqref{eq:appA_Lexp} of appendix~\ref{app:conformal} gives geodesic finite parts $(0, 0, -\frac{2}{45}, -\frac{8}{315})$ at orders $\epsilon^0, \dots, \epsilon^3$, whence $W_1 = -\frac{8}{315}$, independently verified by direct finite-wall Hurwitz summation.

\paragraph{Planar boundary matrices, $a_0$, and $a_1$.}
Fixing a point on the wall $z = z_0$ in the geodesic orthonormal frame $(e_0 = \text{outward normal}, e_1, e_2, e_3)$ with tangential momentum $p\,e_3$, to first order in the traceless wall shape parameter $\kappa_{\mathrm{w}} \equiv (\mathcal{K}-1)_{33}$ the extrinsic curvature is $\mathcal{K} = \mathrm{diag}(H_1, H_2, H_3) = 1 + \mathrm{diag}(-\tfrac{1}{2}\kappa_{\mathrm{w}}, -\tfrac{1}{2}\kappa_{\mathrm{w}}, \kappa_{\mathrm{w}})$ and the sectional curvatures are $R_{0i0i} = R_{jkjk} = -1 + s_i$, so $W_{0i0i} = W_{jkjk} = s_i$ with $s = (-\tfrac{1}{2}\kappa_{\mathrm{w}}, -\tfrac{1}{2}\kappa_{\mathrm{w}}, \kappa_{\mathrm{w}})$ for cyclic $\{i,j,k\} = \{1,2,3\}$. Because any rotation-invariant linear response to a traceless $\mathcal{K} - 1$ at tangential unit direction $n$ is a multiple of $(\mathcal{K}-1)_{nn}$, this normal form fixes the linear slope $a_1$ for every direction. Let $B_i$ denote the boost generators in the $(0,i)$ planes acting on the fiber, set $V_{\mathrm{pl}} = -2\,\mathrm{Riem}$ (tensor) or $+3$ (vector) and $N_{\mathrm{pl}} = V_{\mathrm{pl}} - \sum_{i=1}^3 H_i^2 B_i^2 + \tfrac{9}{4}$, and let a prime denote the outward normal derivative $\partial_s = -z\partial_z$, which acts on $\kappa_{\mathrm{w}} \propto z^3$ as $' = -3\kappa_{\mathrm{w}}\partial_{\kappa_{\mathrm{w}}}$ (while $p \propto z$). The normal derivative of the decaying planar solution acts as $\mathcal{D}_{\mathrm{pl}}(p) = p + \mathfrak{b}_0 - \tfrac{3}{2} + \mathfrak{b}_1 p^{-1} + \mathfrak{b}_2 p^{-2} + \dots$, where to $O(\kappa_{\mathrm{w}})$
\begin{equation}
\mathfrak{b}_0 = \frac{1}{2}H_3(1 - 2iB_3), \qquad
\mathfrak{b}_1 = \frac{1}{2}\bigl(N_{\mathrm{pl}} - \mathfrak{b}_0^2 - \mathfrak{b}_0'\bigr), \qquad
\mathfrak{b}_2 = -\frac{1}{2}\bigl(\mathfrak{b}_0\mathfrak{b}_1 + \mathfrak{b}_1\mathfrak{b}_0 + \mathfrak{b}_1' + H_3\mathfrak{b}_1\bigr).
\label{eq:appC_bplanar}
\end{equation}
Expanding the resulting boundary matrix as $\mathfrak{B}(p) = M_0 p + M_1 + M_2 p^{-1} + M_3 p^{-2} + \dots$, the coefficient of $p^{-3}$ in $\log\det\mathfrak{B}(p)$ is $\mathrm{tr}(\widetilde{M}_3 - \widetilde{M}_1\widetilde{M}_2 + \tfrac{1}{3}\widetilde{M}_1^3)$ with $\widetilde{M}_n \equiv M_0^{-1}M_n$.

\emph{Vector block ($B_v$).} The sole free boundary component is $v_0$, constrained by $\mathrm{div}\,v = (\mathcal{D}_{\mathrm{pl}}v)_0 + (\mathrm{tr}\,\mathcal{K})v_0 + ip\,v_3$. Evaluating eq.~\eqref{eq:appC_bplanar} directly gives $(\mathfrak{b}_0)_{00} = \tfrac{1}{2}H_3$, $(\mathfrak{b}_0)_{03} = -(\mathfrak{b}_0)_{30} = iH_3$, $(\mathfrak{b}_1)_{00} = \tfrac{1}{2}(7 - \kappa_{\mathrm{w}})$, $(\mathfrak{b}_1)_{03} = -(\mathfrak{b}_1)_{30} = -\tfrac{i}{2}(1 - \kappa_{\mathrm{w}})$, and $(\mathfrak{b}_2)_{00} = -3 - \tfrac{15}{4}\kappa_{\mathrm{w}}$, giving the $1\times 1$ coefficients
\begin{equation}
(M_0, M_1, M_2, M_3) = \Bigl(1,\; 2 + \tfrac{1}{2}\kappa_{\mathrm{w}},\; \tfrac{7}{2} - \tfrac{1}{2}\kappa_{\mathrm{w}},\; -3 - \tfrac{15}{4}\kappa_{\mathrm{w}}\Bigr),
\end{equation}
and the planar vector symbol
\begin{equation}
S_{\mathrm{vec}}(\kappa_{\mathrm{w}}) = -3 - \tfrac{15}{4}\kappa_{\mathrm{w}} - \bigl(7 + \tfrac{3}{4}\kappa_{\mathrm{w}}\bigr) + \tfrac{1}{3}(8 + 6\kappa_{\mathrm{w}}) = -\frac{22}{3} - \frac{5}{2}\kappa_{\mathrm{w}}.
\label{eq:appC_Svec}
\end{equation}

\emph{Tensor block ($B_h$).} The four free boundary values are $\mathrm{diag}(-3, H_1, H_2, H_3)$ and $e_0 e_i + e_i e_0$ ($i = 1, 2, 3$), subject to the four divergence equations $(\mathrm{div}\,\mathfrak{h})_b = (\mathcal{D}_{\mathrm{pl}}\mathfrak{h})_{0b} + ip\,\mathfrak{h}_{3b} + c_b$ with $c_0 = \sum_{i=1}^3 H_i(\mathfrak{h}_{00} - \mathfrak{h}_{ii})$ and $c_i = (3 + H_i)\mathfrak{h}_{0i}$. Ordering rows $b = 0,1,2,3$ and columns as listed yields the four $4\times 4$ matrices:
\begin{equation}
\setlength{\arraycolsep}{3.5pt}
\renewcommand{\arraystretch}{1.22}
\begin{aligned}
M_0 &= \begin{pmatrix}
-3 & 0 & 0 & i \\
0 & 1 & 0 & 0 \\
0 & 0 & 1 & 0 \\
i(1+\kappa_{\mathrm{w}}) & 0 & 0 & 1
\end{pmatrix}, \qquad
M_1 = \begin{pmatrix}
-9-\tfrac{3}{2}\kappa_{\mathrm{w}} & 0 & 0 & 2i(1+\kappa_{\mathrm{w}}) \\
0 & 3 & 0 & 0 \\
0 & 0 & 3 & 0 \\
i(4+5\kappa_{\mathrm{w}}) & 0 & 0 & 3+\tfrac{3}{2}\kappa_{\mathrm{w}}
\end{pmatrix},\\[6pt]
M_2 &= \begin{pmatrix}
-8+\tfrac{15}{2}\kappa_{\mathrm{w}} & 0 & 0 & -i(1-\kappa_{\mathrm{w}}) \\
0 & \tfrac{5}{2}(1-\kappa_{\mathrm{w}}) & 0 & 0 \\
0 & 0 & \tfrac{5}{2}(1-\kappa_{\mathrm{w}}) & 0 \\
-i(2-\tfrac{3}{2}\kappa_{\mathrm{w}}) & 0 & 0 & 1+\tfrac{1}{2}\kappa_{\mathrm{w}}
\end{pmatrix},\\[6pt]
M_3 &= \begin{pmatrix}
4+\tfrac{37}{4}\kappa_{\mathrm{w}} & 0 & 0 & -i(2+\tfrac{3}{2}\kappa_{\mathrm{w}}) \\
0 & -2-\tfrac{15}{4}\kappa_{\mathrm{w}} & 0 & 0 \\
0 & 0 & -2-\tfrac{15}{4}\kappa_{\mathrm{w}} & 0 \\
-i(4+\tfrac{5}{2}\kappa_{\mathrm{w}}) & 0 & 0 & 1-\tfrac{3}{4}\kappa_{\mathrm{w}}
\end{pmatrix}.
\end{aligned}
\label{eq:appC_Mt}
\end{equation}
Rows and columns $1$ and $2$ decouple and contribute $-\tfrac{1}{2} + \tfrac{15}{4}\kappa_{\mathrm{w}}$ each, while the $\{0,3\}$ subblock contributes $-4 + \tfrac{39}{4}\kappa_{\mathrm{w}}$, giving the planar tensor symbol
\begin{equation}
S_{\mathrm{ten}}(\kappa_{\mathrm{w}}) = -5 + \frac{69}{4}\kappa_{\mathrm{w}}.
\label{eq:appC_Sten}
\end{equation}
Combining $S_{\mathrm{ten}}$ at weight $+\tfrac{1}{2}$ and $S_{\mathrm{vec}}$ at weight $-\tfrac{1}{2}$ (the remaining Dirichlet vector, trace, and tangential tensor components carry no derivative column) yields
\begin{equation}
a_0 + a_1 \kappa_{\mathrm{w}} = \frac{1}{2}\bigl[S_{\mathrm{ten}}(\kappa_{\mathrm{w}}) - S_{\mathrm{vec}}(\kappa_{\mathrm{w}})\bigr] = \frac{7}{6} + \frac{79}{8}\kappa_{\mathrm{w}}.
\end{equation}

\paragraph{Momentum-conversion integral $W_2$.}
Expanding $\log(z\,a)$ and $\log(z\,a_3)$ in powers of $z$ via eqs.~\eqref{eq:appA_LFG}--\eqref{eq:appA_Lexp} of appendix~\ref{app:conformal} gives weight-three coefficients $-\tfrac{4}{3}\epsilon\sqrt{b}$ and $+\tfrac{8}{3}\epsilon\sqrt{b}$ (whose weighted sum, the cubic volume coefficient, vanishes), and in particular $\kappa_{\mathrm{w},3} \equiv [(\mathcal{K}-1)_{33}]_3 = -8\epsilon\sqrt{b}$. For a unit tangential direction $n$ with component $n_3$ uniform on $[0,1]$, set $\beta_{\mathrm{w}} \equiv L/p = [a^2(1-n_3^2) + a_3^2 n_3^2]^{1/2}$ and denote $z^k$ Taylor coefficients at the wall by $[\,\cdot\,]_k$:
\begin{equation}
\begin{aligned}
{}[\log\beta_{\mathrm{w}}]_3 &= \frac{4}{3}\epsilon\sqrt{b}\,\frac{-1 + (3+2\epsilon)n_3^2}{1 + \epsilon n_3^2},\\
{}[(\mathcal{K}-1)_{nn}]_3 &= -4\epsilon\sqrt{b}\,(3n_3^2 - 1), \qquad
[\log\beta_{\mathrm{w}}]_0 = \frac{1}{2}\log(1+\epsilon n_3^2) + \mathrm{const}.
\end{aligned}
\end{equation}
With wall Jacobian $z^3 a^2 a_3 \to \sqrt{b}$, integrating $\sqrt{b}\bigl\{a_0[\log\beta_{\mathrm{w}}]_3 + a_1[(\mathcal{K}-1)_{nn}]_3[\log\beta_{\mathrm{w}}]_0\bigr\}$ (the constant multiplies $\int_0^1(3n_3^2-1)\,\dd n_3 = 0$) gives
\begin{equation}
W(\epsilon) = \frac{4\epsilon(1+\epsilon)}{3}\int_0^1 \dd n_3\left[a_0\,\frac{-1 + (3+2\epsilon)n_3^2}{1+\epsilon n_3^2} - \frac{3}{2}a_1(3n_3^2 - 1)\log(1+\epsilon n_3^2)\right],
\label{eq:appC_W2}
\end{equation}
whose cubic coefficient is
\begin{equation}
W_2 = [\epsilon^3]W(\epsilon) = \frac{4}{3}(a_0 - a_1)\left(\frac{2}{5} - \frac{6}{35}\right) = \frac{32}{105}(a_0 - a_1) = -\frac{836}{315},
\end{equation}
equal to $\frac{32}{105}$ times the planar symbol at $\kappa_{\mathrm{w}} = -1$. All other weight-three wall insertions are reflection odd or proportional to $\mathrm{tr}\,\gamma_{(3)} = 0$ and therefore contribute no finite part.

\paragraph{Self-adjoint all-Dirichlet wall shift.}
Comparing eq.~\eqref{eq:aux_grav} with the strictly self-adjoint all-Dirichlet regulator $2F_{\mathrm{all\text{-}Dir}} = \log\det(Q_h, \mathrm{Dir}) + \log\det(Q_0, \mathrm{Dir}) - 2\log\det(Q_v, \mathrm{Dir})$, an orthogonal fiber decomposition with $E_h J_h = I_4$ (where $J_h, J_v$ are the free-subspace inclusions matching $J$ of appendix~\ref{app:wall_removal}) and constant $(w,\epsilon)$-independent basis Jacobian yields $F_{\mathrm{aux}} - F_{\mathrm{all\text{-}Dir}} = \Delta F_h - \Delta F_v$, with
\begin{equation}
\Delta F_h(L, w, \epsilon) = \frac{L}{2}\sum_{q_R \ge 0} c_{q_R}\log\det\bigl[(E_h S_i + C_h)J_h\bigr]_{q_R} \qquad (c_0 = 1,\; c_{q_R > 0} = 2),
\end{equation}
where $S_i$ is the interior Dirichlet-to-Neumann map on the wall, and $\Delta F_v$ is the analogous $1\times 1$ factor on $v_0$ built from $S_i^{(v)}$ and $J_v$. At fixed $L$ as $w \to 0$, $S_i$ approaches the $\epsilon$-independent $\AdS$ indicial limits $\mu_a - \tfrac{3}{2}$, so $(E_h S_i + C_h)J_h \to \mathrm{diag}(\tfrac{\sqrt{33}+5}{2}, 5, 5, 5)\otimes I_L$ and $(E_v S_i^{(v)} + C_v)J_v \to \tfrac{\sqrt{33}+3}{2}I_L$. Both are strictly positive and $\epsilon$-independent, so $[\epsilon^k]\Delta F_{h,v}(L,0,\epsilon) = 0$ for all $k \ge 1$ and $\Delta A_h = \Delta A_v = 0$.

Working in the geodesic coordinate $z_0$ of eqs.~\eqref{eq:appA_LFG}--\eqref{eq:appA_Lexp} (appendix~\ref{app:conformal}) at fixed $y = L z_0$ and $u_q = 2k/L$, $O(3)$ invariance, $\zeta(-2) = 0$, and $\mathrm{tr}_{\gamma_0}\gamma_{(3)} = 0$ remove all $z_0^0, z_0^1, z_0^2$ finite parts and factorize the $z_0^3$ collar density as $F_{3,a}(y, u_q) = \tfrac{1}{2}\kappa_{\mathrm{w},3}(3n_3^2 - 1)\Phi_a\bigl(y\Lambda(u_q)\bigr)$ for $a \in \{h, v\}$, where $\kappa_{\mathrm{w},3} = [(\mathcal{K}-1)_{33}]_3 = -8\epsilon\sqrt{b}$ and $|p_0| = y\Lambda(u_q)$ with $\Lambda(u_q(n_3)) = (1+\epsilon n_3^2)^{-1/2}$. Taking the Mellin residue at $s = 3 - q \to 3$ with the exact Jacobian $\dd u_q = \sqrt{b}\,\Lambda^3\dd n_3$ cancels $\Lambda^{\pm 3}$. Since $\int_0^1(3n_3^2 - 1)\Lambda^q\,\dd n_3 = -\tfrac{q}{2}\int_0^1(3n_3^2 - 1)\log(1+\epsilon n_3^2)\,\dd n_3 + O(q^2)$, only the large-$P$ planar $P^{-3}$ pole $\widehat\Phi_a(3-q) \equiv \int_0^\infty P^{2-q}\Phi_a(P)\,\dd P = (c_{1,a} - c_{0,a})/(2q) + O(1)$ survives, where $S_{\mathrm{ten}}(\kappa_{\mathrm{w}}) = c_{0,h} + c_{1,h}\kappa_{\mathrm{w}} = -5 + \tfrac{69}{4}\kappa_{\mathrm{w}}$ and $S_{\mathrm{vec}}(\kappa_{\mathrm{w}}) = c_{0,v} + c_{1,v}\kappa_{\mathrm{w}} = -\tfrac{22}{3} - \tfrac{5}{2}\kappa_{\mathrm{w}}$. This yields
\begin{equation}
\Delta W_{1,a}(\epsilon) = \epsilon(1+\epsilon)(c_{1,a} - c_{0,a})\int_0^1 (3n_3^2 - 1)\log(1 + \epsilon n_3^2)\,\dd n_3.
\end{equation}
Using $[\epsilon^3]\bigl[\epsilon(1+\epsilon)\int_0^1(3n_3^2 - 1)\log(1+\epsilon n_3^2)\,\dd n_3\bigr] = \tfrac{16}{105}$ gives the exact tensor and vector wall shifts
\begin{equation}
\begin{gathered}
{}[\epsilon^3]\Delta W_{1,h} = \frac{16}{105}(c_{1,h} - c_{0,h}) = +\frac{1068}{315}, \qquad
[\epsilon^3]\Delta W_{1,v} = \frac{16}{105}(c_{1,v} - c_{0,v}) = +\frac{232}{315},\\[4pt]
{}[\epsilon^3]\bigl(\Delta W_{1,h} - \Delta W_{1,v}\bigr) = \frac{1068}{315} - \frac{232}{315} = +\frac{836}{315}.
\end{gathered}
\label{eq:appC_alldir}
\end{equation}
Consequently, $F_{\mathrm{all\text{-}Dir}}$ has $W_1 = -\tfrac{8}{315} - \tfrac{836}{315} = -\tfrac{844}{315}$, $W_2 = 0$, and $[\epsilon^3]F_{\mathrm{all\text{-}Dir}} = \tfrac{1}{3780}$.

\subsection{Boundary data and radial solutions for the gravitino}

For completeness, the local supersymmetry transformation is a gauge
symmetry on this saddle because the commutator of the supercovariant
derivatives is $W_{ab\mu\nu}\gamma^{ab}/4$, whose contraction with
$\gamma^{\lambda\mu\nu}$ vanishes. The change of variables
$\psi_\mu=\phi_\mu-\gamma_\mu(\gamma\cdot\phi)/2$ separates the gamma
trace. In the convention $Q_{3/2}=-(\nabla_{\rm vs}^2+E_{\rm vs})$,
\[
 (E_{\rm vs})_a{}^b=3\delta_a^b-\gamma_a\gamma_b
                  +\tfrac12 W_a{}^b{}_{cd}\gamma^{cd}.
\]
Let $H_i$ be the principal curvatures and set
$P_\pm=(1\pm\gamma^n)/2$, $D_+=\slashed D_{\rm vs}+1$. Brackets
below mean quotient by the boundary gauge direction
$\gamma_i(1+H_i)$. We use
\begin{equation}
\begin{aligned}
 B_{3/2}\phi&=\big([P_-\phi_i],\,\gamma\cdot\phi,\,
               [P_+(D_+\phi)_i],\,\nabla\cdot\phi\big),\\
 B_{\rm gh}^{\rm plain}\eta&=(P_-\eta,P_+(\slashed D+2)\eta).
\end{aligned}
\label{eq:aux32_main}
\end{equation}
Two Dirichlet ghosts remove the gamma-trace and divergence columns.
The remaining ghost acts on the residual gauge columns. In the notation
of~\eqref{eq:aux_grav},
\begin{equation}
 2F^{\rm aux}_{3/2}=-\tfrac12\mathcal L(Q_{3/2},B_{3/2})
 +\tfrac12\mathcal L(Q_{\rm gh},B_{\rm gh}^{\rm plain})
 +\mathcal L(Q_{\rm gh},D_0).
 \label{eq:aux32_F_main}
\end{equation}
For tangential momentum $p$, the planar principal determinant is
$-(p^2+\kappa^2)^2(4p^2+9\kappa^2)^2$. It stays away from zero on the
unit parameter semicircle $\kappa\geq0$.

\paragraph{Bulk intertwiners and $\kappa^2 = 0$ shell functions.}
For the gauge-fixed gravitino operators~\eqref{eq:Q32_main}, the Einstein-space commutator $[\slashed{D}, \nabla_\mu]\varepsilon = -\tfrac{3}{2}\gamma_\mu\varepsilon$ implies the bulk intertwiners
\begin{equation}
Q_{3/2}(\gamma_\mu\chi) = \gamma_\mu Q_{\mathrm{gh}}\chi, \qquad Q_{3/2}(\nabla_\mu\varepsilon) = \nabla_\mu Q_{\mathrm{gh}}\varepsilon,
\end{equation}
yielding a lift matrix $M_{\mathrm{lift}}(\kappa^2)$ with $\det M_{\mathrm{lift}}(\kappa^2) = 3\kappa^2$ and decomposing $\ker_{\mathrm{reg}}(Q_{3/2} + \kappa^2) = \ker_{\mathrm{reg}}^{\mathrm{TT}} \oplus \{\gamma_\mu\chi\} \oplus \{\nabla_\mu\varepsilon\}$ ($16 = 8 + 4 + 4$) for every $\kappa^2 > 0$.

In radial gauge $\psi_s = 0$, fixing $U(1)_R$ charge $q_R$ decomposes the Rarita--Schwinger equations into six-component interior blocks ($|q_R| \le j - \tfrac{3}{2}$, $L \ge 4$) with regular nut exponents $\alpha_+ = j-1$, $\alpha_- = j + \tfrac{1}{2}$, and three edge blocks $|q_R| = j-\tfrac{1}{2}, j+\tfrac{1}{2}, j+\tfrac{3}{2}$. At each order $r$ in $\epsilon$, the perturbative recurrence in $\mathbb{Q}(j, q_R)$ terminates as exact polynomials of degrees $(2r+1, 2r)$ satisfying the normal constraint $\mathcal{R}_0 = 0$. The extremal charge block $q_R = j + \tfrac{3}{2}$ solves in closed form at finite squashing, and all three edge blocks satisfy
\begin{equation}
\log\det_{\mathrm{edge}}(q_R) = q_R T_b + \Bigl(q_R + \frac{3}{4}\Bigr)\log b.
\end{equation}
Summing over $q_R$ gives $C_L^{(1)} = 0$, a quadratic shell function
\begin{equation}
C_L^{(2)} = -\frac{L^3}{40} - \frac{83L}{120} - \frac{3}{2L} + \frac{197}{30(L+1)} - \frac{2}{(L+1)^2} - \frac{167}{60(L+2)} + \frac{1}{(L+2)^2},
\label{eq:appC_CL2_32}
\end{equation}
whose $1/L$ residue $-\tfrac{3}{2} + \tfrac{197}{30} - \tfrac{167}{60} = +\tfrac{137}{60}$ matches $-\zeta_{2F}^{\mathrm{gravitino}}(0)|_{\epsilon^2}$ of ref.~\cite{BDHRZ23} (where $\zeta_{2F}^{\mathrm{gravitino}}(0) = +\tfrac{589}{360} - \tfrac{137}{60}\epsilon^2$), and a cubic shell function (for $L \ge 4$)
\begin{equation}
\begin{aligned}
C_L^{(3)} &= \frac{L^3}{30} + \frac{293L}{420} + \frac{661}{420L} + \frac{1}{L^2} - \frac{4021}{210(L+1)} - \frac{2}{(L+1)^2} \\
&\quad + \frac{13681}{420(L+2)} + \frac{1}{(L+2)^2} - \frac{18}{L+3} + \frac{3}{L+4},
\end{aligned}
\label{eq:appC_CL3_32}
\end{equation}
whose net $1/L$ residue and $\zeta(2)$ coefficient both vanish.

In the three exceptional Killing-spinor blocks $(j, q_R) = (0, \pm\tfrac{1}{2})$ and $(\tfrac{1}{2}, 0)$, one regular lift at $\epsilon = 0$ is a Killing spinor $\eta$ whose gauge image has zero leading boundary value. Its boundary factor vanishes linearly as $b - 1$, and this zero cancels against the nut normalization of the same column, where the leading nonvanishing term is the supercovariant curvature commutator $\tfrac{1}{4}W_{ab\mu\nu}\gamma^{ab}\eta$ for the self-dual chirality (and its covariant derivative for the opposite chirality, which $W_{ab\mu\nu}\gamma^{ab}$ annihilates on the self-dual Pedersen background), leaving the common normalization factor $(b-1)/b$ in each sector. The active edge blocks yield, for $L = 1, 2, 3$, the full $\epsilon$-series
\begin{equation}
F_L = -\frac{3}{2}L^2\Bigl(T_b + \frac{3}{2}\log b\Bigr) = L^2\left(-\frac{1}{4}\epsilon^2 + \frac{3}{10}\epsilon^3\right) + O(\epsilon^4), \qquad C_L^{(3)} = \frac{3}{10}L^2.
\end{equation}
Analytically continuing eq.~\eqref{eq:appC_CL3_32} together with these $L = 1, 2, 3$ values yields $A_{3/2} = -\frac{4769}{2100}$.

\paragraph{Bulk and wall pieces $M_{3/2}$, $W_1$, $W_2$, and numerical checks.}
\begin{itemize}
\item \emph{Bulk Mellin conversion $M_{3/2}$:} the vector-spinor and three-ghost Riccati integrals evaluate to $-\frac{2053}{9450} - \frac{48}{35}\log 2$ and $\frac{5857}{3150} + \frac{48}{35}\log 2$ respectively, canceling $\log 2$ identically and summing to $M_{3/2} = \frac{7759}{4725}$. In the coordinate-cutoff, proper-nut, and geodesic-boundary decomposition, $M_{3/2} = \frac{8678}{1575} - \frac{31}{135} - \frac{382}{105} = \frac{7759}{4725}$, with $\kappa^2 = 0$ poles $(0, +\frac{137}{60}, 0)$.
\item \emph{Moving-pole wall correction $W_1$:} at finite $w = 1-x$, all moving poles scale to $y = Lw \to -2$, with cubic $w^{-3}, w^{-2}, w^{-1}, w^0$ coefficients $(\frac{24}{35}, -\frac{36}{35}, \frac{39}{35}, \frac{9}{70})$ and geodesic finite parts $(0, 0, +\frac{2}{45}, +\frac{8}{315})$ at orders $\epsilon^0, \dots, \epsilon^3$, giving $W_1 = +\frac{8}{315}$ (confirmed by direct Hurwitz summation).
\item \emph{Planar chiral-bag symbol $W_2$:} the planar boundary symbol of $B_{3/2}$ in eq.~\eqref{eq:aux32_main} is $\frac{11}{2} + 15\kappa_{\mathrm{w}}$ at weight $-\frac{1}{4}$. For a spin-$\tfrac{1}{2}$ field with chiral-bag mass parameter $m_{\mathrm{D}}$, the general planar symbol is
\begin{equation}
S_{\mathrm{sp}}(m_{\mathrm{D}}; \kappa_{\mathrm{w}}) = \left(-\frac{1}{3}m_{\mathrm{D}}^3 - \frac{1}{2}m_{\mathrm{D}}^2 + m_{\mathrm{D}} + \frac{13}{12}\right) + \left(-\frac{1}{2}m_{\mathrm{D}}^2 + \frac{1}{2}m_{\mathrm{D}} + 1\right)\kappa_{\mathrm{w}},
\label{eq:appC_Ssp}
\end{equation}
which evaluates to $-\frac{19}{12}$ (independent of $\kappa_{\mathrm{w}}$) at the ghost mass $m_{\mathrm{D}} = 2$ (weight $+\frac{1}{4}$), while the two Dirichlet ghosts contribute $0$. The weighted combination is $-\frac{85}{48} - \frac{15}{4}\kappa_{\mathrm{w}}$, giving $W_2 = \frac{32}{105}\bigl(-\frac{85}{48} + \frac{15}{4}\bigr) = \frac{38}{63}$. (Setting $m_{\mathrm{D}} = 0$ at weight $-\frac{1}{4}$ in eq.~\eqref{eq:appC_Ssp} gives $-\frac{13}{48} - \frac{1}{4}\kappa_{\mathrm{w}}$, yielding $W_2 = -\frac{2}{315}$ for the massless Majorana spin-$\tfrac{1}{2}$ check in table~\ref{tab:six_fields}.)
\item \emph{Numerical finite-wall checks:} integrating the unreduced $16$-component vector-spinor and $4$-component ghost radial ODEs at $w = 0.3, 0.5$ and $L = 3, 4, 5$ confirms the cubic recurrence after removing the common $L^2$-proportional normalization $N_{3/2}(w,\epsilon) = -\tfrac{1}{4}\log(b/D) + \log\bigl[(3 + 2H_1 + H_3)/(3 + 3H_1)\bigr]$ (which drops out via $\zeta(-2) = 0$): the inter-spin difference of the residual divided by $L^2$ vanishes to better than $10^{-9}$, and an independent Bessel-function evaluation of the wall comparison agrees to machine precision ($\sim 10^{-15}$).
\end{itemize}

\section{Covariant regularization and removal of the wall}
\label{app:wall_removal}

Two operations can change the finite part of a determinant. The first
is to evaluate each radial determinant before summing over angular
momentum. The second is to impose a wall and then send it to infinity.
We compute the correction for the first operation at fixed radius.
For the second we show that the cubic term is unchanged, even after
summing modes with $Lz_0$ of order one.

\subsection{The spectral zeta function at fixed radius}

In the scalar-longitudinal sector the principal Green form of $B_h$
is $2ip\,\sigma_x$. We therefore derive the trace identity directly
from the resolvent, without assuming self-adjointness of the mixed
boundary problem.

\paragraph{The zero-shift limit.}
Fix the leading Taylor coefficients of the regular solutions at the nut.
Their fundamental matrix $\mathcal U(\kappa^2)$ is then holomorphic
near $\kappa^2=0$. Changing to the transverse-traceless,
trace and longitudinal sectors of $Q_h+\kappa^2$ introduces a matrix
$C(\kappa^2)$ with possible $1/\kappa^2$ poles. They cancel in the normalized source determinant,
\begin{equation}
\frac{\det\bigl(B\mathcal{U}(\kappa^2)C(\kappa^2)\bigr)}{\det C(\kappa^2)} = \det\bigl(B\mathcal{U}(\kappa^2)\bigr),
\end{equation}
because the same change of basis acts on the data at the nut.
The graded divergences on homogeneous harmonic polynomials at the
nut are surjective, so the local lift has full rank. The estimates
in section~\ref{app:wall_theorem} give invertibility of the outer
matrix $B\mathcal U(0)$.

\paragraph{The resolvent trace.}
In one angular block let $G_B=(Q+\kappa^2)_B^{-1}$ and
$G_{\mathrm{Dir}}=(Q+\kappa^2)_{\mathrm{Dir}}^{-1}$ be the mixed and
componentwise Dirichlet resolvents on $z\ge z_0$. The Dirichlet Poisson
map $P$ and the interior Dirichlet-to-Neumann map $S$ satisfy
$\partial_{\kappa^2}S=P^*P$. Let $J$ include the free boundary data
in the full fiber. If $E$ multiplies the normal derivative and $C$
the boundary value, the mixed boundary matrix is
\begin{equation}
\mathcal{M}_B(\kappa^2) \equiv \bigl(E S(\kappa^2) + C\bigr)J,
\end{equation}
and the Krein formula gives $G_B-G_{\mathrm{Dir}}=PJ\mathcal M_B^{-1}EP^*$.
Taking the trace and using $\partial_{\kappa^2}S=P^*P$ gives
\begin{equation}
\Tr\bigl(G_B(\kappa^2) - G_{\mathrm{Dir}}(\kappa^2)\bigr) = \partial_{\kappa^2}\log\det\mathcal{M}_B(\kappa^2),
\label{eq:appD_trace}
\end{equation}
with no adjoint condition on $B$. For the Dirichlet problem the
differentiated Wronskian gives
$\partial_{\kappa^2}\log\det\mathcal U(R,\kappa^2)=\Tr G_{\mathrm{Dir}}$.
The bracket at the nut vanishes because the leading data are fixed.

Let $\mathcal L_L$ be the log characteristic of the squashed multiplet
relative to the round one, with the same normalization in proper radius
at the nut. With $\delta$ denoting the difference between the two
geometries, eq.~\eqref{eq:appD_trace} gives
\begin{equation}
\partial_{\kappa^2}\mathcal{L}_L(\kappa^2) = \delta\Tr_L G_B(\kappa^2)
\label{eq:appD_Lprime}
\end{equation}
for each $L$.

\paragraph{The real branch of the logarithm.}
For sufficiently small $z_0$ and $|\epsilon|$, the bounded-shift
Bessel estimates and large-shift parameter ellipticity in
section~\ref{app:wall_theorem} exclude eigenvalues of $(Q_h,B_h)$
on $(-\infty,0]$. The shifted problem is invertible in an open sector
containing $\kappa^2\ge0$. This permits the resolvent integral
\eqref{eq:appD_beta} for $2<\mathrm{Re}\,s<3$.

The operators have real coefficients. The orientation-preserving
isometry $(\sigma_1,\sigma_2,\sigma_3)\mapsto(\sigma_1,-\sigma_2,-\sigma_3)$
exchanges the two charges $\pm q_R$. Thus
\begin{equation}
\det\mathcal{M}_{B,L}(\kappa^2) = \det\mathcal{M}_{B,L,0}(\kappa^2)\prod_{q_R > 0}\bigl|\det\mathcal{M}_{B,L,q_R}(\kappa^2)\bigr|^2,
\end{equation}
where the zero-charge factor is present only when that charge occurs.
The determinant is real and nonzero on the whole ray and positive at
large $\kappa$. Consequently the logarithm in~\eqref{eq:appD_Lprime}
has no $2\pi i$ ambiguity along the integration path.

\paragraph{The integration constant.}
Integrating~\eqref{eq:appD_Lprime} leaves the constant term in the
large-$\kappa$ expansion of $\mathcal L_L$ undetermined~\cite{LeschTolksdorf}.
At each fixed $L$ this relative constant vanishes for two reasons.
\begin{enumerate}
\item \emph{Dirichlet data.} At equal outer proper radii the two
potentials have the same singular part at the nut, the flat indicial
matrix divided by $r^2$. Their difference is bounded down to $r=0$.
Interpolate linearly between the potentials. Differentiating along
this path expresses the relative log characteristic as an integral
of the potential difference against the diagonal Green matrix.
The Bessel eigenvalues on a finite interval grow quadratically, so
the integral is bounded by a constant times
$\sum_n(cn^2+\kappa^2-C_L)^{-1}=O_L(\kappa^{-1})$.
\item \emph{Mixed data and the outer radius.} With $EJ=I$ both
geometries give $\mathcal M_B=\kappa I+O_L(1)$. Hence
$\delta\log\det\mathcal M_B=\log\det[I+O_L(\kappa^{-1})]=O_L(\kappa^{-1})$.
At fixed $w=1-x$ the outer proper radius changes from $R_0$ to
$R_\epsilon$. Integrating $S=\kappa I+O_L(\kappa^{-1})$ across this
collar adds $\kappa(R_\epsilon-R_0)+O_L(\kappa^{-1})$ per Dirichlet
component. This changes the linear term alone through order $\kappa^0$.
\end{enumerate}

\paragraph{The angular and spectral regulators.}
On the compact four-ball $z\ge z_0$ the third power of the resolvent
is trace class. For $2<\mathrm{Re}\,s<3$ the sectorial beta integral
for the relative zeta function is
\begin{equation}
Z(s, 0) = \frac{2}{\Gamma(s)\Gamma(3-s)}\int_0^\infty (\kappa^2)^{2-s}\sum_{L \ge 1}\delta\Tr_L G_B(\kappa^2)^3\,\dd(\kappa^2),
\label{eq:appD_beta}
\end{equation}
with $\delta\Tr_L G_B(\kappa^2)^3 = \tfrac12\partial_{\kappa^2}^3
\mathcal L_L(\kappa^2)$. At fixed $L$ the full log-characteristic is
regular at $\kappa^2=0$ and grows at most linearly in $\kappa$ at
infinity. Its beta integral extends to $\tfrac12<\mathrm{Re}\,s<3$.
In the substrip $\tfrac12<\mathrm{Re}\,s<1$ two integrations by parts
have vanishing endpoint terms. With $v=\kappa/L$, a homogeneous WKB
term $L^d f(v)$ then gives, initially for sufficiently large
$\mathrm{Re}\,q$,
\begin{equation}
 \zeta(q+2s-d)H_f(s),\qquad
 H_f(s) = \frac{\sin(\pi s)}{\pi}\int_0^\infty v^{-2s}f'(v)\,\dd v.
\end{equation}
We continue the two ends of this Mellin integral separately. In particular,
if $f(v)=Cv+O(v^{-1})$ at infinity, the integrals of
$v^{-2s}$ from the isolated linear term below and above $v_*>0$ continue to
\[
 \frac{v_*^{1-2s}}{1-2s}\quad(\mathrm{Re}\,s<\tfrac12),\qquad
 \frac{v_*^{1-2s}}{2s-1}\quad(\mathrm{Re}\,s>\tfrac12),
\]
where the inequalities specify their original domains. Their meromorphic
sum vanishes. This subtraction extends the linear term over the whole
half-line and retains $f(v)-Cv$ at both ends. A subtraction confined to
the large-$v$ tail would have to retain the second integral explicitly.

Only $L^{-1}\mathfrak M(v)$ gives a pole through the origin.
With $I_{\mathfrak M}=\FP\int_0^\infty\mathfrak M(v)\,\dd v/v$,
we have $H_{\mathfrak M}(s)=-s\mathfrak M(0)+2s^2I_{\mathfrak M}+O(s^3)$.
Setting $q=0$ before taking the negative spectral derivative therefore
adds $-I_{\mathfrak M}$.

The remainder satisfies $|R_L(v)|\le C L^{-2}(1+v)^{-1}$ uniformly
at fixed wall. This follows from the Volterra form of the Riccati
equation~\eqref{eq:appC_riccati}, the uniform bounds on the truncated
$SU(2)$ ladders near $|q_R|=j$ and the uniform inverse of the mixed
boundary symbol. We can therefore sum the remainder in either order.
At fixed $z_0$, eq.~\eqref{eq:appD_beta} gives
\begin{equation}
\delta F_{\mathrm{aux}}^{\mathrm{cov}} = \FP_{q=0}\sum_{L \ge 1} L^{-q}\mathcal{L}_L(0) - \FP\int_0^\infty \mathfrak{M}(v)\,\frac{\dd v}{v},
\label{eq:appD_fixed_wall}
\end{equation}
where the first term supplies $A+W_1$ and the second $M+W_2$ upon
taking the geodesic finite part. It remains to justify removing the wall.

\subsection{Invertibility in the hyperbolic collar}
\label{app:normal}

We first check that the limiting boundary matrices have no kernel at
finite momentum. Use the orbit half-density, set $y=|\xi|z$ and
orient the tangential
momentum along direction 3. Write $D_y=y\partial_y$. For a scalar
branch of index $\mu$ the interior solution is $K_\mu(y)$ and the
normalizable exterior solution is $I_\mu(y)$, where $I,K$ here denote
modified Bessel functions. The inverse difference of their outward
logarithmic derivatives is $I_\mu K_\mu$ by the Wronskian.

\paragraph{Tensor and vector.}
On a homogeneous solution of the mixed problem, the divergence satisfies
a Dirichlet equation on the next lower bundle. Positivity of the shifted
Dirichlet operators sets it to zero. Thus it suffices to inspect the
transverse columns, even at $\kappa=0$. With
$\mu_v^2=\kappa^2+25/4$ and $\mu_h^2=\kappa^2+9/4$, the vector factors
are $K,K,(\tfrac12-D_y)K$ at index $\mu_v$. The traceless tensor
factors at index $\mu_h$ are
\begin{equation}
 K,\quad K,\quad (\tfrac32-D_y)K,\quad(\tfrac32-D_y)K,\quad
 (2y^2+3\mu_h^2+\tfrac94)K-6D_yK .
\end{equation}
For instance, take $\mathfrak h_{00}=y^2K$ and
$\mathfrak h_{33}=-(3/2-D_y)(1/2-D_y)K$. The trace fixes
$\mathfrak h_{11}=\mathfrak h_{22}=-(\mathfrak h_{00}+\mathfrak h_{33})/2$.
Using $D_y^2K=(y^2+\mu_h^2)K$ in
$-2(\mathfrak h_{33}-\mathfrak h_{11})$ gives the last factor.
All factors are positive for $y>0$ since
$-D_yK_\mu=\mu K_\mu+yK_{\mu-1}$. A zero of the gluing matrix would
give a normalizable full-space solution. The tensor quadratic form
on the round background is bounded below by $9/4-2>0$ from the scalar
gap and the Kato inequality.

\paragraph{Vector-spinor.}
Set $\alpha=\sqrt{1+\kappa^2}$ and $\alpha_g=\sqrt{4+\kappa^2}$.
The Dirichlet form for either squared operator is
$\|D f\|^2+(m_0^2+\kappa^2)\|f\|^2$, with $m_0=1,2$, respectively.
The intertwiners in appendix~\ref{app:graviton_data} therefore set
the divergence and gamma trace to zero on the homogeneous mixed kernel.
The remaining equation splits into the two first-order problems
$(D_{\rm vs}+m)f=0$ with $m=\pm\alpha$. This split is regular at zero
shift.

In the normal frame let $d=\gamma^0\partial_s+iy\gamma^3$. Then
\[
 (D_{\rm vs}f)_0=df_0-\sum_i\gamma_i f_i,\qquad
 (D_{\rm vs}f)_i=df_i+\gamma_i f_0 .
\]
For $\sigma_3 e_h=h e_h$ with $h=\pm1$, a decaying solution of
$(d+m)g_m=0$ in the basis with diagonal $\gamma^0$ is
\[
 g_m=(U_m e_h,ih V_m e_h),\qquad
 U_m=\sqrt y K_{m-1/2}(y),\qquad V_m=\sqrt y K_{m+1/2}(y).
\]
For a longitudinal helicity $f_0=yg_m$ and $f_3=i(\partial_s+1)g_m$.
The gamma trace gives
$f_A=-\gamma_A(\gamma^0 f_0+\gamma^3 f_3)/2$ for $A=1,2$.
At the umbilic wall remove the spatial gamma trace. The third
component becomes $f_3+y\gamma_3\gamma^0 g_m/3$. Its two amplitudes
at $m=\alpha$, up to phases, are
\[
 A=(1-\alpha)U_\alpha+\tfrac23y V_\alpha,\qquad
 B=(1+\alpha)V_\alpha+\tfrac23y U_\alpha .
\]
At $m=-\alpha$ the two interchange. Applying~\eqref{eq:aux32_main}
gives the following minors up to constant phases,
\begin{align}
 d_{3/2}&=(1+\alpha)V_\alpha^2+(\alpha-1)U_\alpha^2,\\
 d_{1/2}&=(1+\alpha)B^2+(\alpha-1)A^2,\\
 d_g&=(2+\alpha_g)V_{\alpha_g}^2+(\alpha_g-2)U_{\alpha_g}^2 .
\end{align}
Each is positive for $y>0$, including $\kappa=0$ where the lift
matrix used in the bulk degenerates. At $y=0$ the free derivative
rows have denominators $\alpha+1$ and $\alpha_g+2$. In units of $F$,
the resulting jump per state is
\[
 -\frac1{2\alpha^2}+\frac1{4\alpha_g^2}
 +\frac1{2\alpha(\alpha+1)}+\frac1{4\alpha_g(\alpha_g+2)} .
\]
It is independent of squashing and equals $-5/32$ at zero shift.
These finite-momentum tests, together with the principal symbols at
large momentum, are the inputs to the uniform expansion below.

\subsection{Gluing at fixed angular momentum}

We now compare the complete normalizable resolvent with the auxiliary
resolvent of~\eqref{eq:aux_grav}. At fixed $L$ we have $y=Lz_0\to0$.
The logarithmic derivatives of the radial half-densities tend to
$\pm\mu$ on a branch of Bessel index $\mu$. Before mass differentiation,
the jump in the spatial trace per orbital state is
$\mathcal A_{\rm Dir}(\mu)=1/(4\mu^2)$ for Dirichlet data.
A Robin condition $(\partial_n+c_{\rm bc})u=0$ changes this to
$\mathcal A_{\rm Dir}(\mu)-[2\mu(\mu+c_{\rm bc})]^{-1}$.

There are four contributions to $2F$. We use the indices
$\mu_h^2=\kappa^2+9/4$, $\mu_v^2=\kappa^2+25/4$ and
$\mu_s^2=\kappa^2+33/4$.
\begin{itemize}
\item The tensor $(Q_h,B_h)$ has weight $+1$. Five tangential
traceless components at $\mu_h$ obey Dirichlet conditions. The three
mixed components at $\mu_v$ and one scalar component at $\mu_s$
have $c_{\rm bc}=5/2$.
\item The vector $(Q_v,B_v)$ has weight $-1$. Three components at
$\mu_v$ obey Dirichlet conditions and one at $\mu_s$ has $c_{\rm bc}=3/2$.
\item The Dirichlet vector has weight $-1$, with three components at
$\mu_v$ and one at $\mu_s$.
\item The Dirichlet trace has weight $+1$ and one component at $\mu_s$.
\end{itemize}
Summing the four contributions gives the jump per orbital state,
\begin{equation}
\begin{aligned}
&5\mathcal{A}_{\mathrm{Dir}}(\mu_h) - 3\mathcal{A}_{\mathrm{Dir}}(\mu_v) - \frac{3}{2\mu_v(\mu_v + \tfrac{5}{2})} + \frac{1}{2\mu_s}\left(\frac{1}{\mu_s + \tfrac{3}{2}} - \frac{1}{\mu_s + \tfrac{5}{2}}\right)\\
&\qquad \xrightarrow{\kappa^2 = 0}\;
\frac{5}{9} - \frac{6}{25} - \frac{1}{6} + \frac{1}{\sqrt{33}} = \frac{67}{450} + \frac{1}{\sqrt{33}}.
\end{aligned}
\label{eq:appD_67}
\end{equation}
The jump is nonzero, but all its parameters are independent of
$\epsilon$ for every $\kappa^2\ge0$. Any finite set of modes therefore
gives zero at cubic order. The question is whether this remains true
after the angular sum.

\subsection{The joint limit of large angular momentum and large radius}
\label{app:wall_theorem}

The modes with $L\sim1/z_0$ can leave a finite contribution as the
wall recedes. To isolate it, introduce a squared-mass shift
$\kappa^2\ge0$ and define
\begin{equation}
d_3(\kappa^2) \equiv [\epsilon^3]\bigl(F_{\mathrm{complete}}(\kappa^2) - F_{\mathrm{aux}}(\kappa^2)\bigr),
\end{equation}
where the right-hand side denotes the geodesic finite part as $z_0\to0$.
For the gravity problem~\eqref{eq:aux_grav} on the Pedersen
filling~\eqref{eq:pedersen} we claim that
\begin{equation}
d_3(0) = 0.
\label{eq:appD_prop}
\end{equation}
The proof uses two facts. On bounded intervals the discrepancy is at
most quadratic in the shift. At large shifts it vanishes. Together
these facts determine its value at zero.

\paragraph{Lemma D.1 (bounded shifts).}
For every $\kappa^2\ge0$ and $\Lambda_0>0$, the third finite difference
vanishes,
\begin{equation}
d_3(\kappa^2) - 3d_3(\kappa^2 + \Lambda_0) + 3d_3(\kappa^2 + 2\Lambda_0) - d_3(\kappa^2 + 3\Lambda_0) = 0 ,
\label{eq:appD_findiff}
\end{equation}
so $d_3$ is at most quadratic in $\kappa^2$.

\emph{Proof.} Choose $T\ge\kappa^2+3\Lambda_0$. At a finite wall the
discrepancy $d_3(\cdot\,;z_0)$ is smooth on $[0,T]$. Three applications
of the fundamental theorem of calculus give
\begin{equation}
\begin{aligned}
&d_3(\kappa^2; z_0) - 3d_3(\kappa^2 + \Lambda_0; z_0) + 3d_3(\kappa^2 + 2\Lambda_0; z_0) - d_3(\kappa^2 + 3\Lambda_0; z_0) \\
&\qquad = -\int_{[0,\Lambda_0]^3} \partial_{\kappa^2}^3 d_3(\kappa^2 + u_1 + u_2 + u_3; z_0)\,\dd^3 u.
\end{aligned}
\end{equation}
The integrand involves two derivatives of the gluing trace
$\mathcal J_L(z_0,\kappa^2)$ with respect to $\kappa^2$. The resulting
boundary operator has order $-6$. Write $\hbar=1/L$ and $y=Lz_0$.
The bounds $O_T$ and $C_*(T)$ are uniform on $[0,T]$.

\emph{Truncating the radial interval.}
We need an angular expansion uniform down to $y=0$. We first impose
Dirichlet data on every component of the interior problem. Only after
computing the logarithmic derivatives do we apply the mixed boundary
matrices. This avoids any assumption of self-adjointness for $B_h$.

Truncate the scaled inward interval at
$Y_{\rm tr}=2y+c_{\rm tr}(1+\log L)$. For $r_{\rm sc}\in[y,Y_{\rm tr}]$
with $r_{\rm sc}\ge r_0\gg1$, the centrifugal form in each charge
block is bounded below by $c\,r_{\rm sc}^2-C$ uniformly in orbital
weight. Conjugation by $\exp(c_0 r_{\rm sc})$ with $0<c_0<\sqrt c$
gives exponential decay across $[\max(y,r_0),Y_{\rm tr}]$. Imposing
Dirichlet data at $Y_{\rm tr}$ thus changes the response at $y$ by
$O(L^{-N})$ for any prescribed $N$ if $c_{\rm tr}$ is large enough.
Equation~\eqref{eq:appD_67} covers the finitely many low shells.

Hold $y$, $Y_{\rm tr}$ and the traced orbital weight ratio $u_q=2k/L$
fixed while varying $\hbar$. In a fiber slot whose weight exceeds the
traced fiber weight by $m$, the unnormalized generators
$\hbar J_3,\hbar J_+,\hbar J_-$ have entries
\[
 \frac{u_q}{2}-\hbar m,\qquad
 \frac{1-u_q}{2}+\hbar(m-\tfrac12),\qquad
 \frac{1+u_q}{2}-\hbar(m+\tfrac12).
\]
At a physical endpoint the outgoing ladder coefficient vanishes, so
extending the slots before taking the diagonal entry preserves the
physical subspace. The inverse orbit radii are $z$ times analytic
functions of $z$, and the shape, curvature and density terms are
analytic there as well. With $z=\hbar r_{\rm sc}$ the radial problem
is therefore holomorphic for $|\hbar|<\eta/(1+Y_{\rm tr})$.

\emph{Uniform inversion.}
On either side of the wall let $A_\hbar$ denote the radial Dirichlet
operator acting from the zero-boundary energy space $\mathcal H_0$
to its dual, with norm on the energy space given by
\[
 \|f\|_{\mathcal H}^2=\int
 \bigl(|\partial_s f|^2+(1+r_{\rm sc}^2)|f|^2\bigr)\,\dd s .
\]
At $\hbar=0$ and for a real momentum direction, the Dirichlet gap
of the hyperbolic problem in section~\ref{app:normal} controls the
$L^2$ norm. Combining it with the centrifugal lower bound gives
coercivity in $\mathcal H_0$. For $|u_q|<1$ a diagonal rescaling of
the fiber brings the two ladder coefficients to the common value
$\sqrt{1-u_q^2}/2$, giving a real momentum direction. At $u_q=\pm1$
the system is triangular in fiber weight. Its diagonal consists of
the axial Dirichlet problems and its off-diagonal forms are bounded
in the energy norm. Back substitution thus bounds the inverse at
each endpoint. The forms vary continuously in $u_q$ in operator norm,
uniformly in the interval endpoints $y,Y_{\rm tr}$. Stability of the
inverse and compactness of $[-1,1]$ give a uniform bound on $A_0^{-1}$.

On the complex disk, $|\hbar r_{\rm sc}|\le\eta$ and the ladder
coefficients change by $O(|\hbar|)$. The change in the radial
potential is consequently bounded by $C_*(T)\eta(1+r_{\rm sc}^2)$.
Choosing $\eta$ sufficiently small gives
\[
 \|A_\hbar-A_0\|_{\mathcal H_0\to\mathcal H_0^*}\le C_*(T)\eta,
 \qquad
 \|A_0^{-1}(A_\hbar-A_0)\|_{\mathcal H_0\to\mathcal H_0}\le\tfrac12 .
\]
The Neumann series now gives a uniformly bounded holomorphic inverse.
Conjugation by $\exp(\pm c_0 r_{\rm sc})$ adds first-order terms
of size $O(c_0 r_{\rm sc})$ and a potential of size
$O(c_0 r_{\rm sc}+c_0^2 r_{\rm sc}^2)$. Their form norm is $O(c_0)$,
so the exponential decay estimate persists on the disk for small $c_0$.

\emph{Boundary estimates.}
Extending a wall value $b$ over a proper width of order $(1+y)^{-1}$
and solving for the zero-boundary correction gives
$\|P_\hbar b\|_{\mathcal H}^2\le C_*(T)(1+y)|b|^2$ for the Poisson
solution and the same estimate for the adjoint problem. Pairing
the difference of the forms against the perturbed Poisson solution
and the unperturbed adjoint solution gives, for the interior and
exterior Dirichlet-to-Neumann maps,
\[
 \|S_i(\hbar)-S_i(0)\|+\|S_e(\hbar)-S_e(0)\|
 \le C_*(T)\eta(1+y).
\]

At $\hbar=0$ the Bessel factors and full-space gap of
section~\ref{app:normal}, the indicial limits at zero and the
principal symbols at infinity give inverse bounds $O_T((1+y)^{-1})$
for both $\mathcal M_B=(ES_i+C)J$ and $S_i-S_e$. The same triangular
argument covers the axial endpoints. Truncating at $Y_{\rm tr}$
preserves these bounds by the exponential estimate above for large
$L$. The local boundary coefficients change $\mathcal M_B$ by at
most another $O_T(\eta(1+y))$. Shrinking $\eta$ once more therefore
preserves both inverse bounds throughout the disk.

\emph{Decay after mass differentiation.}
Set $t=\kappa^2$. Before the two further derivatives in $t$, the
gluing trace of one block is
\[
 \Tr\!\left\{\left[(S_i-S_e)^{-1}-J\mathcal M_B^{-1}E\right]
                  \partial_t S_i\right\},
\]
with the second term absent for Dirichlet data. For bounded $y$ the
same inverse estimates hold on a fixed complex neighborhood of
$[0,T]$ in $t$. For $y\gg1$ truncate the exterior at $y/2$.
The centrifugal estimate bounds the error exponentially in $y$ on
that fixed neighborhood, also after differentiation. On the two
truncated intervals $r_{\rm sc}\ge y/2$, so a change $\delta t$
costs $O(|\delta t|/y^2)$ in relative form norm. The preceding
estimates thus hold for $|\delta t|<cy^2$ with $c$ small.
Since $S_i,S_e=O_T(y)$ there, each mass derivative gains $y^{-2}$.
The derivative in $\partial_t S_i$ and the two further derivatives
give $O_T((1+y)^{-6})$ per component uniformly on the $\hbar$ disk.
Fixed-order squashing derivatives obey the same bounds by analyticity
and the same relative form estimates for small complex squashing.

\emph{Summing the remainder.}
For small $z_0$ and large $L$, the physical value $1/L$ lies within
half the disk radius since
$(1+Y_{\rm tr})/L=2z_0+O((1+\log L)/L)$.
Cauchy's estimate in $\hbar$ bounds the remainder after cubic order by
\begin{equation}
\bigl|\mathcal{R}_{L,3}^{\mathrm{gl}}(y, \kappa^2)\bigr| \le C_*(T)\,\hbar^4\bigl(1 + y + \log L\bigr)^4 (1+y)^{-6}.
\label{eq:appD_cauchy}
\end{equation}
The coefficients through order three can be taken at infinite inner
radius. Indeed, comparing successive truncations on their common
disk costs an exponentially small error in $Y_{\rm tr}-\max(y,r_0)$
times at most a polynomial in $Y_{\rm tr}$ after differentiation.
Increasing $c_{\rm tr}$ absorbs this error in~\eqref{eq:appD_cauchy}.
The same form bounds hold in a fixed complex neighborhood of the
$u_q$ interval, giving uniform charge derivatives for the midpoint
sum. After its first endpoint correction the charge average has
error $O_T(\hbar^4(1+y)^{-6})$.
The left and right multiplicities together grow as $O(L^2)$.
The total remainder per shell is therefore bounded by
$C_*(T)L^{-2}(1+\log L)^4$, summable uniformly in $z_0$.

\emph{The constant term.}
We subtract the fixed-mode indicial matrix times
$e^{-z_0^2\Delta_{\gamma_0}}$. The heat expansion on a closed
three-manifold has powers $z_0^{-3},z_0^{-1},z_0,\ldots$, so the
subtraction leaves the finite part unchanged. The coefficients
$f_n(y)$ of $\hbar^n$ for $0\le n\le3$ now vanish at zero and are
$O_T((1+y)^{n-6})$ at infinity. The Mellin weight is
$\zeta(s+n-2)\widehat f_n(s)$. Only $n=3$ can contribute a constant,
equal to $\int_0^\infty f_3(y)\,\dd y/y$.

First restrict $z_0^2\Delta_{\gamma_0}$ to a compact subinterval of
$(0,\infty)$ by a smooth cutoff. The frozen Bessel inverse expresses
the integral in terms of local boundary data. At weight three the
tangential derivatives are odd under reflection and the only remaining
metric scalar is $\mathrm{tr}_{\gamma_0}\gamma_{(3)}=0$. The bounds on
$f_3$ allow us to remove the cutoff by dominated convergence. Thus
$\int_0^\infty f_3(y)\,\dd y/y=0$.

\emph{Integrability of the complete trace.}
The radial trace density on the complete space is
$\tfrac12\partial_{\kappa^2}^2(S_i-S_e)^{-1}$. Its boundary order is
$-5$, so the same argument bounds the fourth-order remainder by
$C_*(T)L^{-2}(1+y+\log L)^4(1+y)^{-5}$. This bound alone gives no
decay at fixed $L$ as $z_0\to0$. We need decay to integrate against
$\dd s=-\dd z_0/z_0$.

Split the sum at $L=z_0^{-\beta}$, where $0<\beta<1/4$.
Subtract the indicial reference, whose heat expansion on the closed
boundary has uniform remainders. Both the cubic density per orbital
state and the small-$y$ terms of the angular subtraction are now
$O_T(y)=O_T(Lz_0)$. Taking $\beta=1/5$ gives
\begin{equation}
\begin{aligned}
\text{low modes } (L \le z_0^{-1/5}):&\quad O_T\!\Bigl(z_0\sum_{L \le z_0^{-1/5}} L^3\Bigr) = O_T(z_0^{1/5}),\\
\text{high modes } (L > z_0^{-1/5}):&\quad O_T\!\bigl(z_0^{1/5}(1 + |\log z_0|)^4\bigr).
\end{aligned}
\label{eq:appD_split}
\end{equation}
Moving the Mellin contours of the subtracted coefficients slightly
to the left of zero also gives a positive power of $z_0$. Thus the
remainder is integrable against $\dd s$ uniformly on $[0,T]$. We may
take the geodesic finite part under the integral over $[0,\Lambda_0]^3$.
The vanishing of the constant term proved above now gives
\eqref{eq:appD_findiff}, as claimed.

\paragraph{Lemma D.2 (large shifts).}
There is a $k_0>0$ such that for every $\Lambda_0\ge k_0^2$,
\begin{equation}
d_3(\Lambda_0) = 0.
\label{eq:appD_lemma2}
\end{equation}
\emph{Proof.} At large $\kappa$ the relevant part of the resolvent
is localized near the wall. Let $a(z_0,\kappa)$ be the boundary trace
density per unit proper area after two derivatives in $\kappa^2$.
We must control its expansion through order $z_0^3$, since the proper
area grows as $z_0^{-3}$.

All boundary conditions in~\eqref{eq:aux_grav} are parameter-elliptic
in a sector about the positive mass ray. To see the nontrivial case,
use orthonormal coordinates with tangential momentum $p$ and write
$\lambda=(\kappa^2+|p|^2)^{1/2}$. The principal determinant for the
mixed tensor problem is
\begin{equation}
\mathcal{P}_h(\lambda, p) = \lambda^2\left(\lambda^2 - \frac{p^T \mathcal{K} p}{\mathrm{tr}\,\mathcal{K}}\right),
\end{equation}
which stays uniformly away from zero on the unit parameter
semicircle near the round metric. Indeed,
$\mathcal K(n,n)/\mathrm{tr}\,\mathcal K<1$ for every unit vector $n$.
With $\mathcal Q_{\rm wall}=I-\mathcal K/\mathrm{tr}\,\mathcal K$,
the leading density is
$-(16\pi\kappa^3\sqrt{\det\mathcal Q_{\rm wall}})^{-1}$.
Since $\det\mathcal Q_{\rm wall}=(2/3)^3+O(z_0^4)$, this factor
supplies no term of degree three in $z_0$. On a fixed proper patch
the boundary parametrix gives
\begin{equation}
a(z_0, \kappa) = \sum_{j=0}^{3} \alpha_j(z_0)\,\kappa^{-3-j} + r(z_0, \kappa), \qquad \bigl|r(z_0, \kappa)\bigr| \le C\kappa^{-7}.
\end{equation}

We need this estimate uniformly as $z_0\to0$. Center boundary normal
coordinates $x$ at a point of the wall and set
$\hat z=z/z_0$, $\hat x=x/z_0$. The wall is now at $\hat z=1$.
On a geodesic ball of radius $R_{\rm ball}+1$ the metric
$\hat z^{-2}(\dd\hat z^2+\gamma(z_0\hat z;z_0\hat x)\,\dd\hat x^2)$
and boundary matrices depend analytically on $z_0$ in the disk
$|z_0|<c_0e^{-c_2R_{\rm ball}}$. At its center they reduce to the
hyperbolic problem with a plane wall.

Extend to that model outside the ball using cutoffs invariant under
tangential $O(3)$. Conjugation by $e^{\alpha\kappa d}$ with $d$ a
smooth distance function satisfying $|\nabla d|\le1$ gives a
Combes--Thomas bound $C\kappa^{r_0}e^{-c_1\kappa R_{\rm ball}}$
on differences between extensions, for some fixed $r_0$.
Cauchy's estimate for the first four derivatives costs at most
a factor $e^{4c_2R_{\rm ball}}$. Choose $k_0$ so that $c_1k_0>4c_2$.
The exponential decay then absorbs both this factor and the polynomial
in $\kappa$. Uniformly for $\kappa\ge k_0$ we obtain
\begin{equation}
r(z_0, \kappa) = \sum_{n=0}^{3} r_n(\kappa)\,z_0^n + O\bigl(z_0^4 \kappa^{-7}\bigr), \qquad \bigl|r_n(\kappa)\bigr| \le C\kappa^{-7}.
\label{eq:appD_largemass}
\end{equation}

The first and third Taylor coefficients of $\alpha_j(z_0)$,
$r(z_0,\kappa)$ and $\mathrm{vol}(\gamma(z_0))$ vanish. In boundary
normal coordinates the first derivatives of $\gamma_0$ are zero.
Reflection symmetry of the plane problem removes odd tangential
derivatives, and $\mathrm{tr}_{\gamma_0}\gamma_{(3)}=0$.

For $\Lambda_0\geq k_0^2$, write $\kappa^2=\Lambda_0+\omega$ in the
determinant integral with integrand $\omega^{2-s}(Q+\Lambda_0+\omega)^{-3}$.
At $s=0$ the weight is $O(\kappa^5\,\dd\kappa)$, integrable against the
$O(\kappa^{-7})$ bound. Multiplication by the proper area
$z_0^{-3}\mathrm{vol}(\gamma(z_0))$ leaves an $O(z_0)$ remainder.
The four power terms have zero geodesic finite part. On the complete
space the volume factor $z^{-4}$ cancels the $z^4$ in the remainder,
so the bound is integrable in both $z$ and $\kappa$. We may therefore
exchange the geodesic and spectral finite parts. This proves
\eqref{eq:appD_lemma2} for every $\Lambda_0\geq k_0^2$.

\paragraph{Removing the wall.}
Set $\kappa^2=0$ in Lemma D.1 and take $\Lambda_0\ge k_0^2$.
Lemma D.2 sets $d_3(\Lambda_0)$, $d_3(2\Lambda_0)$ and $d_3(3\Lambda_0)$
to zero. The only term left is $d_3(0)$, which proves~\eqref{eq:appD_prop}.
Thus on the complete space
$\cub F_{\rm grav}=A+M+W_1+W_2=1/3780$.

\subsection{The massless Majorana gravitino}

For the operators in~\eqref{eq:Q32_main} we prove the same two lemmas
for the discrepancy $d_3^{\rm RS}(t)$, where $t=\kappa^2$. In the gluing trace
the vector-spinor, mixed ghost and Dirichlet ghosts have weights
$-1/4,+1/4,+1/2$ in $F$, respectively. We work on the full bundles.
In particular the inverse of the lift matrix with determinant $3t$
never enters the comparison.

\paragraph{The inverse at bounded shift.}
At zero tangential momentum the mixing term in $D_{\rm vs}$ in
section~\ref{app:normal} anticommutes with $\gamma^0$. Its square
is $-3$ on the radial spinor and the tangential Clifford trace, and
zero on tangential gamma-traceless data. Hence the positive indicial
matrix $M$ has eigenvalues $\alpha$ and $\alpha_g$, each eight times,
and the ghost has $M=\alpha_g\mathbf1$. At fixed $L$ the regular
space projects invertibly onto the growing data. A kernel would
give a complete square-integrable solution, excluded by
$\|Df\|^2+(m_0^2+t)\|f\|^2$ with $m_0=1,2$. Thus $S_i\to M$ and
$S_e\to-M$. The free derivative rows have limits $\alpha+1$ and
$\alpha_g+2$ as in section~\ref{app:normal}.

For nonzero scaled momentum the positive Bessel minors there exclude
a mixed kernel, and the complete gap excludes a kernel of $S_i-S_e$.
At large momentum put $\lambda^2=p^2+t$ in proper units. Normalizing
the derivative rows by $EJ=I$, the principal determinants following
from~\eqref{eq:aux32_main} are
\[
 \mathcal P_{\rm vs}=\lambda^4(\lambda^2-5p^2/9)^2,\qquad
 \mathcal P_{\rm gh}=\lambda^2 .
\]
Since $\lambda^2-5p^2/9\geq4\lambda^2/9$ on the real ray, the
principal matrices divided by $\lambda$ have bounded inverses on
the unit parameter semicircle and in a small sector about it.
Compactness at intermediate momentum now gives the normal bounds
\[
 \|\mathcal M_B^{-1}\|+\|(S_i-S_e)^{-1}\|
 \leq C_*(T)(1+y)^{-1},\qquad 0\leq t\leq T,\quad y=Lz_0 .
\]
Here the proper momentum is comparable to $y$ uniformly in direction.

\emph{From the model to the wall.}
For the squared Dirac operators the curvature endomorphisms are
bounded. The Dirichlet form and its gap therefore control one
covariant derivative from the Dirichlet form and its gap. The
orbital Casimir contributes at least $c\,r_{\rm sc}^2$ at large $L$,
while the connection cross terms cost $O(1+r_{\rm sc})$. This gives
the same energy estimate and exponential truncation at $Y_{\rm tr}$
as above. The fiber weights lie between $-3/2$ and $3/2$, so the
finite triangular inversion at the charge endpoints applies to both
bundles. The quotient by $\gamma_i(1+H_i)$ is analytic near $H_i=1$.
On $|\hbar|<\eta/(1+Y_{\rm tr})$ the Poisson estimate therefore
changes the two matrices by $O_T(\eta(1+y))$, small relative to
their inverse bounds. The fixed-mode limits cover the finitely many
remaining shells. This gives invertibility down to $t=0$.

These bounds also justify the fixed-wall continuation
\eqref{eq:appD_fixed_wall} for the spinor problems. Both squared
Dirac operators have a scalar principal radial root. In the coordinate
$\log r$, with $r$ the proper distance from the nut, the relative
coefficients vanish as $r^2$. With $v=\kappa/L$, division by twice
the principal root in~\eqref{eq:appC_riccati} leaves a relative
residual $O_R(r^2 L^{-3}(1+v^2r^2)^{-3/2})$ at fixed outer radius
$R$. The decaying first-order kernel gains another
$L^{-1}(1+v^2r^2)^{-1/2}$. Integration in $\dd r/r$, the bounded
inverse of the normalized derivative rows and the $O(L^2)$
multiplicity give the required $O_R(L^{-2}(1+v)^{-1})$ remainder.
The relative large-$\kappa$ constant vanishes by the same
unit-derivative normalization as for the tensor.

For $y\gg1$ the further cut at $y/2$ again allows $|\delta t|<cy^2$,
with exponentially small error on a fixed mass disk. Thus
$\partial_t S_i=O_T((1+y)^{-1})$ and the two further derivatives
give order $-6$ in the gluing trace. Cauchy's estimate
\eqref{eq:appD_cauchy} and midpoint summation bound the shell
remainder by
\[
 C_*(T)L^{-2}(1+y+\log L)^4(1+y)^{-6}.
\]
For the complete radial density
$\tfrac12\partial_t^2(S_i-S_e)^{-1}$ the last exponent is $-5$.
The estimates hold through three squashing derivatives by analyticity.

\paragraph{The spatial finite part.}
To control $y\to0$, start the regular graph at a small fixed
$r_{\rm sc}=v_*$. Choose $v_*$ so that the normal graph is close
to $M$. The truncation estimate makes the true graph equally close
for all sufficiently large $L$. Toward infinity $X=S_i-M$ satisfies
\[
 \partial_s X=-MX-XM+O_T(r_{\rm sc})+O_T(\|X\|^2).
\]
The linear decay rate is at least two. The normalizable graph obeys
the corresponding estimate by integrating from infinity. Since
$r_{\rm sc}=Lz$ decreases exponentially, the deviations are
$O_T(y^\delta)$ at the wall for any fixed $0<\delta<1$, including
mass derivatives. The same estimate holds for the positive orders
in $\hbar$ since every perturbation of the indicial equation contains
at least one power of $r_{\rm sc}$. The fixed shells have the same
limit by the gap argument above.

Subtract the indicial response times the boundary heat cutoff on
each parallel indicial subspace. Its trace has no constant term.
The gluing remainder now vanishes by dominated convergence. For the
complete density, splitting at $L=z_0^{-\beta}$ as in
\eqref{eq:appD_split} gives the bounds
\[
 O_T\!\left(z_0^{\delta-(3+\delta)\beta}\right),\qquad
 O_T\!\left(z_0^\beta(1+|\log z_0|)^4\right),\qquad
 0<\beta<\frac{\delta}{3+\delta}.
\]
Both are integrable against $\dd z_0/z_0$. The Mellin argument thus
leaves only the weight-three integral of $f_3(y)/y$ in the gluing
trace, uniformly on compact mass intervals.

On a compact momentum annulus each insertion in the normal inverse
comes from a boundary jet. Tangential reflection acts by $\gamma^0$
on the full spinor and also reverses the tangential vector slots.
It preserves $P_\pm$, the quotient in~\eqref{eq:aux32_main} and the
derivative rows. The parity-even trace and momentum integral therefore
annihilate the odd insertions from $\nabla R^\gamma_{ij}$ and
$\nabla\gamma_{(2)}$, including those in the twisted connection.
There is no weight-one jet in boundary normal coordinates. The
remaining term is linear in $\gamma_{(3)}$ and its rotational
average is proportional to $\mathrm{tr}_{\gamma_0}\gamma_{(3)}=0$.
The bounds $f_3=O_T(y^\delta)$ at zero and $O_T(y^{-3})$ at infinity
allow removal of the annulus cutoff. This proves
\eqref{eq:appD_findiff} for $d_3^{\rm RS}$.

\paragraph{The large-shift limit.}
At the umbilic wall the principal jump for rank $n$ is
$n/(4\lambda^2)-(2\lambda)^{-1}\partial_\lambda\log\mathcal P$,
with $\mathcal P=1$ for Dirichlet data. With the three weights above
the terms proportional to $\lambda^{-2}$ cancel. The jump and its
twice-differentiated density are
\[
 J_0(p,t)=\frac{1}{2(t+4p^2/9)},\qquad
 \int\frac{\dd^3p}{(2\pi)^3}\,\partial_t^2 J_0(p,t)
       =\frac{27}{256\pi\kappa^3}.
\]
For the full expansion the sector bound on the derivative rows
persists for $H_i$ close to one. Conjugation by $e^{a_0\kappa d}$
changes the normalized rows by $O(a_0)$ and the scaled bulk
operators by $O(a_0+a_0^2)$. Thus the localization estimate leading
to~\eqref{eq:appD_largemass} applies to all three problems. Reflection
and tracelessness remove the first and third height coefficients
also in the localized remainder. After multiplication by the proper
area the error is $O(z_0\kappa^{-7})$, integrable against
$\kappa^5\dd\kappa$ at infinity. For the complete diagonal the
corresponding $O(z^4\kappa^{-7})$ error is integrable with the volume
factor $z^{-4}\dd z$. Consequently $d_3^{\rm RS}(t)=0$ for all
sufficiently large $t$. Taking a step $\Lambda_0$ in that range
in~\eqref{eq:appD_findiff} gives $d_3^{\rm RS}(0)=0$. The four
finite-wall terms in~\eqref{eq:grav32} therefore give
$\cub F_{3/2}=-1/3780$ on the complete space.

\section{A check from conformal doubling}
\label{app:doubling}
\label{sec:doubling}

The half-cylinder calculation distinguishes the two scalar boundary
conditions. Gluing two copies of the filling across their common
boundary gives a different way to compute their sum. We first cancel
the anomaly by taking a linear combination of fields. We then keep it
explicitly to check the answer for each field.

\paragraph{Anomaly-free combination.}
In four spacetime dimensions, a collection of $n_s$ real conformally coupled scalars, $n_f$ Weyl (or Majorana) fermions, and $n_v$ Maxwell fields has Weyl-anomaly coefficients $a$, $c$ and four-dimensional energy-flux parameter $t_4^{(4)}$ given by~\cite{HM08}
\begin{equation}
720\,a = 2n_s + 11n_f + 124n_v, \qquad
120\,c = n_s + 3n_f + 12n_v, \qquad
c\,t_4^{(4)} = \frac{n_s - 2n_f + 2n_v}{16}.
\label{eq:HM4}
\end{equation}
Take the linear combination $V=(n_s,n_f,n_v)=(48,-20,1)$ of free
generating functionals. It has $a=c=0$ and $(c\,t_4^{(4)})_V=45/8$.
Its stress-tensor two-point function vanishes and only one of the
three parity-even structures in $\langle TTT\rangle$ survives. We can
therefore represent its cubic variation about $S^4$ by
$-q_5\int\sqrt{g_5}\,\mathfrak W_5$ on a unit-radius Einstein filling
$g_5$ of $g_{\rm double}$. This kinematic representation requires no
assumption of a holographic dual for $V$.

\begin{figure}[t]
\centering
\includegraphics[width=0.78\textwidth]{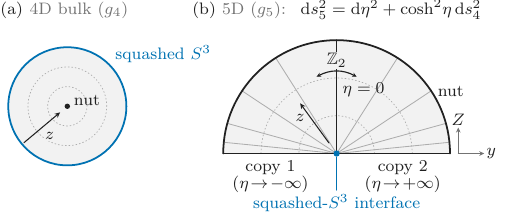}
\caption{The Pedersen ball and the auxiliary five-dimensional filling.
Each ray at fixed $\eta$ is a copy of the ball. Reflection in $y=0$
exchanges the two boundary halves. They join at the squashed three-sphere
to give a deformed four-sphere.}
\label{fig:fold}
\end{figure}

Now construct the auxiliary five-dimensional Einstein space directly from the Pedersen metric $g_4$ ($\mathrm{Ric}_4 = -3g_4$):
\begin{equation}
\dd s_5^2 = \dd\eta^2 + \cosh^2\eta\,\dd s_4^2 \qquad (-\infty < \eta < \infty),
\end{equation}
which satisfies $\mathrm{Ric}_5 = -4g_5$. Writing $g_4 = z^{-2}(\dd z^2 + \gamma(z))$ in its Fefferman--Graham geodesic coordinate $z \in (0, z_{\mathrm{nut}}]$ and changing variables to
\begin{equation}
Z = z\,\mathrm{sech}\,\eta, \qquad y = z\tanh\eta,
\end{equation}
puts the 5D metric into the form
\begin{equation}
\dd s_5^2 = \frac{1}{Z^2}\Bigl[\dd Z^2 + \dd y^2 + \gamma\bigl(\sqrt{Z^2+y^2}\bigr)\Bigr].
\label{eq:g5_Zy}
\end{equation}
Each ray of fixed $\eta$ in figure~\ref{fig:fold} runs from the
squashed three-sphere at $(y,Z)=(0,0)$ to the nut at $z=z_{\rm nut}$.
The two ends $\eta\to\pm\infty$ give two copies of the ball joined
at $y=0$. Near this seam the boundary metric is
$\dd y^2+\gamma(|y|)$. The term $|y|^3\gamma_{(3)}$ makes it $C^{2,1}$
across the seam. Its third normal derivative jumps, but its trace
vanishes. We discuss the seam in appendix~\ref{app:seam}.

The geodesic coordinate also requires care at the center of each ball.
In proper distance $s$ from the nut, $z=z_{\rm nut}e^{-s}$ is only
Lipschitz there. Even at $\epsilon=0$, setting $r=2-z$ gives
$z^2g_4=\dd r^2+(r-r^2/4)^2\dd\Omega_3^2$ with scalar curvature
$9/(r-r^2/4)$. We therefore use the same smooth radial factor on
both halves. For $\ell>0$ small, set
\[
 \sigma_\ell=\log z_{\rm nut}-s\,\chi(s/\ell),\qquad
 g_{{\rm double},\ell}\big|_{\rm half}=e^{2\sigma_\ell}g_4 ,
\]
where $\chi$ is smooth, zero on $[0,1]$ and one on $[2,\infty)$.
This preserves reflection symmetry and the entire seam collar.
At zero squashing the resulting double is conformal to the round
four-sphere. We take the renormalized finite parts at fixed $\ell$
before letting $\ell\to0$. The estimates in appendix~\ref{app:seam}
justify this limit for the anomaly terms. The convergent Weyl-cubed
integral below is independent of the choice of representative.

In orthonormal frames, the five-dimensional Weyl tensor of $g_5$ is purely tangential to the constant-$\eta$ slices and equals $W_4/\cosh^2\eta$. Integrating $\mathfrak{W}_5$ over $\eta$ is therefore elementary:
\begin{equation}
\int\sqrt{g_5}\,\mathfrak{W}_5 = \int_{-\infty}^{\infty}\frac{\dd\eta}{\cosh^2\eta}\int\sqrt{g_4}\,\mathfrak{W}_4 = 2\int\sqrt{g_4}\,\mathfrak{W}_4, \qquad q_4 = 2q_5.
\label{eq:fold}
\end{equation}
For a cubic Weyl term with $q_{d+1}=B_d\gamma$, where $B_d$ multiplies
the Einstein action, the linearized normalizations are known~\cite{SS14}.
In $d=4$, $t_4^{(4)}=4320\gamma$ and $c=2\pi^2 B_4$. In $d=3$,
$t_4=1440\gamma$ and $C_T=48B_3/\pi^2$. Eliminating $\gamma$ and using
$q_4=2q_5$ gives
\begin{equation}
(C_T\,t_4)_{\mathrm{double}} = \frac{2\cdot 48\cdot 1440}{\pi^2\cdot 2\pi^2\cdot 4320}\,c\,t_4^{(4)} = \frac{16}{\pi^4}\,c\,t_4^{(4)}.
\label{eq:fold16}
\end{equation}

Reflection in the gluing surface separates each free field into two
boundary problems. For a real scalar these are Robin ($\Delta=1$) and
Dirichlet ($\Delta=2$). For Maxwell they are electric and magnetic,
including the ghosts~\cite{HHV20}. The parity-even free energy of a
Weyl fermion is half that of a Dirac fermion. It gives two Majorana
sectors with opposite chiral-bag projections. A constant chiral
rotation relates them and can change only the parity-odd phase.

The scheme-dependent $\square R$ anomaly survives in $V$. Subtracting
it on the compact double with a local $\int\sqrt g\,R^2$ counterterm
cancels the corresponding Weyl variation. In the Einstein frame this
leaves $144\,\mathrm{Vol}_{\rm ren}(g_4)$, which has no cubic term.
Equation~\eqref{eq:fold16} therefore gives
$48\tau_0^{(0)}-40\tau_{1/2}^{(0)}+2\tau_1^{(0)}=90/\pi^4$.
Together with~\eqref{eq:multiplets} this fixes the scalar pair to
$\tau_0^{(0)}=1/\pi^4$.

As a direct check on the Pedersen filling that bypasses the 3D vertex normalization altogether, substituting $\int\sqrt{g_4}\,\mathfrak{W}_4 = -\tfrac{128\pi^2}{7}\frac{\epsilon^3}{1+\epsilon}$ from eq.~\eqref{eq:invariants} and $q_4 = 2q_5 = (45/8)/(4320\pi^2)$ gives
\begin{equation}
[\epsilon^3]F_V = q_4\,\frac{128\pi^2}{7} = \frac{1}{42},
\end{equation}
matching $(90/\pi^4)\cdot(\pi^4/3780) = 1/42$ from eq.~\eqref{eq:tau_def} (i.e.\ $1/3780$ per unit $1/\pi^4$ shift in $C_T t_4$).

\paragraph{Single fields and cancellation of the Weyl anomaly.}
For an individual free conformal field $X$ (a single real scalar, Weyl fermion, or Maxwell field), the Weyl anomalies $a$ and $c$ do not vanish, so the other two parity-even structures of four-dimensional $\langle TTT\rangle$ must be retained. In the auxiliary $\mathrm{AdS}_5$, they are parametrized by the renormalized Einstein--Hilbert volume and a first-order $W_5^2$ insertion:
\begin{equation}
I_5^{(a,c)} = 8B\,\mathrm{Vol}_{\mathrm{ren}}(g_5) - q_2\int\sqrt{g_5}\,W_5^2, \qquad B = \frac{a}{2\pi^2}, \qquad q_2 = \frac{c-a}{16\pi^2}.
\end{equation}
In the $\mathrm{AdS}_4$-slicing cutoff $|\eta| < \eta_{\max}$ (boundary metric $g_4$ on each end), the one-end logarithmic divergences combine via $E_4 - W_4^2 = 24$ into the anomaly density $(aE_4 - cW_4^2)/(16\pi^2)$, while the finite parts reduce to linear combinations of $\mathrm{Vol}_{\mathrm{ren}}(g_4)$ and $\int\sqrt{g_4}\,W_4^2$ from eq.~\eqref{eq:invariants}, neither of which has an $O(\epsilon^3)$ term.

For the compact double use the five-dimensional geodesic defining
function $Z_\ell$ associated with $g_{{\rm double},\ell}$. Outside the
caps, near the conformal boundary, it agrees locally with
$Z=z\,\mathrm{sech}\,\eta$. There $Z>Z_0$ corresponds to
$|\eta|<\eta_*(z)=\operatorname{arccosh}(z/Z_0)$. Below, finite parts
in this frame are understood in the cap limit. For example,
\begin{equation}
\lim_{\ell\to0}\FP_{Z_0\to 0}\int_{Z_\ell>Z_0}\sqrt{g_5}\,W_5^2 = 2\int_{g_4}\sqrt{g_4}\,W_4^2\log(2z) = \cdots - 2\cdot\frac{5552\pi^2}{495}\,\epsilon^3 + O(\epsilon^4),
\label{eq:W5sq_log}
\end{equation}
where the cubic term comes from $[\epsilon]\log z(x,\epsilon)$.
Match $Z_0=\tilde z_0=2e^{-\eta_{\max}}$. At fixed $z$ outside the
caps, $\eta_*(z)-\eta_{\max}=\log z+O(Z_0^2/z^2)$ and
\begin{equation}
\int_{-\eta_*}^{\eta_*}\cosh^4\eta\,\dd\eta = \frac{z^4}{2Z_0^4} + \frac{z^2}{2Z_0^2} + \frac{3}{4}\log\frac{2z}{Z_0} - \frac{7}{16} + O\bigl(Z_0^2/z^2\bigr),
\label{eq:cosh4_exp}
\end{equation}
The corresponding integral with endpoints $\pm\eta_{\max}$ has no
constant beyond the logarithm. Including the $W_5^2$ term and taking
the cap limit as derived in appendix~\ref{app:seam} gives the
Penrose--Brown--Henneaux (PBH) cutoff shift
\begin{equation}
\Delta I_5^{\mathrm{ren}}\Big|_{Z_0=\tilde z_0} = \frac{2}{16\pi^2}\biggl[\FP_{\delta\to 0}\int_{z>\delta}\sqrt{g_4}\,\bigl(aE_4 - cW_4^2\bigr)\log z - 14a\,\mathrm{Vol}_{\mathrm{ren}}(g_4)\biggr].
\label{eq:PBH_shift}
\end{equation}
This agrees with the limit of the four-dimensional Wess--Zumino
cocycle summed over both halves. Outside the caps,
$\sigma=\log z$ obeys $|\nabla\sigma|_{g_4}^2=1$ and
$G_{\mu\nu}=3g_{\mu\nu}$, so
\begin{equation}
-4G^{\mu\nu}\nabla_\mu\sigma\nabla_\nu\sigma - 4(\nabla\sigma)^2\square\sigma - 2(\nabla\sigma)^4 = -14 - 4\square\sigma.
\label{eq:WZ_collapse}
\end{equation}
The finite part of the integrated Laplacian vanishes. The outer flux
is proportional at finite order to $\mathrm{tr}_{\gamma_0}\gamma_{(3)}$,
and the flux at $s=2\ell$ is $O(\ell^3)$. Transforming the double back
to the Einstein frame subtracts the same cocycle and cancels
\eqref{eq:PBH_shift}.

Only the cubic Weyl structure survives, yielding for every individual free conformal field $X$:
\begin{equation}
[\epsilon^3]\bigl(F_{X,+} + F_{X,-}\bigr) = \frac{4\,(c\,t_4^{(4)})_X}{945}, \qquad
(C_T\,t_4)_{X,+} + (C_T\,t_4)_{X,-} = \frac{16}{\pi^4}\,(c\,t_4^{(4)})_X.
\label{eq:perfield}
\end{equation}
Inserting $16\,c\,t_4^{(4)} = (1, -2, 2)$ from eq.~\eqref{eq:HM4} yields $(+1, -2, +2)/\pi^4$. For a real scalar, the two sectors are the distinct $\Delta = 1$ and $\Delta = 2$ quantizations, so $\tau_0^{(0)} \equiv K(1) + K(2) = 1/\pi^4$. For a Majorana fermion, the two chiral-bag sectors contribute equally ($2\tau_{1/2}^{(0)} = -2/\pi^4$), and for a Maxwell field the electric and magnetic boundary conditions are related by electromagnetic duality and contribute equally ($2\tau_1^{(0)} = +2/\pi^4$). Combining these gives
\begin{equation}
\tau_0^{(0)} = \tau_1^{(0)} = -\tau_{1/2}^{(0)} = \frac{1}{\pi^4}.
\label{eq:conformal_units}
\end{equation}
Doubling fixes only the paired scalar sum $K(1)+K(2)$ rather than the individual quantizations, and does not apply directly to the graviton or gravitino, which are not conformally invariant in four dimensions.

\subsection{Gluing seam and nonlinear Wess--Zumino check}
\label{app:seam}

\paragraph{Smooth caps and the five-dimensional cutoff.}
Near either end let $t=2e^{-|\eta|}$. Then
$g_5=t^{-2}[\dd t^2+(1+t^2/4)^2g_4]$. Write
$Z_\ell=t e^\omega$ with
$\omega=\sigma_\ell+A_2t^2+A_4t^4+O(t^6)$ and
$X=|\nabla\sigma_\ell|^2_{g_4}$. The geodesic equation is
\[
 2\partial_t\omega+t\left[(\partial_t\omega)^2+
 (1+t^2/4)^{-2}|\nabla\omega|^2_{g_4}\right]=0.
\]
It gives $A_2=-X/4$ and
$8A_4=X/2-4A_2^2-2\nabla\sigma_\ell\cdot\nabla A_2$.
At a fixed point of the ball let $t_*$ solve
$t_*e^{\omega(t_*)}=Z_0$. Substituting $t_*$ for $Z_0$ in the
two-ended radial integral
$\tfrac12 Z_0^{-4}+Z_0^{-2}+\tfrac34\log(2/Z_0)+O(Z_0^2)$
changes its finite part by
\[
 \frac34\sigma_\ell+2A_2+2A_4
 =\frac34\sigma_\ell-\frac38X-\frac1{16}X^2
   +\frac18\nabla\sigma_\ell\cdot\nabla X .
\]
The $W_5^2$ radial integral changes by $2\sigma_\ell$. Outside the
caps $X=1$, recovering the constant $-7/16$ in~\eqref{eq:cosh4_exp}.
At fixed $\ell$ the derivative term can also be integrated by parts
to give $-X\square\sigma_\ell/8$ up to a seam flux with zero finite part.

In $s<2\ell$ one has $|\sigma_\ell|+|\nabla\sigma_\ell|=O(1)$,
$|\nabla^2\sigma_\ell|=O(\ell^{-1})$ and volume $O(\ell^4)$.
The terms with one Hessian in either the cutoff shift or the
Wess--Zumino action therefore integrate to $O(\ell^3)$ there.
The unsmoothed $\square\log z=O(1/s)$ obeys the same integral bound.
Even curvature-squared densities of the compact metric contribute
at most $O(\ell^2)$ in the caps. In geodesic normal coordinates the
background metric is smooth in $\epsilon$ and the cutoff profile is
fixed in $s$. These bounds thus hold through three squashing
derivatives. No finite term is supported at either nut.

\paragraph{Gluing-seam collar around the $C^{2,1}$ seam.}
In the seam collar $g_{{\rm double},\ell}=z^2g_4$. The Weyl factor vanishes at the $S^3_\epsilon$ seam $y = 0$ ($z = 0$), where $z = |y|$ so that $z^3\gamma_{(3)} = |y|^3\gamma_{(3)}$ is even under $y \to -y$ and has a discontinuous third normal derivative, rendering $g_{\mathrm{double}}$ only $C^{2,1}$. We regulate the seam by excising a collar $z < \delta$ on each half of the double and taking the Hadamard finite part $\FP_{\delta\to 0}$. Any local contribution from the collar is the integral over $S^3_\epsilon$ of a three-dimensional covariant scalar built from the Fefferman--Graham data $\gamma_0, \gamma_{(2)}, \gamma_{(3)}$:
\begin{itemize}
\item Weight-zero ($\int\!\sqrt{\gamma_0}$) and weight-two ($\int\!\sqrt{\gamma_0}\,R[\gamma_0]$) scalars multiply $\delta^{-3}$ and $\delta^{-1}$ power-law divergences, which drop out in $\FP_{\delta\to 0}$.
\item At weight three (order $\delta^0$), the sole covariant scalar is $\int\sqrt{\gamma_0}\,\mathrm{tr}_{\gamma_0}\gamma_{(3)}$, which vanishes identically on every Einstein filling.
\end{itemize}
Furthermore, on each regulated half $z > \delta$, including the Chern--Gauss--Bonnet boundary completion $Q_3$ in the Euler anomaly combines bulk and boundary contributions into the topological invariant $\int_{z>\delta}\sqrt{g_s}\,E_4(g_s) + \int_{z=\delta}\sqrt{h_s}\,Q_3(g_s) = 32\pi^2$ at every interpolation parameter $s \in [0,1]$, canceling all $\log\delta$ divergences. Meanwhile, the $W^2$ boundary charges vanish as $\delta \to 0$ because $W_4 = O(z^3)$, and the scheme-dependent $\square R$ anomaly is removed by a local $R^2$ counterterm that on Einstein fillings is proportional to $\mathrm{Vol}_{\mathrm{ren}}(g_4) = \tfrac{4\pi^2}{3}(1-\epsilon^2)$ and carries no $O(\epsilon^3)$ term.

\paragraph{PBH shift and nonlinear Wess--Zumino action.}
For clarity, the finite boundary terms can be compared in geodesic
coordinates at fixed $\ell$. For a boundary representative $h$ let
$v_4$ be the fourth-order coefficient of the volume ratio of the
Fefferman--Graham slices. The Einstein equations give
$h_{(2)}=-\tfrac12(\mathrm{Ric}_h-R_h h/6)$ and
$v_4=(E_4(h)-W^2(h))/64$. The normal derivative of the slice volume
in the Gibbons--Hawking--York term kills its constant term. In the
counterterm $\int\sqrt{h_{\rm ind}}(6+R_{\rm ind}/2)$ the integrated
finite density relative to $\sqrt h$ is
$6v_4-\tfrac12 G^{ij}(h)h_{(2)ij}=-2v_4$ up to a divergence.
Its integral is unchanged since the Euler integral with its boundary
completion is topological and the Weyl-square integral is conformally
invariant. The seam fluxes have zero finite part by the preceding
weight count. Using $8B=4a/\pi^2$, $q_2=(c-a)/(16\pi^2)$ and
$E_4-W_4^2=24$ in the Einstein frame, the remaining shift in the
cap limit is
\begin{equation}
8B\biggl(\frac{3}{4}\log z - \frac{7}{16}\biggr) - 2q_2 W_4^2\log z
= \frac{2}{16\pi^2}\Bigl[\bigl(aE_4 - cW_4^2\bigr)\log z - 14a\Bigr],
\end{equation}
which integrates over $g_4$ directly to eq.~\eqref{eq:PBH_shift}. Note that the individual $W_5^2$ integral in eq.~\eqref{eq:W5sq_log} indeed has a large nonzero $O(\epsilon^3)$ piece: using $\sqrt{g_4}\,W_4^2\,\dd x = 384\pi^2\epsilon^2 x(1-x)^2\dd x$ together with $[\epsilon^1]\log z(x,\epsilon)$ from eq.~\eqref{eq:appA_logz1},
\begin{equation}
\begin{aligned}
\relax[\epsilon^3]\biggl(2\int_{g_4}\sqrt{g_4}\,W_4^2\log(2z)\biggr)
&= 768\pi^2 \int_0^1 x(1-x)^2\,\frac{2x^{5/2}-8x^{3/2}+6x^{1/2}+x-1}{6(x-1)}\,\dd x\\
&= -2\cdot\frac{5552\pi^2}{495}.
\end{aligned}
\end{equation}
On the four-dimensional side we first set $\sigma=\sigma_\ell$.
Including the Euler boundary completion at the seam, the finite
Wess--Zumino action summed over the two halves is
\begin{equation}
\begin{aligned}
S_{\mathrm{WZ}}[g_4 \to e^{2\sigma} g_4] = \frac{2}{16\pi^2}\FP_{\delta\to 0}\int_{z>\delta}\sqrt{g_4}\,\Bigl[&\sigma\bigl(aE_4 - cW_4^2\bigr)\\
&- a\bigl(4G^{\mu\nu}\nabla_\mu\sigma\nabla_\nu\sigma + 4(\nabla\sigma)^2\square\sigma + 2(\nabla\sigma)^4\bigr)\Bigr].
\end{aligned}
\end{equation}
Taking the cap limit reduces the bracket multiplying $-a$ to
$14+4\square\sigma$ with $\sigma=\log z$ away from the nuts.
The inner flux vanishes as $\ell\to0$, so Stokes' theorem gives
\begin{equation}
\int_{z>\delta}\sqrt{g_4}\,\square\sigma = \int_{z>\delta}\partial_z\biggl(\frac{\sqrt{\gamma(z)}}{z^3}\biggr)\dd z\,\dd^3 y = -\frac{1}{\delta^3}\int_{S^3_\epsilon}\sqrt{\gamma(\delta)}\,\dd^3 y,
\end{equation}
whose $\delta^0$ finite part is $-\tfrac12\int_{S^3_\epsilon}\sqrt{\gamma_0}\,\mathrm{tr}_{\gamma_0}\gamma_{(3)} = 0$. Hence the nonlinear term contributes precisely
\begin{equation}
\frac{2}{16\pi^2}\bigl(-14a\,\mathrm{Vol}_{\mathrm{ren}}(g_4)\bigr) = -\frac{7}{3}a(1-\epsilon^2),
\end{equation}
matching eq.~\eqref{eq:PBH_shift} identically at every order in $\epsilon$ (and vanishing at $O(\epsilon^3)$). As a consistency check on the Weyl-anomaly matching, performing a constant rescaling $g_{\mathrm{double}} \to e^{2(p_1\epsilon + p_3\epsilon^3)}g_{\mathrm{double}}$ shifts the cubic free energy of the double by $4a p_3 - 4c p_1$ (using $\int E_4 = 64\pi^2$ and $\int W^2 = 64\pi^2\epsilon^2$ on the double), and the Weyl cocycle back to $g_4$ cancels this shift identically for independent $a$ and $c$.

\section{Unit weights in the large-mass expansion}
\label{app:cartan}
\label{sec:cartan}

There is a geometric reason for the equal weights in~\eqref{eq:sumrule}
at each order of the inverse-mass expansion. Write
$H_s(\nu)=(-1)^{2s}\tau_s(3/2+\nu)$, so $H_0(\nu)=K(3/2+\nu)$.
In this appendix $\simeq$ denotes equality of asymptotic series.

\paragraph{The Cartan connection.}
Euclidean $\AdS$ embeds as the unit hyperboloid $X\cdot X = -1$ in Minkowski space $\mathbb{R}^{4,1}$. Restricting the trivial flat connection of $\mathbb{R}^{4,1}$ to the hyperboloid equips $\AdS$ with a flat $\mathrm{Spin}(4,1)$ Cartan (tractor) connection $\mathcal{D}$~\cite{CurryGover}. Splitting the ambient vector bundle $\mathbf{5}$ into its tangential and normal components, $\mathbf{5} = T^*M \oplus \mathbb{R}$, and taking the $\mathrm{Spin}(4,1)$ Dirac spinor bundle $\mathbf{4} = S_+ \oplus S_-$, this connection acts on sections $(v,f) \in \Gamma(T^*M \oplus \mathbb{R})$ and $\psi \in \Gamma(\mathbf{4})$ by
\begin{equation}
\mathcal{D}_X(v, f) = \bigl(\nabla_X v + f X^\flat,\; Xf + v(X)\bigr), \qquad
\mathcal{D}_X\psi = \Bigl(\nabla_X - \frac12\gamma_X\Bigr)\psi,
\label{eq:cartan_def}
\end{equation}
where $\{\gamma_a,\gamma_b\}=2\delta_{ab}$,
$\gamma_a^\dagger=\gamma_a$ and $\slashed D^\dagger=-\slashed D$.
The connection is flat on pure $\AdS$. On an Einstein filling with
$\mathrm{Ric}=-3g_4$ its curvature is the Weyl tensor, of order
$\epsilon$ on the Pedersen family.

Twisting the anti-chiral spin-$s$ bundle $E_s$ by $\mathbf{r} \in \{\mathbf{5}, \mathbf{4}\}$ with the tensor-product connection $\mathcal{D}$ (Levi-Civita on $E_s$, Cartan on $\mathbf{r}$), we define the shifted connection Laplacian
\begin{equation}
L_{r|s} \equiv -g^{\mu\nu}\mathcal{D}_\mu\mathcal{D}_\nu + \nu^2 - s(s+1) - \frac94
\qquad \text{on } E_s \otimes \mathbf{r},
\end{equation}
along with its normalized cubic response
\begin{equation}
T_{r|s}(\nu) \equiv \frac{1890}{\pi^4}\,[\epsilon^3]\log\det L_{r|s}.
\end{equation}
Because $\mathcal{D}$ preserves the indefinite $\mathrm{SO}(4,1)$ fiber metric $g(v,v) - f^2$ on $\mathbf{5}$ (and $\slashed{D}^\dagger = -\slashed{D}$ on $\mathbf{4}$), the operator $-g^{\mu\nu}\mathcal{D}_\mu\mathcal{D}_\nu$ is not self-adjoint (on $\mathbf{5}$ it is $J$-self-adjoint with $J = \mathrm{diag}(+1,-1)$). It is nonetheless a strongly elliptic Laplace-type operator with scalar principal symbol $|\xi|^2\mathbf{1}$, so Gilkey's local heat-kernel asymptotics apply verbatim to its formal large-mass expansion (denoted $\simeq$). In addition, half-flatness ($W_- = 0$) is required for the block factorizations below, because any nonzero $W_-$ would inject non-commuting curvature terms into the twisted Lichnerowicz formula on $E_s \otimes S_-$.

\paragraph{A virtual representation blind to cubic curvature.}
Consider the virtual $\mathrm{Spin}(4,1)$ representation $\mathbf{5} - 2\cdot\mathbf{4} + 3\cdot\mathbf{1}$. Evaluating its character on a maximal torus with rotation angles $(\theta_1, \theta_2)$ yields
\begin{equation}
\chi_{\mathbf{5}} - 2\chi_{\mathbf{4}} + 3
= 1 + 2\cos\theta_1 + 2\cos\theta_2 - 8\cos\frac{\theta_1}{2}\cos\frac{\theta_2}{2} + 3
= 4\left(\cos\frac{\theta_1}{2} - \cos\frac{\theta_2}{2}\right)^2,
\label{eq:virtual_char}
\end{equation}
whose leading term is $(\theta_1^2-\theta_2^2)^2/16$. The virtual
trace of $X^k$ thus vanishes for $0\le k\le3$ and
$X\in\mathfrak{spin}(4,1)$. At $k=0$ this is $5-2\cdot4+3=0$.
Polarizing the quadratic identity gives
$\mathrm{tr}(X_1[X_2,X_3])=0$ since the commutator belongs to the same
Lie algebra. The cubic trace is therefore symmetric, so polarization
of $\mathrm{tr}(X^3)=0$ also gives $\mathrm{tr}(X_1X_2X_3)=0$.

In each local heat coefficient of $L_{r|s}$ the curvature of $E_s$
commutes with the Cartan curvature $F^{\mathbf r}$. Each
$\mathcal D^m F^{\mathbf r}$ is Lie-algebra valued and $O(\epsilon)$.
Through cubic order the fiber trace contains at most three such
insertions. The four identities above cancel every term, including
those with no insertions. Hence
\begin{equation}
T_{5|s}(\nu) - 2 T_{4|s}(\nu) + 3 H_s(\nu) \simeq 0.
\label{eq:virtual_relation}
\end{equation}

\paragraph{Block factorizations at $W_- = 0$.}
We define the spin and dimension step operators (with $H_{-1/2} \equiv 0$)
\begin{equation}
(J_s H)_s(\nu) \equiv H_{s+1/2}(\nu) + H_{s-1/2}(\nu), \qquad
(J_\nu H)_s(\nu) \equiv H_s(\nu+\tfrac12) + H_s(\nu-\tfrac12).
\label{eq:step_ops}
\end{equation}
To translate eq.~\eqref{eq:virtual_relation} into a recursion for $H_s(\nu)$, we write out $L_{4|s}$ and $L_{5|s}$ explicitly as $2\times 2$ block operators using eq.~\eqref{eq:cartan_def}.

On $E_s \otimes \mathbf{4} = (E_s \otimes S_+) \oplus (E_s \otimes S_-)$, direct expansion gives $-g^{\mu\nu}\mathcal{D}_\mu\mathcal{D}_\nu = \nabla^*\nabla + \slashed{D} - 1$. Decomposing $\slashed{D} = \left(\begin{smallmatrix} 0 & D_- \\ D_+ & 0 \end{smallmatrix}\right)$ (with $D_- = -D_+^\dagger$) and defining the positive twisted Dirac square $c_{\slashed{D}} \equiv \slashed{D}^\dagger\slashed{D} = -\slashed{D}^2$ with chiral restrictions $c_{\slashed{D},+} = D_+^\dagger D_+ = -D_- D_+$ on $E_s\otimes S_+$ and $c_{\slashed{D},-} = D_-^\dagger D_- = -D_+ D_-$ on $E_s\otimes S_-$, half-flatness ($W_- = 0$) reduces the Lichnerowicz endomorphism $-\tfrac12\gamma^{\mu\nu}F^{E_s}_{\mu\nu}$ to zero on $E_s\otimes S_+$ and to the pure $\AdS$ spin-orbit constants $d_+ = -2s$ on $E_{s+1/2}$ and $d_- = 2s + 2$ on $E_{s-1/2}$ inside $E_s\otimes S_- = E_{s+1/2}\oplus E_{s-1/2}$. Thus $c_{\slashed{D},+} = \nabla^*\nabla - 3$ and $c_{\slashed{D},-} = \nabla^*\nabla - 3 + d_\pm$, so $L_{4|s}$ takes the $2\times 2$ block form
\begin{equation}
L_{4|s} = \begin{pmatrix} c_{\slashed{D},+} + \alpha_s & D_- \\ D_+ & c_{\slashed{D},-} + \alpha_s - d_\pm \end{pmatrix},
\qquad \alpha_s \equiv \nu^2 - \frac14 - s(s+1).
\label{eq:L4_block}
\end{equation}
Because $D_+$ intertwines $c_{\slashed{D},+}$ and $c_{\slashed{D},-}$, eliminating the upper $E_s\otimes S_+$ block gives the Schur complement $(c_{\slashed{D},-} + \alpha_s)^{-1}[(c_{\slashed{D},-} + \alpha_s)(c_{\slashed{D},-} + \alpha_s - d_\pm) + c_{\slashed{D},-}]$. By eq.~\eqref{eq:mckean_singer}, $\det(c_{\slashed{D},+} + \alpha_s)$ cancels $\det(c_{\slashed{D},-} + \alpha_s)^{-1}$ through $O(\epsilon^3)$, while on each component $E_{s\pm 1/2}$ the numerator factors identically (since $(1 - d_\pm)^2/4 = (s+\tfrac12)^2 = \nu^2 - \alpha_s$):
\begin{equation}
\begin{aligned}
&(c_{\slashed{D},-} + \alpha_s)(c_{\slashed{D},-} + \alpha_s - d_\pm) + c_{\slashed{D},-} \\
&\qquad = \Bigl(c_{\slashed{D},-} + \alpha_s + \frac{1-d_\pm}{2} + \nu\Bigr)\Bigl(c_{\slashed{D},-} + \alpha_s + \frac{1-d_\pm}{2} - \nu\Bigr) \\
&\qquad = \Bigl[P_{s\pm 1/2} + (\nu + \tfrac12)^2\Bigr]\Bigl[P_{s\pm 1/2} + (\nu - \tfrac12)^2\Bigr].
\end{aligned}
\end{equation}
Hence the spinor twist evaluates to
\begin{equation}
T_{4|s}(\nu) \simeq J_\nu J_s H_s(\nu).
\label{eq:T4_eval}
\end{equation}

On $E_s \otimes \mathbf{5} = (E_s \otimes T^*M) \oplus E_s$, expanding $-g^{\mu\nu}\mathcal{D}_\mu\mathcal{D}_\nu$ from eq.~\eqref{eq:cartan_def} yields the $J$-self-adjoint $2\times 2$ block operator
\begin{equation}
\begin{gathered}
L_{5|s} = \begin{pmatrix}
\nabla^*\nabla_{E_s\otimes T^*M} + \nu^2 - s(s+1) - \tfrac{13}{4} & -2\,\dd \\
2\,\dd^* & P_\nu - 4
\end{pmatrix}, \\
P_\nu \equiv P_s + \nu^2 = \nabla^*\nabla_{E_s} + \nu^2 - s(s+1) - \frac94.
\end{gathered}
\label{eq:L5_block}
\end{equation}
Using $T^*M \cong S_+ \otimes S_-$ to split the upper bundle as $E_s \otimes T^*M = (E_{s+1/2}\otimes S_+) \oplus (E_{s-1/2}\otimes S_+)$ (with the second summand absent at $s = 0$), the covariant gradient decomposes as $\dd = \dd_+ + \dd_-$. Because $W_- = 0$, the upper-left block intertwines $\dd_+$ with $P_\nu + 2s + 2$ and $\dd_-$ with $P_\nu - 2s$, with Clebsch--Gordan norms $\dd_+^*\dd_+ = \tfrac{s+1}{2s+1}(\nabla^*\nabla_{E_s} + 2s)$ and $\dd_-^*\dd_- = \tfrac{s}{2s+1}(\nabla^*\nabla_{E_s} - 2s - 2)$. Eliminating the upper block therefore yields the exact Schur complement on $E_s$,
\begin{equation}
\begin{aligned}
S_s^{\mathrm{Schur}} &= (P_\nu - 4) + 4\,\dd^* (L_{5|s})_{11}^{-1}\,\dd
= \frac{P_\nu\bigl[(P_\nu+1)^2 - 4\nu^2\bigr]}{(P_\nu+2s+2)(P_\nu-2s)} \\
&= \frac{P_\nu\bigl[P_s + (\nu+1)^2\bigr]\bigl[P_s + (\nu-1)^2\bigr]}{(P_\nu+2s+2)(P_\nu-2s)}.
\end{aligned}
\end{equation}
Meanwhile, pairing the upper-left block on $E_{s\pm 1/2}\otimes S_+$ with the twisted Dirac squares on $E_{s\pm 1/2}\otimes S_- = (E_{s+1}\oplus E_s) \oplus (E_s\oplus E_{s-1})$ via eq.~\eqref{eq:mckean_singer} produces $P_{s+1} + \nu^2$ and $P_\nu + 2s + 2$ from $E_{s+1/2}$, together with $P_{s-1} + \nu^2$ and $P_\nu - 2s$ from $E_{s-1/2}$ (when $s \ge \tfrac12$). The factors $(P_\nu+2s+2)$ and $(P_\nu-2s)$ cancel identically against the denominator of $S_s^{\mathrm{Schur}}$ (and at $s = 0$, $P_\nu$ cancels $P_\nu - 2s = P_\nu$ directly, matching the absence of $E_{-1/2}$), leaving
\begin{equation}
T_{5|s}(\nu) \simeq \bigl(J_\nu^2 + J_s^2 - 3\bigr) H_s(\nu).
\label{eq:T5_eval}
\end{equation}

In the large-mass expansion the multiplicative anomaly of these
factorizations is a local Wodzicki residue. It is at most quadratic
in $\nu^2$ and its coefficients reduce on this Einstein space to the
renormalized volume and $\int W^2$. Both have zero cubic coefficient
by~\eqref{eq:invariants}. The boundary flux of the Schur complements
vanishes at weight three by section~\ref{sec:chiral_red}.
Substituting~\eqref{eq:T4_eval} and~\eqref{eq:T5_eval}
into~\eqref{eq:virtual_relation} gives the recursion
\begin{equation}
(J_s - J_\nu)^2 H \simeq 0.
\label{eq:rec}
\end{equation}

\paragraph{Solution in terms of $SU(2)$ characters and breakdown at $O(\epsilon^4)$.}
To solve eq.~\eqref{eq:rec}, we pass to the formal small-$t$ expansion of the renormalized wave trace,
\begin{equation}
\mathcal{W}_s(t) \equiv \frac{1890}{\pi^4}\,[\epsilon^3]\,\Tr_R\cos\!\bigl(t\sqrt{P_s}\bigr),
\end{equation}
related to the large-$\nu$ expansion of $H_s(\nu)$ by $\partial_\nu H_s(\nu) \simeq 2\int_0^\infty e^{-\nu t} \mathcal{W}_s(t)\,\dd t$. Under this transform, $J_\nu$ acts simply as multiplication by $\xi \equiv 2\cosh(t/2)$. The general solution to $(J_s - \xi)^2 \mathcal{W}_s = 0$ subject to $\mathcal{W}_{-1/2} = 0$ is
\begin{equation}
\mathcal{W}_s(t) = \chi_s(t)\,\mathcal{W}_0(t) + \bigl(\partial_\xi \chi_s(t)\bigr)\,V(t),
\qquad
\chi_s(t) \equiv \frac{\sinh[(s+\tfrac12)t]}{\sinh(t/2)} = \sum_{h=-s}^{s} e^{-ht},
\end{equation}
where the $SU(2)$ character $\chi_s(t)$ obeys $\chi_0 = 1$, $\chi_{1/2} = \xi$, $\partial_\xi\chi_0 = 0$, and $\partial_\xi\chi_{1/2} = 1$. At $s = \tfrac12$ this reads $\mathcal{W}_{1/2} = \xi \mathcal{W}_0 + V$. The direct Majorana identity $H_{1/2}(\nu) = H_0(\nu-\tfrac12) + H_0(\nu+\tfrac12)$ from section~\ref{sec:conversion} (and independently the long three-dimensional $\mathcal{N}=1$ chiral supermultiplet at $s = 0$) forces $V(t) = 0$, reducing the recursion to
\begin{equation}
\mathcal{W}_s(t) = \chi_s(t)\,\mathcal{W}_0(t) = \sum_{h=-s}^{s} e^{-ht}\,\mathcal{W}_0(t),
\qquad
H_s(\nu) \simeq \sum_{h=-s}^{s} H_0(\nu + h)
\end{equation}
to every order in $1/\nu$. The virtual character~\eqref{eq:virtual_char}
starts contributing at fourth order in the curvature. This argument
therefore gives no analogous constraint on the quartic response.

\paragraph{Supersymmetry and scope at finite mass.}
For a complete long $\mathcal N=1$ multiplet with minimal couplings
the spins $s$ at $\Delta$ and $\Delta+1$ cancel the spins $s\pm1/2$
at $\Delta+1/2$~\cite{BKS15,BS23}. The absent negative spin is omitted.
This gives $(J_s-J_\nu)H=0$ whenever that multiplet is realized.
Without supersymmetry the local expansion alone cannot exclude terms
exponentially small in $\nu$. The finite-mass statement for $s\leq2$
uses the radial calculation in section~\ref{sec:spinning}.

\section{Boundary checks and computational details}
\label{app:code_guide}

\subsection{Two scalar checks}

At $\Delta_\pm=3/2\pm k$ the residue of the boundary scattering
operator is proportional to the conformally covariant operator
$P_{2k}$~\cite{GZ03,DiazDorn}. For $k=1,2$, the two branches in
\eqref{eq:K} have equal $u$, equal tetragamma and trigammas that sum to
$\pi^2$. Consequently
\begin{equation}
 K(\tfrac32-k)-K(\tfrac32+k)
 =-\frac{6k}{\pi^2}\mathcal P(k^2-\tfrac14)
 =\begin{cases}
 4C_B & k=1,\\
 968 C_B & k=2 .
 \end{cases}
\end{equation}
The first value is that of the free boundary scalar. The second is a
formal continuation outside the unitary window. Expanding
$\tfrac12\log|\det P_4|$ in Berger harmonics with
$\mathrm{Ric}=\mathrm{diag}(4-2b,4-2b,2b)$ gives coefficients
$7\pi^2/32$ and $121\pi^2/5040$ at orders two and three.
Thus $C_T=-14C_B$ and $t_4=-484/7$ for the four-derivative
scalar~\cite{OS16,BH16}.

For the two branches at $m^2=-35/16$, one can instead integrate
\eqref{eq:scalar_radial} numerically. Matching regular and boundary
solutions at $x=1/2$, we sum the relative log Wronskians through
$L=653$ with weight $e^{-(\lambda/\Lambda)^2}$. To extract the
constant term we apply the following operator before setting
$\Lambda=38$, with $\mathcal D_\Lambda=\Lambda\partial_\Lambda$,
\[
 \prod_{j=1}^{3}\left(1-\frac{\mathcal D_\Lambda}{j}\right)^2
 \prod_{j=1}^{14}\left(1+\frac{\mathcal D_\Lambda}{j}\right)^{
                       2+\mathbf1_{\{j\ {\rm even}\}}}.
\]
Each factor annihilates the corresponding power of the cutoff,
with repeated factors removing its logarithms. The Wronskians retain
the round source, so their sum already includes the source correction
$-19u^2/5040$ in units of $F$. We add the bulk term $u(75u+8)/5040$
and the conformal reference as in~\eqref{eq:scalar_assembly}.
The two numerical columns use the normalization of~\eqref{eq:K}.
We take the absolute differences before rounding.
\begin{center}
\begin{tabular}{@{}ccc@{}}
\toprule
$\Delta$ & $\pi^4 K_{\rm num}(\Delta)$ &
$\pi^4\lvert K_{\rm num}(\Delta)-K(\Delta)\rvert$\\
\midrule
$5/4$ & $0.488152486603674$ & $3.23\times10^{-14}$\\
$7/4$ & $0.192240034873929$ & $8.44\times10^{-15}$\\
\bottomrule
\end{tabular}
\end{center}
With the shared local terms and reference value, this comparison
tests the angular calculation. A separate test of the
coupled equations at $L=9$ agrees with the cubic mixing calculation
within $2\times10^{-13}$ at $\Delta=11/4$ for spins $1/2,1$ and
$\Delta=15/4$ for spins $3/2,2$.

\subsection{Symbolic checks}

For $s=1/2,1,3/2,2$ we derived the rational shell coefficients from
the coupled Jacobi equations and summed them by discrete integration
by parts, retaining both contact terms. We treated the low modes
separately, including the exceptional shells for $s=3/2,2$.
After subtracting the polynomial $\Pi_s(\nu)$ of~\eqref{eq:Pi_s_poly},
we compared the result with the sum of shifted scalar kernels.
The rational part and the coefficient of each polygamma function
agree exactly. The accompanying Mathematica file checks the four
closed forms against the shifted kernels. The scripts that derive
the angular sums are available with the first arXiv version.
These checks test the angular sum. The boundary limits rely on the
analysis in appendices~\ref{app:certificates} and~\ref{app:wall_removal}.


\begin{thebibliography}{99}

\bibitem{HM08}
D.~M.~Hofman and J.~Maldacena,
\emph{Conformal collider physics: energy and charge correlations},
JHEP \textbf{05} (2008) 012
[\href{https://arxiv.org/abs/0803.1467}{\nolinkurl{arXiv:0803.1467}}].

\bibitem{BEMPSS10}
A.~Buchel, J.~Escobedo, R.~C.~Myers, M.~F.~Paulos, A.~Sinha and M.~Smolkin,
\emph{Holographic GB gravity in arbitrary dimensions},
JHEP \textbf{03} (2010) 111
[\href{https://arxiv.org/abs/0911.4257}{\nolinkurl{arXiv:0911.4257}}].

\bibitem{OP94}
H.~Osborn and A.~C.~Petkou,
\emph{Implications of conformal invariance in field theories for general dimensions},
Ann.\ Phys.\ (N.Y.) \textbf{231} (1994) 311
[\href{https://arxiv.org/abs/hep-th/9307010}{\nolinkurl{hep-th/9307010}}].

\bibitem{GPY11}
S.~Giombi, S.~Prakash and X.~Yin,
\emph{A note on CFT correlators in three dimensions},
JHEP \textbf{07} (2013) 105
[\href{https://arxiv.org/abs/1104.4317}{\nolinkurl{arXiv:1104.4317}}].

\bibitem{FLPW16}
T.~Faulkner, R.~G.~Leigh, O.~Parrikar and H.~Wang,
\emph{Modular Hamiltonians for deformed half-spaces and the averaged null energy condition},
JHEP \textbf{09} (2016) 038
[\href{https://arxiv.org/abs/1605.08072}{\nolinkurl{arXiv:1605.08072}}].

\bibitem{HKT16}
T.~Hartman, S.~Kundu and A.~Tajdini,
\emph{Averaged null energy condition from causality},
JHEP \textbf{07} (2017) 066
[\href{https://arxiv.org/abs/1610.05308}{\nolinkurl{arXiv:1610.05308}}].

\bibitem{BBV17}
N.~Bobev, P.~Bueno and Y.~Vreys,
\emph{Comments on squashed-sphere partition functions},
JHEP \textbf{07} (2017) 093
[\href{https://arxiv.org/abs/1705.00292}{\nolinkurl{arXiv:1705.00292}}].

\bibitem{BCHM19}
P.~Bueno, P.~A.~Cano, R.~A.~Hennigar and R.~B.~Mann,
\emph{Universality of squashed-sphere partition functions},
Phys.\ Rev.\ Lett.\ \textbf{122} (2019) 071602
[\href{https://arxiv.org/abs/1808.02052}{\nolinkurl{arXiv:1808.02052}}].

\bibitem{BCHPR20}
P.~Bueno, P.~A.~Cano, R.~A.~Hennigar, V.~A.~Penas and A.~Ruip\'erez,
\emph{Partition functions on slightly squashed spheres and flux parameters},
JHEP \textbf{04} (2020) 123
[\href{https://arxiv.org/abs/2001.10020}{\nolinkurl{arXiv:2001.10020}}].

\bibitem{PB26}
K.~Parmentier and N.~Bobev,
\emph{CFTs on squashed spheres and the thermal effective action},
JHEP \textbf{10} (2026) 079
[\href{https://arxiv.org/abs/2606.30716}{\nolinkurl{arXiv:2606.30716}}].

\bibitem{GL26}
Y.~Guo and Z.~Li,
\emph{$1/N$ corrections to $\langle TJJ\rangle$ and $\langle TTT\rangle$ in the critical $O(N)$ vector and Gross--Neveu--Yukawa models},
\href{https://arxiv.org/abs/2611.07394}{\nolinkurl{arXiv:2611.07394}}.

\bibitem{GLR26}
Y.~Guo, Z.~Li and K.~Ren,
\emph{$1/N$ corrections to $\langle TJJ\rangle$ and $\langle TTT\rangle$ in $\mathrm{QED}_3$, $\mathrm{QED}_3$--GNY and scalar $\mathrm{QED}_3$},
\href{https://arxiv.org/abs/2611.24531}{\nolinkurl{arXiv:2611.24531}}.

\bibitem{Pedersen}
H.~Pedersen,
\emph{Einstein metrics, spinning top motions and monopoles},
Math.\ Ann.\ \textbf{274} (1986) 35.

\bibitem{CEJM99}
A.~Chamblin, R.~Emparan, C.~V.~Johnson and R.~C.~Myers,
\emph{Large $N$ phases, gravitational instantons and the nuts and bolts of AdS holography},
Phys.\ Rev.\ D \textbf{59} (1999) 064010
[\href{https://arxiv.org/abs/hep-th/9808177}{\nolinkurl{hep-th/9808177}}].

\bibitem{tHV74}
G.~'t~Hooft and M.~J.~G.~Veltman,
\emph{One-loop divergencies in the theory of gravitation},
Ann.\ Inst.\ Henri Poincar\'e A \textbf{20} (1974) 69.

\bibitem{CD80}
S.~M.~Christensen and M.~J.~Duff,
\emph{Quantizing gravity with a cosmological constant},
Nucl.\ Phys.\ B \textbf{170} (1980) 480.

\bibitem{Vassilevich}
D.~V.~Vassilevich,
\emph{Heat kernel expansion: user's manual},
Phys.\ Rep.\ \textbf{388} (2003) 279
[\href{https://arxiv.org/abs/hep-th/0306138}{\nolinkurl{hep-th/0306138}}].

\bibitem{GS86}
M.~H.~Goroff and A.~Sagnotti,
\emph{The ultraviolet behavior of Einstein gravity},
Nucl.\ Phys.\ B \textbf{266} (1986) 709.

\bibitem{GY60}
I.~M.~Gel'fand and A.~M.~Yaglom,
\emph{Integration in functional spaces and its applications in quantum physics},
J.\ Math.\ Phys.\ \textbf{1} (1960) 48.

\bibitem{DunneKirsten}
G.~V.~Dunne and K.~Kirsten,
\emph{Functional determinants for radial operators},
J.\ Phys.\ A \textbf{39} (2006) 11915
[\href{https://arxiv.org/abs/hep-th/0607066}{\nolinkurl{hep-th/0607066}}].

\bibitem{DiazDorn}
D.~E.~D\'{\i}az and H.~Dorn,
\emph{Partition functions and double-trace deformations in AdS/CFT},
JHEP \textbf{05} (2007) 046
[\href{https://arxiv.org/abs/hep-th/0702163}{\nolinkurl{hep-th/0702163}}].

\bibitem{HR06}
T.~Hartman and L.~Rastelli,
\emph{Double-trace deformations, mixed boundary conditions and functional determinants in AdS/CFT},
JHEP \textbf{01} (2008) 019
[\href{https://arxiv.org/abs/hep-th/0602106}{\nolinkurl{hep-th/0602106}}].

\bibitem{MS67}
H.~P.~McKean and I.~M.~Singer,
\emph{Curvature and eigenvalues of the Laplacian},
J.\ Diff.\ Geom.\ \textbf{1} (1967) 43.

\bibitem{DuffLiuSati}
M.~J.~Duff, J.~T.~Liu and H.~Sati,
\emph{Quantum discontinuity for massive spin~$3/2$ with a $\Lambda$ term},
Nucl.\ Phys.\ B \textbf{680} (2004) 117
[\href{https://arxiv.org/abs/hep-th/0211183}{\nolinkurl{hep-th/0211183}}].

\bibitem{DDLS01}
F.~A.~Dilkes, M.~J.~Duff, J.~T.~Liu and H.~Sati,
\emph{Quantum discontinuity between zero and infinitesimal graviton mass with a $\Lambda$ term},
Phys.\ Rev.\ Lett.\ \textbf{87} (2001) 041301
[\href{https://arxiv.org/abs/hep-th/0102093}{\nolinkurl{hep-th/0102093}}].

\bibitem{DN95}
D.~C.~Dunbar and P.~S.~Norridge,
\emph{Calculation of graviton scattering amplitudes using string based methods},
Nucl.\ Phys.\ B \textbf{433} (1995) 181
[\href{https://arxiv.org/abs/hep-th/9408014}{\nolinkurl{hep-th/9408014}}].

\bibitem{BDPR99}
Z.~Bern, L.~J.~Dixon, M.~Perelstein and J.~S.~Rozowsky,
\emph{Multi-leg one-loop gravity amplitudes from gauge theory},
Nucl.\ Phys.\ B \textbf{546} (1999) 423
[\href{https://arxiv.org/abs/hep-th/9811140}{\nolinkurl{hep-th/9811140}}].

\bibitem{NK78}
N.~K.~Nielsen,
\emph{Ghost counting in supergravity},
Nucl.\ Phys.\ B \textbf{140} (1978) 499.

\bibitem{BKS15}
E.~I.~Buchbinder, S.~M.~Kuzenko and I.~B.~Samsonov,
\emph{Superconformal field theory in three dimensions: correlation functions of conserved currents},
JHEP \textbf{06} (2015) 138
[\href{https://arxiv.org/abs/1503.04961}{\nolinkurl{arXiv:1503.04961}}].

\bibitem{BS23}
E.~I.~Buchbinder and B.~J.~Stone,
\emph{Grassmann-odd three-point functions of conserved supercurrents in 3D $\mathcal{N}=1$ SCFT},
Phys.\ Rev.\ D \textbf{108} (2023) 046001
[\href{https://arxiv.org/abs/2305.02233}{\nolinkurl{arXiv:2305.02233}}].

\bibitem{Witten01}
E.~Witten,
\emph{Multi-trace operators, boundary conditions, and AdS/CFT correspondence},
\href{https://arxiv.org/abs/hep-th/0112258}{\nolinkurl{hep-th/0112258}}.

\bibitem{GK03}
S.~S.~Gubser and I.~R.~Klebanov,
\emph{A universal result on central charges in the presence of double-trace deformations},
Nucl.\ Phys.\ B \textbf{656} (2003) 23
[\href{https://arxiv.org/abs/hep-th/0212138}{\nolinkurl{hep-th/0212138}}].

\bibitem{KPS11}
I.~R.~Klebanov, S.~S.~Pufu and B.~R.~Safdi,
\emph{$F$-theorem without supersymmetry},
JHEP \textbf{10} (2011) 038
[\href{https://arxiv.org/abs/1105.4598}{\nolinkurl{arXiv:1105.4598}}].

\bibitem{ABJM}
O.~Aharony, O.~Bergman, D.~L.~Jafferis and J.~Maldacena,
\emph{$\mathcal{N}=6$ superconformal Chern--Simons--matter theories, M2-branes and their gravity duals},
JHEP \textbf{10} (2008) 091
[\href{https://arxiv.org/abs/0806.1218}{\nolinkurl{arXiv:0806.1218}}].

\bibitem{GP18}
S.~Giombi and E.~Perlmutter,
\emph{Double-trace flows and the swampland},
JHEP \textbf{03} (2018) 026
[\href{https://arxiv.org/abs/1709.09159}{\nolinkurl{arXiv:1709.09159}}].

\bibitem{OV16}
H.~Ooguri and C.~Vafa,
\emph{Non-supersymmetric AdS and the swampland},
Adv.\ Theor.\ Math.\ Phys.\ \textbf{21} (2017) 1787
[\href{https://arxiv.org/abs/1610.01533}{\nolinkurl{arXiv:1610.01533}}].

\bibitem{Witten03}
E.~Witten,
\emph{$SL(2,\mathbb{Z})$ action on three-dimensional conformal field theories with Abelian symmetry},
in \emph{From Fields to Strings: Circumnavigating Theoretical Physics},
M.~Shifman, A.~Vainshtein and J.~Wheater eds.,
World Scientific, Singapore (2005), vol.~2, pg.~1173
[\href{https://arxiv.org/abs/hep-th/0307041}{\nolinkurl{hep-th/0307041}}].

\bibitem{Yee04}
H.-U.~Yee,
\emph{A note on AdS/CFT dual of $SL(2,\mathbb{Z})$ action on 3D conformal field theories with $U(1)$ symmetry},
Phys.\ Lett.\ B \textbf{598} (2004) 139
[\href{https://arxiv.org/abs/hep-th/0402115}{\nolinkurl{hep-th/0402115}}].

\bibitem{Goon17}
G.~Goon,
\emph{Heavy fields and gravity},
JHEP \textbf{01} (2017) 045
[\emph{Erratum ibid.}\ \textbf{03} (2017) 161]
[\href{https://arxiv.org/abs/1611.02705}{\nolinkurl{arXiv:1611.02705}}].

\bibitem{CEMZ}
X.~O.~Camanho, J.~D.~Edelstein, J.~Maldacena and A.~Zhiboedov,
\emph{Causality constraints on corrections to the graviton three-point coupling},
JHEP \textbf{02} (2016) 020
[\href{https://arxiv.org/abs/1407.5597}{\nolinkurl{arXiv:1407.5597}}].

\bibitem{MP17}
D.~Meltzer and E.~Perlmutter,
\emph{Beyond $a=c$: gravitational couplings to matter and the stress tensor OPE},
JHEP \textbf{07} (2018) 157
[\href{https://arxiv.org/abs/1712.04861}{\nolinkurl{arXiv:1712.04861}}].

\bibitem{BCCDDN15}
Z.~Bern, C.~Cheung, H.-H.~Chi, S.~Davies, L.~J.~Dixon and J.~Nohle,
\emph{Evanescent effects can alter ultraviolet divergences in quantum gravity without physical consequences},
Phys.\ Rev.\ Lett.\ \textbf{115} (2015) 211301
[\href{https://arxiv.org/abs/1507.06118}{\nolinkurl{arXiv:1507.06118}}].

\bibitem{BCDE17}
Z.~Bern, H.-H.~Chi, L.~J.~Dixon and A.~Edison,
\emph{Two-loop renormalization of quantum gravity simplified},
Phys.\ Rev.\ D \textbf{95} (2017) 046013
[\href{https://arxiv.org/abs/1701.02422}{\nolinkurl{arXiv:1701.02422}}].

\bibitem{Hitchin74}
N.~J.~Hitchin,
\emph{Harmonic spinors},
Adv.\ Math.\ \textbf{14} (1974) 1.

\bibitem{BDHRZ23}
N.~Bobev, M.~David, J.~Hong, V.~Reys and X.~Zhang,
\emph{A compendium of logarithmic corrections in AdS/CFT},
JHEP \textbf{04} (2024) 020
[\href{https://arxiv.org/abs/2312.08909}{\nolinkurl{arXiv:2312.08909}}].

\bibitem{LeschTolksdorf}
M.~Lesch and J.~Tolksdorf,
\emph{On the determinant of one-dimensional elliptic boundary value problems},
Commun.\ Math.\ Phys.\ \textbf{193} (1998) 643
[\href{https://arxiv.org/abs/dg-ga/9707022}{\nolinkurl{dg-ga/9707022}}].

\bibitem{SS14}
K.~Sen and A.~Sinha,
\emph{Holographic stress tensor at finite coupling},
JHEP \textbf{07} (2014) 098
[\href{https://arxiv.org/abs/1405.7862}{\nolinkurl{arXiv:1405.7862}}].

\bibitem{HHV20}
C.~P.~Herzog, K.-W.~Huang and D.~V.~Vassilevich,
\emph{Interface conformal anomalies},
JHEP \textbf{10} (2020) 132
[\href{https://arxiv.org/abs/2005.01689}{\nolinkurl{arXiv:2005.01689}}].

\bibitem{CurryGover}
S.~N.~Curry and A.~R.~Gover,
\emph{An introduction to conformal geometry and tractor calculus, with a view to applications in general relativity},
in \emph{Asymptotic Analysis in General Relativity},
T.~Daud\'e, D.~H\"afner and \mbox{J.-P.}~Nicolas eds.,
London Math.\ Soc.\ Lect.\ Note Ser.\ \textbf{443},
Cambridge University Press, Cambridge (2018), pg.~86
[\href{https://arxiv.org/abs/1412.7559}{\nolinkurl{arXiv:1412.7559}}].

\bibitem{GZ03}
C.~R.~Graham and M.~Zworski,
\emph{Scattering matrix in conformal geometry},
Invent.\ Math.\ \textbf{152} (2003) 89
[\href{https://arxiv.org/abs/math/0109089}{\nolinkurl{math/0109089}}].

\bibitem{OS16}
H.~Osborn and A.~Stergiou,
\emph{$C_T$ for non-unitary CFTs in higher dimensions},
JHEP \textbf{06} (2016) 079
[\href{https://arxiv.org/abs/1603.07307}{\nolinkurl{arXiv:1603.07307}}].

\bibitem{BH16}
C.~Brust and K.~Hinterbichler,
\emph{Free $\square^k$ scalar conformal field theory},
JHEP \textbf{02} (2017) 066
[\href{https://arxiv.org/abs/1607.07439}{\nolinkurl{arXiv:1607.07439}}].
\end{thebibliography}
\end{document}